\pdfoutput=1
\documentclass[floatfix,tightenlines,aps,prd,twocolumn,sort&compress,nofootinbib,superscriptaddress]{revtex4-2}

\usepackage{amsmath,amssymb,amsfonts,bm}
\usepackage{graphicx}
\usepackage{slashed}
\usepackage{booktabs}
\usepackage{xcolor}
\usepackage{feynman_macros}
\usepackage[colorlinks=true,linkcolor=blue!60!black,citecolor=blue!60!black,urlcolor=blue!60!black]{hyperref}

\newcommand{\ii}{\mathrm{i}}
\newcommand{\dd}{\mathrm{d}}
\newcommand{\tr}{\mathrm{tr}}
\newcommand{\Tr}{\mathrm{Tr}}
\newcommand{\GeV}{\,\mathrm{GeV}}
\newcommand{\MeV}{\,\mathrm{MeV}}

\newcommand{\fourl}[1]{\colorbox{blue!9}{$\displaystyle\rule[-9.9469pt]{0pt}{24.89381pt}#1$}}
\newcommand{\fourlomitted}[1]{\colorbox{green!12}{$\displaystyle\rule[-9.9469pt]{0pt}{24.89381pt}#1$}}

\tikzset{
  cutS/.style={circle, fill=white, draw=red!75!black, line width=0.7pt, inner sep=0pt, minimum size=5.4pt,
    path picture={\draw[red!75!black, line width=0.6pt]
      (path picture bounding box.south west) -- (path picture bounding box.north east)
      (path picture bounding box.north west) -- (path picture bounding box.south east);}},
  cutH/.style={rectangle, rounded corners=0.8pt, fill=red!75!black, draw=red!75!black, inner sep=0pt, minimum size=5.4pt}
}
\newcommand{\CutGap}[2][0.74]{\feynbox[#1]{
  \draw[qplain] (-0.82,0) -- (0.82,0);
  \draw[glinefine] (-0.52,0) arc (180:0:0.52 and 0.56);
  \node[vbare]  at (-0.52,0) {};
  \node[vdress] at ( 0.52,0) {};
  #2
}}
\newcommand{\CutNA}[2][0.74]{\feynbox[#1]{
  \coordinate (T) at (0,0.38); \coordinate (L) at (-0.48,-0.36); \coordinate (R) at (0.48,-0.36);
  \draw[glinefine] (0,0.82) -- (T);
  \draw[glinefine] (T) -- (L);
  \draw[glinefine] (T) -- (R);
  \draw[qplain] (-0.78,-0.58) -- (L) -- (R) -- (0.78,-0.58);
  \foreach \p in {T,L,R} \node[vdress] at (\p) {};
  #2
}}
\newcommand{\CutAb}[2][0.74]{\feynbox[#1]{
  \coordinate (T) at (0,0.38); \coordinate (L) at (-0.48,-0.36); \coordinate (R) at (0.48,-0.36);
  \draw[glinefine] (0,0.82) -- (T);
  \draw[qplain] (-0.78,-0.58) -- (L) -- (T) -- (R) -- (0.78,-0.58);
  \draw[glinefine] (L) -- (R);
  \foreach \p in {T,L,R} \node[vdress] at (\p) {};
  #2
}}
\newcommand{\CutTri}[2][0.74]{\feynbox[#1]{
  \coordinate (T) at (0,0.30);
  \draw[glinefine] (0,0.82) -- (T);
  \foreach \x in {-0.58,0,0.58} \draw[glinefine] (T) -- (\x,-0.44);
  \draw[qplain] (-0.94,-0.44) -- (0.94,-0.44);
  \node[vbare4] at (T) {};
  \foreach \x in {-0.58,0,0.58} \node[vdress] at (\x,-0.44) {};
  #2
}}
\newcommand{\CutCrossBox}[2][0.64]{\feynbox[#1]{
  \coordinate (T)  at (0,0.46);
  \coordinate (LU) at (-0.42,0.02);
  \coordinate (RU) at ( 0.42,0.02);
  \coordinate (LB) at (-0.52,-0.44);
  \coordinate (RB) at ( 0.52,-0.44);
  \draw[glinefine] (0,0.86) -- (T);
  \draw[qplain] (-0.82,-0.44) -- (LB) -- (LU) -- (T) -- (RU) -- (RB) -- (0.82,-0.44);
  \draw[glinefine] (LB) -- (RU);
  \draw[glinefine] (LU) -- (RB);
  \foreach \p in {T,LU,RU,LB,RB} \node[vdress] at (\p) {};
  #2
}}

\begin{document}

\title{The axial-vector Ward--Takahashi identity from the $n$PI effective action:\\
quarks, the massless pion, and chromomagnetic mass generation}

\author{Walter Heupel}
\email{Walter.Heupel@theo.physik.uni-giessen.de}
\affiliation{DekaBank Deutsche Girozentrale, Gro\ss{}e Gallusstra\ss{}e 14, 60315 Frankfurt am Main, Germany}

\author{Richard Williams}
\email{richard.williams@dwd.de}
\affiliation{Deutscher Wetterdienst, Frankfurter Stra\ss{}e 135, 63067 Offenbach am Main, Germany}

\date{\today}

\begin{abstract}
Beyond Rainbow--Ladder, the quark gap equation and meson Bethe--Salpeter kernel must remain mutually consistent. We show this follows automatically from complete differentiation of the $n$-particle irreducible ($n$PI) effective action. Because its vertices are internal variational variables rather than external Green's functions, the consistent kernel is the total derivative of the quark self-energy along the stationary manifold: ladder exchange plus the implicit response of the internal quark--gluon vertex. We prove this preserves the flavour non-singlet axial-vector Ward--Takahashi identity at any $n$PI truncation, loop order, total momentum, and quark mass. Because pure-glue response decouples in the flavour non-singlet channel (and everywhere when quenched), the identity holds for any gluon propagator, three-gluon vertex, or coupling. In quenched QCD, we solve the quark propagator and full transverse quark--gluon vertex of the four-loop 3PI action (omitting the negligible $K_{3,3}$ topology) for three inputs: the lattice-matched four-loop 3PI gauge sector of a companion paper, the same sector plus a one-parameter four-gluon vertex model as a proxy for missing attraction, and lattice propagators for comparison. Without the model, no matter-sector parameter enters, yielding $M(0) = 183\MeV$ (3PI) and $184\MeV$ (lattice) with $f_\pi \approx 68$ and $67\MeV$; tuning the model to $f_\pi = 90\MeV$ gives $M(0) = 344\MeV$. At least three quarters of $M(0)$ arise from chirally odd chromomagnetic vertex structures, generating an emergent anomalous chromomagnetic moment. The ladder term alone yields a pion Bethe--Salpeter eigenvalue of only $0.24$--$0.29$; the vertex response supplies the remaining $0.71$--$0.76$ to reach unity within $10^{-6}$ (a massless chiral pion within $1\MeV$).
\end{abstract}

\maketitle

\section{Introduction}
\label{sec:introduction}

Colour confinement and dynamical chiral symmetry breaking (DCSB) in Quantum Chromodynamics (QCD) are encoded in the non-perturbative correlation functions of quarks and gluons. Functional methods, the Dyson--Schwinger (DSE) and Bethe--Salpeter (BSE) equations and the functional renormalization group (fRG), compute these correlation functions and the hadrons built from them; see Refs.~\cite{Roberts:1994dr,Alkofer:2000wg,Maris:2003vk,Fischer:2006ub,Pawlowski:2005xe,Bashir:2012fs,Eichmann:2016yit,Huber:2018ned,Dupuis:2020fhh,Eichmann:2025wgs} for reviews.

A central challenge within the DSE/BSE framework is the construction of systematic truncations that move beyond phenomenological modelling while preserving the Ward--Green--Takahashi and Slavnov--Taylor identities of the underlying field theory. Historically, truncations have developed along two complementary avenues: bottom-up and top-down~\cite{Alkofer:2000wg,Binosi:2014aea}. In the bottom-up Rainbow--Ladder (RL) truncation~\cite{Maris:1997tm,Maris:1999nt}, non-Abelian vertex dynamics are absorbed into an effective vector--vector exchange $\gamma^\mu \otimes \gamma^\mu$ calibrated to pion and $\rho$-meson properties. Because the bare vertex is momentum-independent, RL satisfies the axial-vector Ward--Takahashi identity (axWTI) automatically~\cite{Munczek:1994zz,Bender:1996bb} and describes ground-state pseudoscalar and vector mesons accurately. Lacking non-vector Dirac covariants and momentum-dependent spin--orbit repulsion, however, RL fails systematically in scalar, axial-vector, radially excited, and exotic channels~\cite{Fischer:2009jm,Chang:2009zb,Qin:2011xq,Williams:2015cvx}.

Moving beyond RL from the top down requires the dressed quark--gluon vertex $\Gamma_{qg}$ and three-gluon vertex $\Gamma_{3g}$, which link the quark gap equation to the non-Abelian gauge dynamics~\cite{Alkofer:2008tt,Williams:2014iea,Cyrol:2017ewj,Bermudez:2017bpo,Oliveira:2018fkj,Gao:2021wun,Aguilar:2024ciu,Wieland:2026iml}. Once $\Gamma_{qg}$ acquires non-trivial momentum and Dirac--Lorentz structure, maintaining chiral consistency between the quark gap equation and the meson BSE becomes non-trivial. Early skeleton expansions cut the quark self-energy diagram by diagram~\cite{Munczek:1994zz,Bender:1996bb,Bender:2002as,Watson:2004kd,Bhagwat:2004hn,Fischer:2009jm,Williams:2009wx}, whereas Ward-identity-first approaches~\cite{Chang:2009zb,Chang:2010hb,Chang:2011ei,Chang:2011vu,Qin:2020jig,Xu:2022kng} sought instead to reconstruct an effective BSE kernel algebraically from the longitudinal axWTI for a prescribed vertex ansatz.

The $n$-particle irreducible ($n$PI) effective action~\cite{Cornwall:1974vz,Berges:2004pu,Carrington:2004sn,Carrington:2010qq} provides a variational starting point. Legendre transformations with respect to composite sources make propagators and vertices independent variables of a single functional $\Gamma[\Phi]$. Truncating $\Gamma[\Phi]$ at loop order $L$ generates a closed, Bose- and charge-conjugation-symmetric system of equations of motion free of double counting~\cite{Williams:2015cvx}. The price is that the vertices in these equations are not those of the 1PI hierarchy, and that the bound-state stability problem is governed by the total derivative along the stationary manifold; replacing it by a partial derivative at fixed vertices is not a consistent truncation of the action, but discards an intrinsic part of the linear response. Both points have been a recurring issue in applications to QCD~\cite{Williams:2015cvx,Binosi:2016rxz,Miramontes:2025imd,Ferreira:2025wpu}, including recent partial-derivative 3PI and 4PI bound-state formulations~\cite{Huber:2025kwy,Huber:2025cbd,Wessely:2026cqq}; see also Ref.~\cite{Carrington:2011dw}. With current algorithms and hardware, moving from the two-loop 2PI action (effectively RL) to the three- and four-loop 3PI quark sector is computationally within reach and no longer requires ad-hoc kernel reconstructions. For top-down studies beyond RL, it offers a natural new baseline, even where RL remains more practical for rapid exploratory phenomenology.

In this article we show how the $n$PI effective action must be differentiated so that the pion remains massless, what this requires of the quark sector, and what it leaves open in the gauge sector. The argument rests on three steps. \emph{Internal and external vertices:} distinguishing the variational vertices of $\Gamma[\Phi]$ from 1PI Green's functions separates the explicit loop truncation from the infinite ladders resummed by the inverse Hessian. \emph{Consistent cutting:} differentiating the gap equation totally along the stationary vertex equation---combining ladder exchange with the linear response $\delta\Gamma_{qg}$---preserves the flavour non-singlet axWTI at any $n$PI truncation and loop order, for any total momentum, and for arbitrary quark masses. \emph{An adjustable gauge sector:} because the pure-glue response decouples in the flavour non-singlet channel (and in all channels when quenched), separating the gauge and quark actions in quenched QCD lets the gluon propagator, three- and four-gluon vertices, and coupling enter as external inputs without breaking chiral symmetry. We solve the quark propagator and full transverse quark--gluon vertex of the four-loop 3PI action (omitting the negligible $K_{3,3}$ topology; Sec.~\ref{sec:truncation}) self-consistently for three gauge inputs: the four-loop 3PI gauge sector of the companion paper~\cite{PaperIb} (whose decoupling-family boundary values and momentum scale are matched to quenched lattice data), the same gauge sector with a one-parameter four-gluon vertex model that brings $f_\pi$ to its physical scale, and, for comparison, lattice propagators. In the pion Bethe--Salpeter equation, we solve for the complete internal quark--gluon vertex response $\delta\Gamma_{qg}$, retaining all $24$ transverse tensor structures and their full dependence on all five Lorentz invariants at $P \neq 0$ (eight structures and three invariants at $P = 0$).

The paper is organized as follows. Section~\ref{sec:npi_formalism} introduces the 3PI effective action and contrasts internal variational vertices with external Green's functions. Section~\ref{sec:axwti} derives the Bethe--Salpeter kernel by implicit differentiation, shows its cuts explicitly, and obtains the massless pion. Section~\ref{sec:modelling} explains why the gauge sector is an adjustable input, states the rules for consistent approximations, and specifies the three inputs used here. Section~\ref{sec:quark} presents the self-consistent quark sector and traces dynamical mass generation to the non-Abelian chromomagnetic vertex structures. Section~\ref{sec:pion} demonstrates the Goldstone pion numerically and quantifies the role of the vertex response, before we conclude in Sec.~\ref{sec:outlook}. The appendices collect conventions and the quark--gluon vertex (\ref{app:conventions}), the proof of the flavour non-singlet axWTI at finite momentum and for arbitrary quark masses, its relation to earlier proofs, and the consequences of approximate vertex equations (\ref{app:axwti_proof}), and numerical details (\ref{app:numerics}).

\section{The $n$PI Effective Action: Internal vs.\ External Vertices}
\label{sec:npi_formalism}

\subsection{The 3PI Effective Action and Its Quark Sector}

Whereas the 1PI effective action $\Gamma_{\mathrm{1PI}}[\phi] = W[J] - J_i \phi_i$ generates an open tower of coupled DSEs for $G_{(n)} = \delta^n\Gamma_{\mathrm{1PI}}/\delta\phi_1\cdots\delta\phi_n$, Legendre transforming with respect to bilocal and trilocal sources~\cite{Cornwall:1974vz,Berges:2004pu,Carrington:2010qq} yields the 3PI effective action $\Gamma[\phi, \Delta, U]$, where $\Delta = \{S, D, D_{\mathrm{gh}}\}$ denotes the dressed quark, gluon, and Faddeev--Popov ghost propagators, and $U = \{\Gamma_{qg}, \Gamma_{3g}, \Gamma_{c\bar{c}g}\}$ collects the primitively divergent three-point vertices. At vanishing background fields ($\phi = 0$), the Euclidean 3PI functional of QCD reads
\begin{align}
  \Gamma[S, \Psi] &= -\Tr\ln S^{-1} - \Tr\big(S_0^{-1} S\big) \nonumber\\
  &\quad + \Gamma_{\mathrm{kin}}[D, D_{\mathrm{gh}}] + \Gamma_{\mathrm{int}}[S, \Psi]\;,
  \label{eq:gamma_3pi}
\end{align}
where $\Psi \equiv (D, D_{\mathrm{gh}}, \Gamma_{qg}, \Gamma_{3g}, \Gamma_{c\bar{c}g})$ collects the remaining propagators and vertices, $\Gamma_{\mathrm{kin}}$ contains the one-loop terms of gluons and ghosts, and $\Gamma_{\mathrm{int}}$ all vacuum graphs with two or more loops. We need only one property of $\Gamma_{\mathrm{int}}$ here: every quark line in its graphs is closed, and is a trace in which quark propagators and quark--gluon vertices (bare or dressed) alternate. The pure-glue graphs contain no quark line, and their explicit form does not enter the arguments of this paper; they are given in Ref.~\cite{PaperIb} together with their equations of motion.

\begin{figure*}[t]
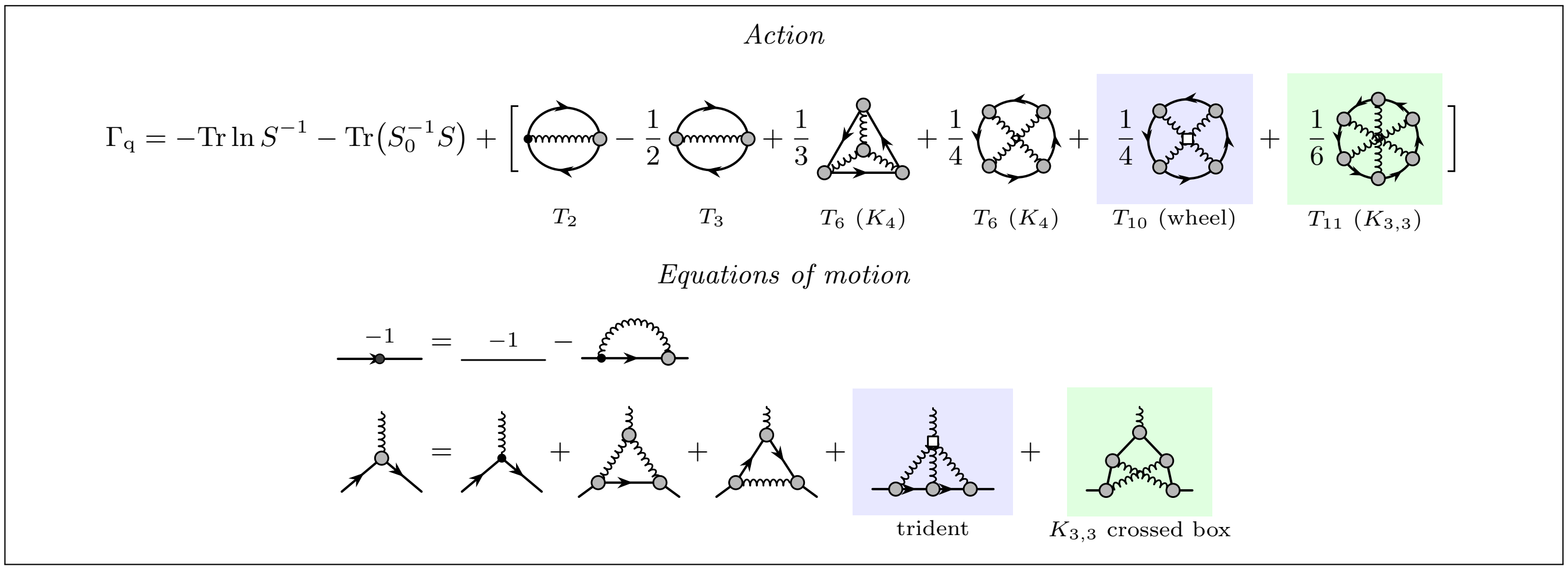

  \renewcommand{\feynmag}{1.22}
  \setlength{\fboxsep}{6pt}
  \fbox{\begin{minipage}{0.965\textwidth}
  \emph{Action}
  \sbox0{\fourl{\frac14\,\BubWheelQBare[0.56]}}%
  \begin{equation*}
    \Gamma_{\mathrm{q}} = -\Tr\ln S^{-1} - \Tr\big(S_0^{-1}S\big)
    + \bigg[\,\underset{\text{\scriptsize $T_2$}}{\vphantom{\usebox0}\BubSunsetQBare[0.54]} - \frac12\,\underset{\text{\scriptsize $T_3$}}{\vphantom{\usebox0}\BubSunsetQ[0.54]}
    + \frac13\,\underset{\text{\scriptsize $T_6$ ($K_4$)}}{\vphantom{\usebox0}\BubKFourQ[0.60]} + \frac14\,\underset{\text{\scriptsize $T_6$ ($K_4$)}}{\vphantom{\usebox0}\BubKFourQAb[0.56]} + \underset{\text{\scriptsize $T_{10}$ (wheel)}}{\usebox0} + \underset{\text{\scriptsize $T_{11}$ ($K_{3,3}$)}}{\fourlomitted{\frac16\,\BubKThreeThreeQ[0.56]}}\,\bigg]
  \end{equation*}
  \emph{Equations of motion}
  \begin{align*}
    \PropQInv[0.60] &= \PropQBareInv[0.60] - \SEQuarkGap[0.60] \\[3pt]
    \VtxQGDressed[0.60] &= \VtxQGBare[0.60] + \DiagTriNAQ[0.60] + \DiagTriAbQ[0.60] + \underset{\text{\scriptsize trident}}{\fourl{\DiagTridentQBare}} + \underset{\text{\scriptsize $K_{3,3}$ crossed box}}{\fourlomitted{\DiagCrossBoxQ[0.60]}}
  \end{align*}
  \end{minipage}}
  \caption{The quark sector: one-quark-loop graphs of the 3PI effective action through four loops and their equations of motion (topology labels $T_k$ follow Fig.~1 of Ref.~\cite{PaperIb}). Four-loop terms appear on blue (retained) and green ($K_{3,3}$, dropped; Sec.~\ref{sec:truncation}) backgrounds; without them one recovers the three-loop action. Solid (curly) lines denote dressed quarks (gluons); shaded circles, dots, and open squares denote dressed three-point, bare three-point, and bare four-gluon vertices. Closed-quark-loop signs are explicit, and gluon propagators and $\Gamma_{3g}$ are inputs.}
  \label{fig:model}
\end{figure*}

The part of the action with exactly one quark loop is shown in Fig.~\ref{fig:model} through four loops. Its two-loop graphs combine the bare and the dressed vertex as required by the Legendre transformation,
\begin{equation}
  \Gamma_{2,qg}^{(0)}[S, D, \Gamma_{qg}]
  = \frac{1}{2}\Tr\!\Big[ S\,\big(2\Gamma_{qg}^{(0)} - \Gamma_{qg}\big)\, S\, \Gamma_{qg}\, D \Big]\;,
  \label{eq:legendre_sunset}
\end{equation}
and from three loops on only dressed quark--gluon vertices appear.

Stationarity of $\Gamma[S, \Psi]$ with respect to every variational coordinate determines the vacuum correlation functions:
\begin{equation}
  \frac{\delta\Gamma[S,\Psi]}{\delta S} = 0\;, \qquad
  E_A(S, \Psi) \equiv \frac{\delta\Gamma[S,\Psi]}{\delta \Psi_A} = 0\;.
  \label{eq:eom_stationarity}
\end{equation}
For the quark propagator and the quark--gluon vertex, these are the equations of motion in Fig.~\ref{fig:model}. Each graph carries its Feynman-rule factors, so that the loop in the propagator equation equals $-\Sigma$ with $S^{-1} = S_0^{-1} + \Sigma$. At three loops, the vertex equation contains the non-Abelian and the Abelian triangle; the four-loop action adds a trident with one bare four-gluon vertex, and the non-planar $K_{3,3}$ crossed box (topology $T_{11}$ in Fig.~1 of Ref.~\cite{PaperIb}). A second $T_{11}$ quark graph containing two three-gluon vertices ($\Gamma_{3g}^2\,\Gamma_{qg}^4$) has vanishing colour factor $f^{abe}f^{ecd}\tr(T^a T^c T^b T^d) = 0$ for every $SU(N_c)$ across all vacuum and single-field cuts and is therefore omitted from Fig.~\ref{fig:model}.

For every graph with closed quark lines, the number of quark propagators equals the number of quark--gluon vertices, and from three loops on all of these vertices are dressed. Any subset $\mathcal{T}$ of $\Gamma_{\mathrm{int}}$ from three loops on therefore obeys
\begin{equation}
  S\,\frac{\delta\mathcal{T}}{\delta S^T} = \frac{\delta\mathcal{T}}{\delta\Gamma_{qg}}\,\Gamma_{qg}\;,
  \label{eq:counting}
\end{equation}
where the gluon index and internal quark index are contracted, leaving the two outer quark indices open. With the vertex equation and Eq.~\eqref{eq:legendre_sunset}, Eq.~\eqref{eq:counting} reduces the gap equation to the form with one bare vertex shown in Fig.~\ref{fig:model},
\begin{equation}
  \Sigma = g^2 C_F\,Z_{1F}\,\gamma^\mu S\,\Gamma_{qg}^\nu D_{\mu\nu}\;,
  \label{eq:one_bare}
\end{equation}
where $\ii g T^a$ is factored out of $\Gamma_{qg}^\nu$ (Appendix~\ref{app:conventions}), $C_F = 4/3$, and the loop integral is implied. Higher-loop graphs enter the gap equation only through $\Gamma_{qg}$.

\subsection{Internal Variational Vertices vs.\ External Green's Functions}

The vertices $U \in \Psi$ of a truncated $n$PI action are \emph{internal} variational variables and must be distinguished from the \emph{external} amputated correlation functions $U_{\mathrm{ext}}$~\cite{Berges:2004pu,Carrington:2010qq,Carrington:2011dw,Carrington:2013koa}. Defining the physical 1PI functional along the stationary manifold,
\begin{equation}
  \Gamma_{\mathrm{1PI}}[\phi] \equiv \Gamma\big[\phi, \Delta[\phi], U[\phi]\big]\;, \qquad
  \frac{\delta\Gamma}{\delta\Delta} = \frac{\delta\Gamma}{\delta U} = 0\;,
  \label{eq:gamma_1pi_def}
\end{equation}
one finds that the quark two-point function matches the inverse variational propagator identically,
\begin{equation}
  \left.\frac{\delta^2\Gamma_{\mathrm{1PI}}}{\delta\psi\,\delta\bar{\psi}}\right|_{\phi=0} = S^{-1}\;,
  \label{eq:two_pt_match}
\end{equation}
for the quark components $\psi, \bar{\psi}$ of $\phi$, whereas a third derivative with respect to $\phi$ acts through $\Delta[\phi]$ and $U[\phi]$ via the chain rule~\cite{Berges:2004pu,Carrington:2013koa}. At truncation order $L$, $U_{\mathrm{ext}}$ and $U$ agree perturbatively through $\mathcal{O}(g^{2L-3})$ but diverge starting at $\mathcal{O}(g^{2L-1})$: $U$ contains only the explicit topologies with up to $L-2$ loops of its equation of motion (Fig.~\ref{fig:model}), whereas $U_{\mathrm{ext}}$ resums infinite $s$-, $t$-, and $u$-channel Bethe--Salpeter ladders via the inverse Hessian of $\Gamma[S,\Psi]$.

Local gauge symmetries and global flavour symmetries behave differently under a loop truncation of $\Gamma$. \emph{Local BRST / Slavnov--Taylor identities:} because local gauge transformations act non-linearly on the gauge fields, formal order-counting theorems~\cite{Arrizabalaga:2002hn,Carrington:2003ut} protect the scalar stationary value of $\Gamma$ only up to $\mathcal{O}(g^{2L})$. Individual truncated Green's functions admit higher-order Slavnov--Taylor residuals~\cite{Reinosa:2006cm,York:2012ib}, and nested subdivergences beyond 2PI require consistent multiplicative renormalization~\cite{Berges:2005hc,Carrington:2019fwp}.

\emph{Linearly realized global chiral symmetry:} global $U(1)_V$ and flavour non-singlet $SU(N_f)_L \times SU(N_f)_R$ rotations act linearly and homogeneously on $S$ and $\Gamma_{qg}$ while leaving pure-glue fields inert. Every closed quark trace in $\Gamma_{\mathrm{int}}$ is therefore strictly invariant at every finite loop order $L$. Unlike scalar $O(N)$ CJT/3PI theories where spontaneous symmetry breaking produces an elementary condensate $\phi_0 \neq 0$ requiring external symmetry-improvement constraints~\cite{Pilaftsis:2013xna,Brown:2015xma}, DCSB in QCD occurs via a composite bilinear condensate $\langle\bar{\psi}\psi\rangle = -\Tr S \neq 0$ at $\psi = 0$. Consequently, the external Bethe--Salpeter pion is guaranteed to be an exact massless Goldstone boson at every loop order $L$, provided the BSE kernel is constructed by total differentiation of the gap equation (Sec.~\ref{sec:axwti}).

\section{Consistent Cutting: The Bethe--Salpeter Kernel and the Axial WTI}
\label{sec:axwti}

\subsection{The Kernel as a Total Derivative}

The argument of this section holds for any $n$PI effective action $\Gamma[S,\Psi]$, where $\Psi$ collects all variational coordinates other than the quark propagator. We write it for the 3PI action, whose only coordinate with quark legs in $\Psi$ is the quark--gluon vertex.

Under an infinitesimal global flavour non-singlet axial rotation with generator $\lambda^a/2$ ($a = 1,\dots,N_f^2-1$), the dressed quark propagator and internal quark--gluon vertex transform with opposite signs,
\begin{align}
  \delta_5^a S(k) &= \ii\,\Big\{ \frac{\lambda^a}{2}\gamma_5,\, S(k) \Big\}\;, \nonumber\\
  \delta_5^a \Gamma_{qg}^\mu(p,q) &= -\ii\,\Big\{ \frac{\lambda^a}{2}\gamma_5,\, \Gamma_{qg}^\mu(p,q) \Big\}\;,
  \label{eq:chiral_trans}
\end{align}
while all pure Yang--Mills fields are invariant ($\delta_5^a D = \delta_5^a D_{\mathrm{gh}} = \delta_5^a \Gamma_{3g} = \delta_5^a \Gamma_{c\bar{c}g} = 0$). Because every quark loop in $\Gamma_{\mathrm{int}}$ is a closed Dirac--flavour trace of alternating $S$ and $\Gamma_{qg}$ factors ($\gamma_5^2 = \mathbf{1}$), $\Gamma_{\mathrm{int}}$ satisfies the identity
\begin{equation}
  \delta_5^a \Gamma_{\mathrm{int}}[S, \Psi]
  = \frac{\delta\Gamma_{\mathrm{int}}}{\delta S}\cdot \delta_5^a S
  + \frac{\delta\Gamma_{\mathrm{int}}}{\delta \Psi_A}\cdot \delta_5^a \Psi_A \equiv 0\;.
  \label{eq:chiral_invariance}
\end{equation}

To obtain the meson Bethe--Salpeter kernel, we solve $E_A(S, \Psi) = \delta\Gamma/\delta\Psi_A = 0$ implicitly for $\Psi = \Psi[S]$. On the reduced action $\Gamma_{\mathrm{red}}[S] \equiv \Gamma[S, \Psi[S]]$, Munczek's relation~\cite{Munczek:1994zz} requires the \emph{total} derivative of the self-energy with respect to $S$. By the implicit function theorem, the four-point kernel $K \equiv \dd\Sigma/\dd S$ is
\begin{equation}
  K = \frac{\dd\Sigma(S, \Psi[S])}{\dd S}
  = \frac{\partial\Sigma}{\partial S}
  + \frac{\partial\Sigma}{\partial\Psi_A}\,\frac{\delta\Psi_A}{\delta S}\;,
  \label{eq:total_deriv}
\end{equation}
where differentiating $E_A(S, \Psi[S]) = 0$ fixes the linear response of $\Psi$,
\begin{align}
  \frac{\partial E_A}{\partial S}
  + \frac{\partial E_A}{\partial\Psi_B}\,\frac{\delta\Psi_B}{\delta S} &= 0 \nonumber\\
  \Longrightarrow\quad
  \frac{\delta\Psi_B}{\delta S}
  &= -\left(\frac{\partial^2\Gamma}{\partial\Psi\partial\Psi}\right)^{-1}_{BA}
  \frac{\partial^2\Gamma}{\partial\Psi_A\partial S}\;.
  \label{eq:implicit_psi}
\end{align}
Substituting Eq.~\eqref{eq:implicit_psi} into Eq.~\eqref{eq:total_deriv} gives the kernel in Schur-complement form,
\begin{equation}
  K = \frac{\partial\Sigma}{\partial S}
  - \frac{\partial\Sigma}{\partial\Psi_A}
  \left(\frac{\partial^2\Gamma}{\partial\Psi_A\partial\Psi_B}\right)^{-1}
  \frac{\partial^2\Gamma}{\partial\Psi_B\partial S}\;.
  \label{eq:schur_kernel}
\end{equation}

For $N_f$ degenerate flavours ($S \propto \mathbf{1}_F$), the closed quark-loop flavour trace $\tr_F(\lambda^a) = 0$ in any flavour non-singlet channel ($a \neq 0$) makes the linear response of all pure-glue variables ($\delta D, \delta D_{\mathrm{gh}}, \delta\Gamma_{3g}, \delta\Gamma_{c\bar{c}g}$) vanish identically, even in unquenched QCD; in the quenched theory they vanish in the flavour-singlet channel as well because closed quark loops are absent from the gauge sector. Within the quenched or flavour non-singlet 3PI framework considered here, Eq.~\eqref{eq:schur_kernel} therefore reduces to ladder exchange plus a single auxiliary vertex response function, $\delta\Gamma_{qg}$. By contrast, unquenched flavour-singlet channels---where closed quark loops are retained and $\tr_F(\lambda^0) \neq 0$---require additional response functions for the gauge propagators and vertices in Eq.~\eqref{eq:schur_kernel}, and from 4PI on, higher vertices with quark legs contribute further response functions as well.

Writing the vertex equation of Fig.~\ref{fig:model} in fixed-point form,
\begin{equation}
  \Gamma_{qg} = Z_{1F}\gamma + \Lambda_{qg}[S, \Gamma_{qg}]\;,
  \label{eq:qgv_fixedpt}
\end{equation}
Eq.~\eqref{eq:implicit_psi} becomes the linear equation for the vertex response $\delta\Gamma_{qg}$,
\begin{equation}
  \left(\mathbf{1} - \frac{\partial\Lambda_{qg}}{\partial\Gamma_{qg}}\right)\delta\Gamma_{qg}
  = \frac{\partial\Lambda_{qg}}{\partial S}\,\delta S\;.
  \label{eq:aux_response}
\end{equation}
For an amputated meson amplitude $\Gamma_M(k; P)$ at total momentum $P$, $\delta S(k; P) = -S(k_+)\Gamma_M(k; P)S(k_-)$ with $k_\pm = k \pm P/2$. The kernel acts on $\Gamma_M$ through $\mathcal{K}[\Gamma_M] \equiv -K\big[S\,\Gamma_M S\big] = \big(\mathcal{K}_{\mathrm{ladder}} + \mathcal{K}_{\mathrm{aux}}\big)\Gamma_M$, and the homogeneous Bethe--Salpeter equation reads
\begin{equation}
  \lambda(P^2)\,\Gamma_M = \big(\mathcal{K}_{\mathrm{ladder}} + \mathcal{K}_{\mathrm{aux}}\big)\,\Gamma_M\;,
  \label{eq:bse_resolvent}
\end{equation}
illustrated diagrammatically in the first line of Fig.~\ref{fig:cuts}, where $\mathcal{K}_{\mathrm{ladder}}$ cuts the explicit internal quark propagator of the gap equation, while $\mathcal{K}_{\mathrm{aux}}$ feeds the vertex response $H \equiv \delta\Gamma_{qg}$ solved from Eq.~\eqref{eq:aux_response} back into $\partial\Sigma/\partial\Gamma_{qg}$.

\subsection{The Cuts in Explicit Form}
\label{sec:cuts}

\begin{figure*}[t]
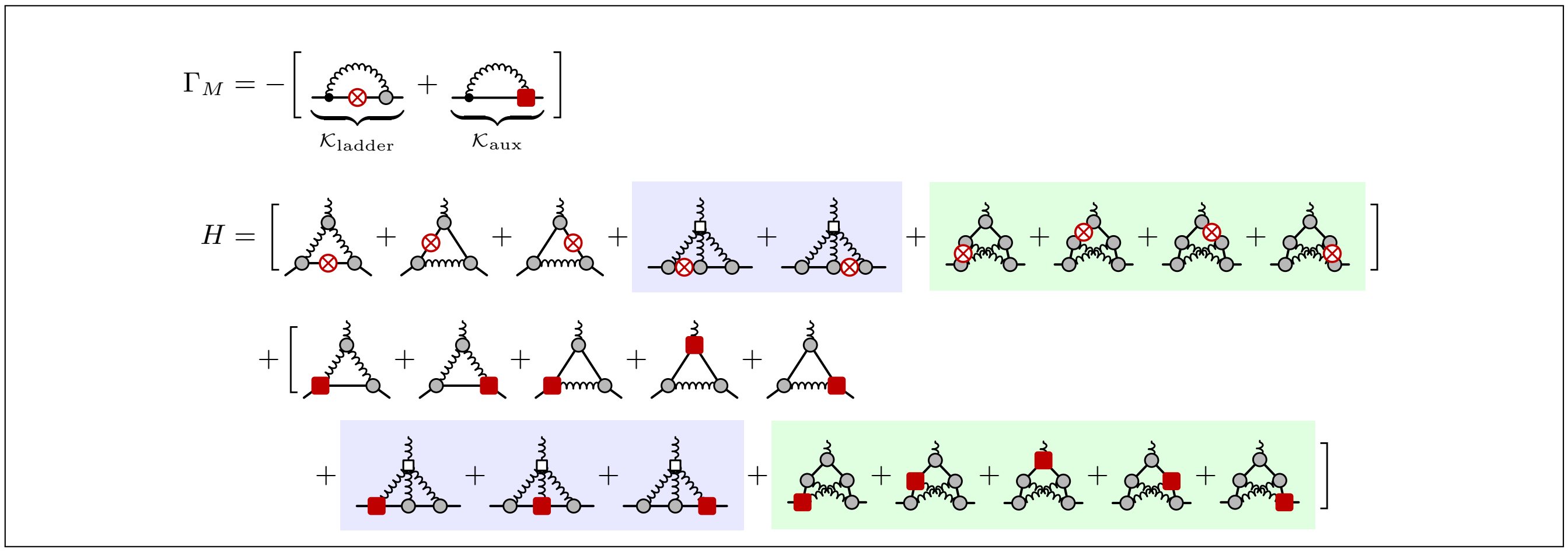

  \centering
  \renewcommand{\feynmag}{0.84}
  \setlength{\fboxsep}{5pt}
  \fbox{\begin{minipage}{0.965\textwidth}
  \medmuskip=1.8mu
  \begin{align*}
    \Gamma_M &= -\bigg[\,
      \underbrace{\CutGap{\node[cutS] at (0,0) {};}}_{\mathcal{K}_{\mathrm{ladder}}}
      \;+\; \underbrace{\CutGap{\node[cutH] at (0.52,0) {};}}_{\mathcal{K}_{\mathrm{aux}}}\,\bigg] \\[5pt]
    H &= \bigg[\,\CutNA{\node[cutS] at (0,-0.36) {};}
      + \CutAb{\node[cutS] at (-0.24,0.01) {};}
      + \CutAb{\node[cutS] at (0.24,0.01) {};}
      + \fourl{\CutTri{\node[cutS] at (-0.29,-0.44) {};}
      + \CutTri{\node[cutS] at (0.29,-0.44) {};}}
      + \fourlomitted{\CutCrossBox{\node[cutS] at (-0.47,-0.21) {};}
      + \CutCrossBox{\node[cutS] at (-0.21,0.24) {};}
      + \CutCrossBox{\node[cutS] at (0.21,0.24) {};}
      + \CutCrossBox{\node[cutS] at (0.47,-0.21) {};}}\,\bigg] \\[5pt]
    &\quad + \bigg[\,\CutNA{\node[cutH] at (L) {};}
      + \CutNA{\node[cutH] at (R) {};}
      + \CutAb{\node[cutH] at (L) {};}
      + \CutAb{\node[cutH] at (T) {};}
      + \CutAb{\node[cutH] at (R) {};} \\[3pt]
    &\qquad\quad + \fourl{\CutTri{\node[cutH] at (-0.58,-0.44) {};}
      + \CutTri{\node[cutH] at (0,-0.44) {};}
      + \CutTri{\node[cutH] at (0.58,-0.44) {};}}
      + \fourlomitted{\CutCrossBox{\node[cutH] at (LB) {};}
      + \CutCrossBox{\node[cutH] at (LU) {};}
      + \CutCrossBox{\node[cutH] at (T) {};}
      + \CutCrossBox{\node[cutH] at (RU) {};}
      + \CutCrossBox{\node[cutH] at (RB) {};}}\,\bigg]
  \end{align*}
  \end{minipage}}
  \caption{The complete set of cuts for the equations of motion of Fig.~\ref{fig:model} at $\lambda = 1$, representing Eq.~\eqref{eq:bse_resolvent} (first line, with the overall minus sign included in $\mathcal{K}_{\mathrm{ladder}}$ and $\mathcal{K}_{\mathrm{aux}}$) and Eq.~\eqref{eq:H_cuts}. A crossed red circle is the varied propagator $\delta S = -S\,\Gamma_M S$ on a quark line, and a red square is the vertex response $H = \delta\Gamma_{qg}$. First line: cuts of the gap equation. Second line: quark cuts of the vertex equation, $(\partial\Lambda_{qg}/\partial S)\,\delta S$. Last two lines: cuts of the internal vertices, $(\partial\Lambda_{qg}/\partial\Gamma_{qg})\,H$. Terms on a blue background arise from the four-loop trident; terms on a green background arise from the four-loop $K_{3,3}$ crossed box and are dropped in the numerical solutions (Sec.~\ref{sec:truncation}). A ladder kernel keeps the first graph only.}
  \label{fig:cuts}
\end{figure*}

Writing the vertex-response equation~\eqref{eq:aux_response} in fixed-point form,
\begin{equation}
  H = \frac{\partial\Lambda_{qg}}{\partial S}\,\delta S
    + \frac{\partial\Lambda_{qg}}{\partial\Gamma_{qg}}\,H\;,
  \label{eq:H_cuts}
\end{equation}
Figure~\ref{fig:cuts} displays Eqs.~\eqref{eq:bse_resolvent} and~\eqref{eq:H_cuts} graph by graph. In every equation of motion each quark propagator is replaced once by $\delta S$, and each dressed quark--gluon vertex once by its response $H$. For the gap equation, this gives the ladder graph and the graph with $H$. For the one-loop graphs of the vertex equation, it gives three graphs with a cut quark line and five with a cut vertex. The four-loop trident adds two and three more, while the neglected $K_{3,3}$ crossed box would add four and five more (green boxes). The equation for $H$ is linear, and its solution resums the vertex cuts to all orders.

Two features of Fig.~\ref{fig:cuts} determine the rest of the paper. First, the set of cuts is fixed once the equations of motion are chosen. A kernel with the ladder graph alone treats $\Gamma_{qg}$ as if it did not depend on $S$, although the vertex equation says that it does. Second, no cut passes through a gluon line, a three-gluon vertex, or a four-gluon vertex. The gauge sector appears in the same way in the equations of motion and in the kernel, as a coefficient. This is the diagrammatic reason why it can be adjusted freely (Sec.~\ref{sec:modelling}).

\subsection{The Massless Pion}

At $P = 0$ in the chiral limit ($m_q = 0$), differentiating $\delta_5^a \Gamma_{\mathrm{red}}[S] = 0$ once more with respect to $S$ (Appendix~\ref{app:axwti_proof}) gives
\begin{equation}
  \{\gamma_5, \Sigma(k)\} = -K(P=0)\big[\{\gamma_5, S\}\big]\;.
  \label{eq:axwti_sigma}
\end{equation}
For $S^{-1}(k) = \ii\slashed{k}A(k^2) + B(k^2)$, the chiral anticommutators read
\begin{align}
  \{\gamma_5, S(k)\} &= 2 S(k)\,\gamma_5 B(k^2)\,S(k)\;, \nonumber\\
  \{\gamma_5, \Sigma(k)\} &= 2\gamma_5 B(k^2)\;,
  \label{eq:chiral_anticomm}
\end{align}
so the pseudoscalar amplitude $\Gamma_\pi(k; 0) \propto \gamma_5 B(k^2)$ is an exact unit-eigenvalue solution of Eq.~\eqref{eq:bse_resolvent}:
\begin{equation}
  \big(\mathcal{K}_{\mathrm{ladder}} + \mathcal{K}_{\mathrm{aux}}\big)\big|_{P=0}\big[\gamma_5 B(k^2)\big]
  = \gamma_5 B(k^2)\;,
  \label{eq:exact_goldstone}
\end{equation}
which implies $\lambda_\pi(0) = 1$ whenever a non-trivial solution $B(p^2) \neq 0$ exists (in the Wigner phase $B \equiv 0$, Eq.~\eqref{eq:exact_goldstone} holds trivially). The axWTI at $P \neq 0$ and for $m_q \neq 0$~\cite{Maris:1997hd} follows from a local chiral rotation and is derived in Appendix~\ref{app:axwti_finite_p}. Replacing $\delta_5^a$ by a local vector flavour transformation,
\begin{equation}
  \delta_V^a S(k; Q) = \ii\left[\frac{\lambda^a}{2}S(k_-) - S(k_+)\frac{\lambda^a}{2}\right]\;,
  \label{eq:vector_trans}
\end{equation}
in the inhomogeneous BSE for $\Gamma_\mu$ yields the exact vector Ward--Takahashi identity,
\begin{equation}
  Q_\mu \Gamma_\mu(k; Q) = S^{-1}(k_+) - S^{-1}(k_-)\;,
  \label{eq:vector_wti}
\end{equation}
and, in the limit $Q \to 0$, the differential Ward identity
\begin{equation}
  \Gamma_\mu(k; 0) = \frac{\partial S^{-1}(k)}{\partial k_\mu}\;.
  \label{eq:diff_ward}
\end{equation}

The proof of the axWTI uses only the chiral invariance of each graph, the derivation of all equations and of the kernel from the same action, and, at $P \neq 0$, the shift of loop momenta (Appendix~\ref{app:axwti_finite_p}). It therefore holds at every $n$ and every loop order $L$, for any subset of graphs retained in $\Gamma$, at any total momentum $P$, and for arbitrary quark masses ($2m_q \to m_f + m_{f'}$ in Eq.~\eqref{eq:app_axwti_full} for $f \neq f'$). At 2PI, $\Psi$ contains no variable with quark legs and $\mathcal{K}_{\mathrm{aux}} = 0$; from 4PI on, vertices such as $\Gamma_{q\bar{q}gg}$ and $\Gamma_{4q}$ join $\Psi$, rotating with one factor $U^\dagger$ per quark leg, and add their responses to $\mathcal{K}_{\mathrm{aux}}$. The gluon and ghost functions, the coupling, and the renormalization constants enter as inert coefficients and need not satisfy Slavnov--Taylor identities; for degenerate flavours (and in off-diagonal channels $f \neq f'$ for unequal masses), the flavour non-singlet identity also holds in the presence of quark loops, because the gauge sector does not respond there.

The role of $\mathcal{K}_{\mathrm{aux}}$ has been discussed before. In Ref.~\cite{Williams:2015cvx} only the explicit derivative of the 3PI-3L action was kept, and the axWTI was restored by adjusting the vertex projection in the scalar part of the gap equation~\cite{Hagel:Thesis}. The missing graphs were pointed out in Ref.~\cite{Binosi:2016rxz}. Recent work formulates the axial-vector vertex with an auxiliary kernel that corresponds to the 3PI-3L response~\eqref{eq:aux_response}~\cite{Miramontes:2025imd}, or retains a part of it together with a simplified vertex equation~\cite{Ferreira:2025wpu,Ferreira:2026gbe}; Appendix~\ref{app:axwti_relation} compares these formulations with ours. Another approach reconstructs a kernel from the identity for a given vertex~\cite{Chang:2009zb,Qin:2020jig}. Here the kernel is the total derivative~\eqref{eq:total_deriv}, it contains the complete response, and neither the vertex nor the gap equation is adjusted.

\section{The Gauge Sector as an Adjustable Input}
\label{sec:modelling}

\subsection{Two Effective Actions}

The results of Sec.~\ref{sec:axwti} hold for every invariant truncation of the action, but they do not extend to arbitrary changes of the equations of motion. We work with the 3PI action from here on, and neglect quark loops in the gauge sector. Ordering the action by the number of closed quark loops, for $N_f$ degenerate flavours,
\begin{equation}
  \Gamma[S,\Psi] = \Gamma_{\mathrm{YM}}[\mathcal{G}]
  + N_f\,\Gamma_{\mathrm{q}}[S,\Gamma_{qg};\mathcal{G}] + \mathcal{O}(N_f^2)\;,
  \label{eq:two_actions}
\end{equation}
we collect the gauge-sector variables in $\mathcal{G} \equiv (D, D_{\mathrm{gh}}, \Gamma_{3g}, \Gamma_{c\bar{c}g})$. The first term contains no quarks, and the second contains all graphs with exactly one quark loop. In the quenched limit, formally $N_f \to 0$, the stationarity conditions decouple into a hierarchy,
\begin{align}
  \frac{\delta\Gamma_{\mathrm{YM}}}{\delta\mathcal{G}} &= 0\;,
  \label{eq:eom_gauge}\\
  \frac{\delta\Gamma_{\mathrm{q}}}{\delta S}\bigg|_{\mathcal{G}}
  = \frac{\delta\Gamma_{\mathrm{q}}}{\delta\Gamma_{qg}}\bigg|_{\mathcal{G}} &= 0\;,
  \label{eq:eom_quark}
\end{align}
because the back-reaction of the quarks on the gauge sector is of order $N_f$. The quenched theory is thus described by two effective actions. The gauge-sector action determines $\mathcal{G}$ without any knowledge of the quarks. The quark-sector action is a functional of $S$ and $\Gamma_{qg}$ alone, and $\mathcal{G}$ enters it as a fixed external input, together with the coupling and the renormalization constants (only the flavour-singlet channel, which couples to $\mathcal{G}$, loses the axial anomaly and $\eta'$ mass in the quenched limit).

The quark sector uses $\mathcal{G}$ only through Eq.~\eqref{eq:eom_quark}. It never refers to the equations from which $\mathcal{G}$ was obtained. The two actions can therefore be truncated independently, and the input can be taken from a solution of Eq.~\eqref{eq:eom_gauge}, from lattice QCD~\cite{Duarte:2016iko,Boucaud:2017obn}, from the functional renormalization group~\cite{Mitter:2014wpa,Cyrol:2016tym,Cyrol:2017ewj,Dupuis:2020fhh}, or from a parametrization~\cite{Maris:1999nt,Qin:2011dd,Roberts:2007jh}.

\subsection{Rules for the Quark Sector}
\label{sec:rules}

Under a finite flavour non-singlet rotation $U = \exp(\ii\alpha^a\tfrac{\lambda^a}{2}\gamma_5)$, where $S \to USU$ and $\Gamma_{qg} \to U^\dagger\Gamma_{qg}U^\dagger$, solving the vertex equation in Eq.~\eqref{eq:eom_quark} at fixed $\mathcal{G}$ yields a covariant self-energy,
\begin{equation}
  \Sigma[USU;\mathcal{G}] = U^\dagger\,\Sigma[S;\mathcal{G}]\,U^\dagger\;,
  \label{eq:sigma_covariance}
\end{equation}
whose first-order expansion returns the Goldstone condition~\eqref{eq:exact_goldstone} with $K = \dd\Sigma/\dd S|_{\mathcal{G}}$. Within Eq.~\eqref{eq:eom_quark}, four rules summarize which approximations of the quark sector preserve the axWTI:
\begin{enumerate}
  \item \emph{The gauge input is free.} Any $D$, $\Gamma_{3g}$, four-gluon vertex, and coupling may be used; a different or simplified input changes $M(p^2)$ and $f_\pi$, not $m_\pi = 0$.
  \item \emph{Graphs can be dropped from $\Gamma_{\mathrm{q}}$.} Omitting a graph from the quark action removes it simultaneously from the self-energy, vertex equation, and kernel.
  \item \emph{The kernel follows from the equations that are solved.} It is the total derivative of the self-energy, including the response of the vertex equation used with it; cutting only the explicit quark propagator is not sufficient.
  \item \emph{The quark--gluon vertex is not an input.} Because $\Gamma_{qg}$ transforms under chiral rotations, a fixed $\Gamma_{qg}$ with chirally odd dressings violates Eq.~\eqref{eq:sigma_covariance}.
\end{enumerate}
Rules 3 and 4 define consistent cutting; Appendix~\ref{app:approx_eom} discusses approximate vertex equations, where total differentiation still guarantees $m_\pi = 0$ for a covariant $\tilde{\Gamma}_{qg}[S]$, while stationarity properties such as Eq.~\eqref{eq:one_bare} and Hessian symmetry are lost.

\subsection{Quark-Sector Truncation and the Three Inputs Used Here}
\label{sec:truncation}

\emph{Quark sector.} We determine $A(p^2)$, $B(p^2)$, and the eight transverse dressings of the quark--gluon vertex from the equations of Fig.~\ref{fig:model}, in the quenched, flavour non-singlet theory. The vertex is solved with its full dependence on three momentum variables (Appendix~\ref{app:conventions}). We use the four-loop action, whose quark--gluon vertex contains the Abelian triangle, the non-Abelian triangle, and the trident with its four-gluon vertex. For comparison, we also solve the equations without the trident, which is the quark sector of the three-loop action. From the four-loop action we drop the $K_{3,3}$ term (green boxes in Figs.~\ref{fig:model} and~\ref{fig:cuts}); by rule~2 above, omitting it from both the action and the kernel preserves the massless pion exactly. Its colour factor is small ($\tfrac{5}{18}$ vs.\ $\tfrac94$ for the trident), while it is by far the single most expensive diagram, dominating the runtime by roughly a factor of $50$. Including it in a check of the quark sector changes $M(0)$ by less than $1\%$ and the Pagels--Stokar estimate of $f_\pi$~\cite{Pagels:1979hd} by less than $0.5\%$ (both when iterated on the 3PI input with the bare four-gluon vertex and when evaluated on a converged leg-model solution with lattice propagators), while $A(0)$ rises by $4\%$ with the leg model. Given its negligible impact relative to its computational cost, all results below omit it from both the action and the kernel.

\emph{Gauge sector.} The quark equations take five inputs from the gauge sector: the gluon dressing $Z(k^2)$, the transverse three-gluon vertex $\Gamma_{3g}$, the four-gluon vertex in the trident, the coupling, and the renormalization constants $Z_3$ and $\tilde{Z}_3$, which fix $Z_4 = Z_3/\tilde{Z}_3^2$. Any set of these may be inserted. We use three sets:
\begin{itemize}
  \item \emph{3PI.} The solution of the quenched 3PI action in the companion paper~\cite{PaperIb}. It includes all four transverse tensors of $\Gamma_{3g}$ and their full momentum dependence. The four-gluon vertex is bare, $Z_4\Gamma_{4g}^{(0)}$. As in Ref.~\cite{PaperIb}, all its momenta are multiplied by a common factor $1.08$, which matches the momentum scale to quenched lattice data~\cite{Duarte:2016iko}; the gluon and ghost propagators then follow these data with a mean deviation of $2\%$, while the three-gluon vertex exceeds the lattice results around $1\GeV$ by $17$--$19\%$. The factor is fixed in the gauge sector alone. In the chiral limit it only sets the unit of momentum for the quark sector: all masses and $f_\pi$ scale with it, whereas eigenvalues at $P = 0$ and relative contributions do not change (Appendix~\ref{app:conventions}).
  \item \emph{3PI with leg model.} The same as the 3PI input, but with a model for the four-gluon vertex of the trident. Each of its four gluon legs is multiplied by a factor $f(p^2)$, given in Eq.~\eqref{eq:leg_model}.
  \item \emph{Lattice.} For comparison, the gluon and ghost propagators are taken from fits to quenched lattice data~\cite{Duarte:2016iko}. The three-gluon vertex is solved on these propagators with the equations of Ref.~\cite{PaperIb}, and the four-gluon vertex is bare.
\end{itemize}
The leg model replaces the bare vertex by
\begin{align}
  Z_4\Gamma_{4g}^{(0)} &\to Z_4\Gamma_{4g}^{(0)}\prod_{i=1}^{4} f(p_i^2)\;, \nonumber\\
  f(p^2) &= 1 + \frac{4a\,x}{(1+x)^2}\;, \quad x = \frac{p^2}{m_{4g}^2}\;.
  \label{eq:leg_model}
\end{align}
The 3PI and the lattice input contain no parameter that is adjusted to the quark sector. As we show in Sec.~\ref{sec:quark}, they break chiral symmetry, but the resulting $f_\pi$ falls below the chiral-limit phenomenological value $f_\pi^0 \approx 86$--$88\MeV$ ($92\MeV$ at the physical pion mass). The leg model is a simple way to reach this scale. The factor $f$ is one in the infrared and in the ultraviolet, and it has its maximum $1 + a$ at $p = m_{4g}$. We fix $m_{4g}$ to four times the momentum of the gluon peak, $m_{4g} = 3.47\GeV$, and use the strength $a$ as the only parameter; $a = 0.8$ brings $f_\pi$ to this scale ($90\MeV$; $87\MeV$ on the lattice input, where the same rule gives $m_{4g} = 3.4\GeV$). The decay constant is therefore not a prediction for this input. The model is also not a result for the four-gluon vertex: with all four legs at the maximum, it enhances the vertex by a factor of $1.8^4 \approx 10$, far more than its one-loop correction. We do not expect the missing strength to reside solely in the four-gluon vertex; rather, the leg factor serves as a convenient one-parameter knob standing in for attraction omitted from the truncation (higher-loop topologies, higher $n$PI correlations, and unquenched effects). Because $f$ depends on gluon momenta only, the model is a permitted input by rule~1, and it enters the vertex equation and the kernel of the pion alike.

\section{The Quark Sector and the Chromomagnetic Origin of Quark Mass}
\label{sec:quark}

\subsection{Quark Mass for Different Gauge Inputs}

\begin{figure*}[t]
  \centering
  \includegraphics[width=0.90\textwidth]{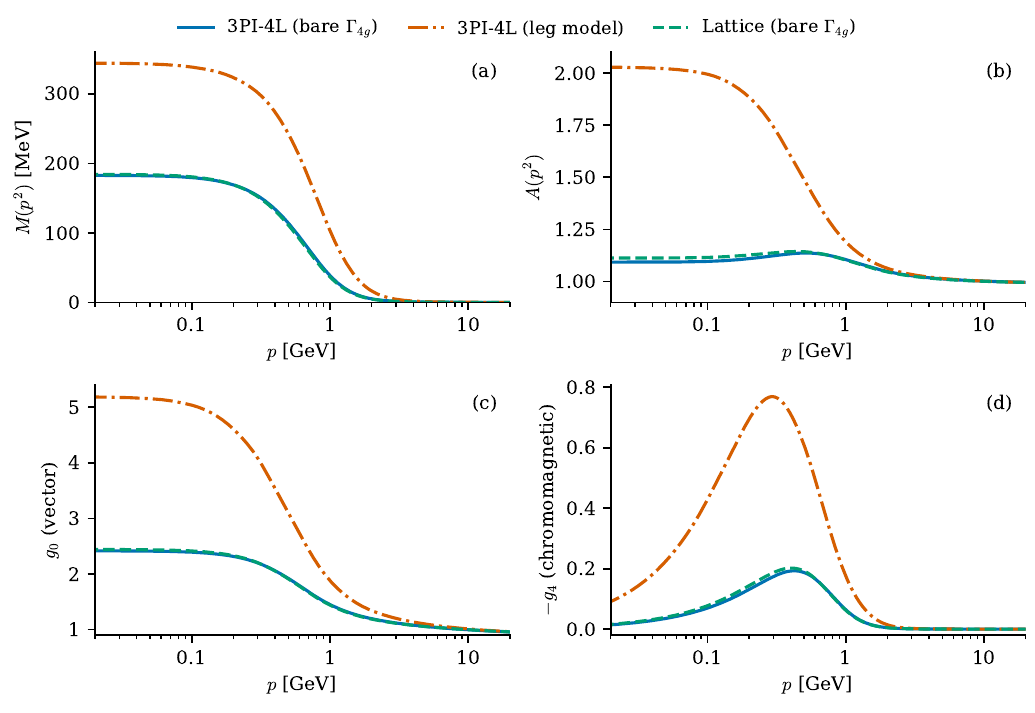}
  \caption{Four-loop 3PI quark sector (with trident, omitting $K_{3,3}$) in the chiral limit on the three gauge inputs of Sec.~\ref{sec:truncation}: (a)~dynamical mass function $M(p^2) = B/A$, (b)~vector dressing $A(p^2)$, and soft-gluon quark--gluon vertex dressings (c)~$g_0$ (vector) and (d)~$-g_4$ (chromomagnetic) of Eq.~\eqref{eq:tau} ($p_{\mathrm{out}}^2 = p_{\mathrm{in}}^2 = p^2$, $k^2 = 10^{-3}p^2$). The curves for the 3PI and the lattice input with the bare four-gluon vertex nearly coincide.}
  \label{fig:quark}
\end{figure*}

We now solve the coupled quark propagator and eight-tensor transverse quark--gluon vertex equations in the chiral limit ($m_q = 0$) with $A(\mu^2) = 1$, $Z_{1F} = Z_2/\tilde{Z}_3$, and no parameter in the quark sector itself. To interpret the vertex dressings shown alongside the propagator in Fig.~\ref{fig:quark}, we expand $\Gamma_{qg}^\mu = \sum_{i=0}^{7} g_i\,\tau_i^\mu$ in the dimensionless transverse basis of Appendix~\ref{app:conventions} (Table~\ref{tab:qg_tensors}). With $K = k/\sqrt{S_0}$, $\bar{p} = (p_{\mathrm{out}} + p_{\mathrm{in}})/(2\sqrt{S_0})$, and $S_0 = (p_{\mathrm{out}}^2 + p_{\mathrm{in}}^2 + k^2)/6$, the three dominant structures are the tree-level vector covariant and two chirally odd spin-flip covariants,
\begin{equation}
  \tau_0^\mu = \gamma_T^\mu\;, \quad
  \tau_3^\mu = \frac{\ii}{2}[\gamma_T^\mu, \slashed{\bar{p}}]\;, \quad
  \tau_4^\mu = \frac{\ii}{2}[\gamma_T^\mu, \slashed{K}]\;,
  \label{eq:tau}
\end{equation}
where $\tau_4^\mu = T^{\mu\alpha}(k)\,\sigma_{\alpha\nu}K^\nu$ ($\sigma_{\mu\nu} = \tfrac{\ii}{2}[\gamma_\mu, \gamma_\nu]$) represents the quark chromomagnetic coupling.

\begin{table}[t]
  \centering
  \caption{Quark sector and pion in the chiral limit for the three gauge inputs of Sec.~\ref{sec:truncation}, contrasting the three-loop quark sector (3L, no trident) with the four-loop quark sector (4L, with bare or leg-model $\Gamma_{4g}$ in the trident; all omit $K_{3,3}$). $f_\pi$ is the result of the Bethe--Salpeter equation, Eq.~\eqref{eq:fpi_slope}. The leg-model strength $a = 0.8$ is chosen such that $f_\pi$ reaches its physical scale. The lattice rows are for comparison.}
  \label{tab:inputs}
  \begin{ruledtabular}
  \begin{tabular}{llccc}
    Gauge input $\mathcal{G}$ & Quark sector & $M(0)$ & $A(0)$ & $f_\pi$ \\
     & & [MeV] & & [MeV] \\
    \hline
    3PI-4L & 3L (no trident) & $124$ & $1.02$ & $55.5$ \\
     & 4L (bare $\Gamma_{4g}$) & $183$ & $1.09$ & $68.1$ \\
     & 4L (leg model) & $344$ & $2.03$ & $89.8$ \\
    \hline
    Lattice & 3L (no trident) & $128$ & $1.03$ & $55.6$ \\
     & 4L (bare $\Gamma_{4g}$) & $184$ & $1.11$ & $67.3$ \\
     & 4L (leg model) & $333$ & $2.01$ & $87.4$ \\
  \end{tabular}
  \end{ruledtabular}
\end{table}

Table~\ref{tab:inputs} and Fig.~\ref{fig:quark} show how the same quark-sector equations respond to the gauge input:
\begin{itemize}
  \item \emph{3PI input:} Chiral symmetry is broken already without the trident, with $M(0) = 124\MeV$. The trident with the bare four-gluon vertex raises the mass by $48\%$ to $M(0) = 183\MeV$.
  \item \emph{3PI input with leg model:} With $a = 0.8$, the mass follows as $M(0) = 344\MeV$, in the range of constituent masses, while the vector dressing doubles in the infrared, $A(0) = 2.0$.
  \item \emph{Lattice input:} $M(0) = 184\MeV$ agrees with the 3PI input within $1\%$, $f_\pi$ within $2\%$, and the trident has a similar effect ($45\%$). The gap to phenomenological constituent masses of $300$--$350\MeV$ is therefore not due to inaccuracies of the gluon propagator. It stems from missing correlations in the vertices and in the matter sector.
\end{itemize}
The leg model is not tied to the 3PI propagators either: with the same strength on the lattice input, $M(0) = 333\MeV$ and $f_\pi = 87.4\MeV$ are only $3\%$ smaller (Table~\ref{tab:inputs}).

Conversely, a gauge input that is too weak does not break chiral symmetry at all. On the three-loop 3PI solution of Ref.~\cite{PaperIb} at $r = 1.68$, close to the end of this family at $r = 1.69$, the quark remains massless, with and without the trident. Similarly, a recent study of the quark--gluon vertex~\cite{Wieland:2026iml} on the gauge input of Ref.~\cite{Huber:2020keu}, which iterates the non-Abelian triangle, adds the Abelian triangle only perturbatively, and has no trident, needs an enhancement of $\Gamma_{3g}$ by a factor $\eta = 1.5$ to obtain DCSB; probing $\Gamma_{3g}$ with localized $3\%$ perturbations in our quark sector without the trident, on the 3PI input, confirms that $M(0)$ reacts primarily to the intermediate momentum window $0.85$--$2.7\GeV$ (second solver, Appendix~\ref{app:numerics}).

The gauge input thus decides whether chiral symmetry is broken, and how strongly. It does not decide whether the symmetry is respected.

\subsection{Chromomagnetic Dominance and Self-Consistent Amplification}
\label{sec:dcsb}

Because the one-bare-vertex gap equation~\eqref{eq:one_bare} is strictly linear in $\Gamma_{qg}$, the scalar self-energy $B(p^2) = A(p^2)M(p^2)$ decomposes additively either by vertex tensor component $g_i$ or by the vertex loop diagrams of Fig.~\ref{fig:model}. In the scalar trace of Eq.~\eqref{eq:one_bare}, chirally even vertex tensors contract against the scalar piece $B(q^2)$ of the internal quark propagator, whereas chirally odd tensors flip quark helicity and contract directly against its large vector piece $\slashed{q}A(q^2)$. Within each chirality sector the basis tensors are not mutually orthogonal; in particular,
\begin{equation}
  \tau_3^\mu = \frac{\ii}{2}[\gamma_T^\mu, \slashed{\bar{p}}_T] + \frac{\bar{p}\cdot K}{K^2}\,\tau_4^\mu\;,
  \label{eq:tau3_split}
\end{equation}
where $\bar{p}_T$ is transverse to $K$, so partitioning weight between $g_3$ and $g_4$ is basis-dependent, and in the soft-quark limit ($p_{\mathrm{out}} \to 0$ or $p_{\mathrm{in}} \to 0$, where $\bar{p} = \mp K/2$) both collapse onto a single chromomagnetic structure $\propto \sigma^{\mu\nu}k_\nu$. By contrast, the separation between chirally even and chirally odd subspaces is trace-orthogonal and basis-independent.

Table~\ref{tab:budget} lists the contributions to $B(0)$ for the three inputs. They reveal two mechanisms. First, the vector dressing $g_0$ supplies less than one quarter of $B(0)$. For the 3PI input, $9\%$ come from the bare vertex and $14\%$ from the loop part of $g_0$, and the remaining five dressings contribute less than $0.3\%$. Three quarters of the dynamical mass or more ($77\%$, $85\%$, and $78\%$ for the three inputs) originate from the chirally odd spin-flip and chromomagnetic dressings $g_3$ and $g_4$. With the bare four-gluon vertex, they stem almost entirely from the non-Abelian triangle, which supplies $87\%$ of $B(0)$; the Abelian triangle contributes $-1\%$. Solutions with selected dressings removed confirm that this chromomagnetic feedback is essential. Without the four chirally odd dressings, chiral symmetry stays unbroken and $M(p^2) = 0$ for the 3PI and the lattice input, with and without the trident. Within the basis of Table~\ref{tab:qg_tensors}, removing $g_4$ alone is already sufficient for this, whereas removing $g_3$ raises $M(0)$ from $183$ to $320\MeV$ (3PI input) and from $184$ to $334\MeV$ (lattice input), due to the destructive overlap in Eq.~\eqref{eq:tau3_split}.

\begin{table}[t]
  \centering
  \caption{Contributions to the scalar self-energy $B(0)$ in percent for the four-loop 3PI quark sector (with trident, omitting $K_{3,3}$) on the three gauge inputs of Sec.~\ref{sec:truncation}: by vertex dressing (upper block; the other five dressings contribute less than $0.3\%$ in total) and by graph of the vertex equation (lower block).}
  \label{tab:budget}
  \begin{ruledtabular}
  \begin{tabular}{lccc}
    Gauge input $\mathcal{G}$ & 3PI-4L & 3PI-4L & Lattice \\
    Trident $\Gamma_{4g}$ & bare $\Gamma_{4g}$ & leg model & bare $\Gamma_{4g}$ \\
    \hline
    $B(0)$ [MeV] & $200$ & $699$ & $205$ \\
    \hline
    $g_0$ (vector, even) & $22.8$ & $14.6$ & $22.3$ \\
    $g_3$ (spin-flip, odd) & $-28.1$ & $-50.6$ & $-28.8$ \\
    $g_4$ (chromomagnetic, odd) & $105.3$ & $136.1$ & $106.5$ \\
    \hline
    Bare vertex & $8.7$ & $3.9$ & $8.5$ \\
    Abelian triangle & $-0.7$ & $-1.3$ & $-0.7$ \\
    Non-Abelian triangle & $86.5$ & $68.0$ & $86.5$ \\
    Trident & $5.4$ & $29.4$ & $5.7$ \\
  \end{tabular}
  \end{ruledtabular}
\end{table}

Second, the comparison with the solutions without the trident exposes a strong nonlinear amplification. For the 3PI input, the trident contributes just $5\%$ ($11\MeV$) of $B(0)$ directly, yet removing it lowers $B(0)$ by $74\MeV$ ($200 \to 126\MeV$, or $183 \to 124\MeV$ in $M(0)$). Because the chiral-limit equations for $B$ and $\Gamma_{qg,\mathrm{odd}}$ are homogeneous, any additional attraction is amplified across all coupled loops---here by $60\MeV$ through the non-Abelian triangle and $4\MeV$ through the bare term---until it is saturated by $p^2 A^2 + B^2$ in the quark denominators. The share of a graph in a converged solution therefore understates its influence. This also explains why the leg model is so effective. It modifies the trident only, but the contribution of the non-Abelian triangle to $B(0)$ grows as well, from $173$ to $475\MeV$. On the lattice input, the leg model gives the same shares as in Table~\ref{tab:budget} within $1.2$ percentage points.

\begin{figure}[t]
  \centering
  \includegraphics[width=0.98\columnwidth]{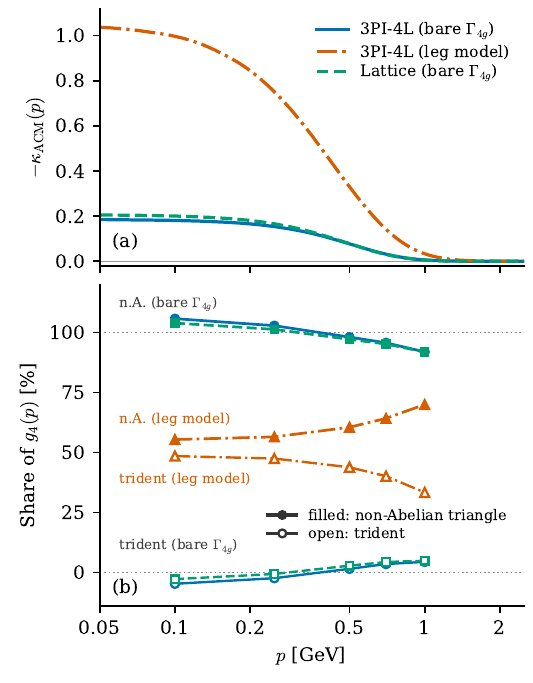}
  \caption{Chromomagnetic dressing of the four-loop 3PI quark sector (with trident, omitting $K_{3,3}$) for the three gauge inputs of Sec.~\ref{sec:truncation}, in the soft-gluon limit of Fig.~\ref{fig:quark}. (a)~Dimensionless anomalous chromomagnetic moment $-\kappa_{\mathrm{ACM}}(p)$ of Eq.~\eqref{eq:kappa_acm}. (b)~Shares of the non-Abelian triangle (n.A., filled markers) and of the trident (open markers) in $g_4(p)$. The bare vertex has no $g_4$ component, so the remainder is the Abelian triangle.}
  \label{fig:acm}
\end{figure}

To quantify the resulting Pauli interaction, we evaluate the soft-gluon limit ($k \to 0$ at $p_{\mathrm{out}}^2 = p_{\mathrm{in}}^2 = p^2$, where $\bar{p}\cdot K = 0$ removes the basis ambiguity of Eq.~\eqref{eq:tau3_split}),
\begin{equation}
  g_0\,\tau_0^\mu + g_4\,\tau_4^\mu
  = g_0\,T^{\mu\alpha}(k)\Big(\gamma_\alpha + \frac{\kappa_{\mathrm{ACM}}}{2M}\,\sigma_{\alpha\nu}k^\nu\Big)\;,
  \label{eq:pauli}
\end{equation}
defining the dimensionless anomalous chromomagnetic moment
\begin{equation}
  \kappa_{\mathrm{ACM}}(p) = \frac{2M(p^2)}{\sqrt{S_0}}\,\frac{g_4}{g_0}\bigg|_{k\to0}\;.
  \label{eq:kappa_acm}
\end{equation}
Figure~\ref{fig:acm} shows the result. The ratio $g_4/\sqrt{S_0}$ approaches a finite infrared limit: $g_4 \propto |p|$ as $|p| \to 0$, with a maximum of its size near $|p| \approx 0.4\GeV$ (3PI input) [Fig.~\ref{fig:quark}(d)], where DCSB builds up. The moment is $\kappa_{\mathrm{ACM}} = -0.18$ at $0.1\GeV$ for the 3PI input, $-1.00$ with the leg model, and $-0.20$ for the lattice input, and it decays rapidly above $1\GeV$. The negative sign corresponds to attractive scalar mass generation under $k = p_{\mathrm{out}} - p_{\mathrm{in}}$. Unlike in phenomenological vertex models~\cite{Chang:2010hb,Bermudez:2017bpo}, this chromomagnetic moment is not put in by hand. For the two inputs with the bare four-gluon vertex, it emerges from the non-Abelian triangle once the gauge input is given. With the leg model, the enhanced trident supplies about half of $g_4$ in the infrared; the model multiplies the bare four-gluon vertex and contains no chirally odd term itself.

\section{The Massless Pion and the Vertex Response}
\label{sec:pion}

\subsection{Exact Goldstone Solution and Dual Composition at $P = 0$}
\label{sec:pion_p0}

The dominance of the chirally odd vertex dressings in $B(0)$ has an immediate counterpart in the pseudoscalar Bethe--Salpeter equation~\eqref{eq:bse_resolvent}. Under the exact $P = 0$ chiral variation~\eqref{eq:chiral_trans}, the amputated Goldstone amplitude $\Gamma_M$ (from $\delta S = -S\Gamma_M S$) and the auxiliary vertex response $H = \delta\Gamma_{qg}$ of Eq.~\eqref{eq:aux_response} are locked directly to $B$ and to the chirally odd part of the stationary vertex:
\begin{equation}
  \Gamma_M(p; 0) = \gamma_5\,E(p^2) = \gamma_5 B(p^2)\;, \qquad
  H^\mu = \gamma_5\,\Gamma_{qg,\mathrm{odd}}^\mu\;,
  \label{eq:pion_p0_vector}
\end{equation}
up to a common normalization. Splitting the right-hand side of the $P = 0$ BSE~\eqref{eq:bse_resolvent} into $E(p^2) = E_M(p^2) + E_H(p^2)$ shows that the explicit ladder cut $\mathcal{K}_{\mathrm{ladder}}[\Gamma_M]$ reproduces the chirally even contribution to $B(p^2)$, whereas the auxiliary vertex-response term $\mathcal{K}_{\mathrm{aux}}[\Gamma_M]$ reproduces the chirally odd contribution.

\begin{figure}[t]
  \centering
  \includegraphics[width=0.98\columnwidth]{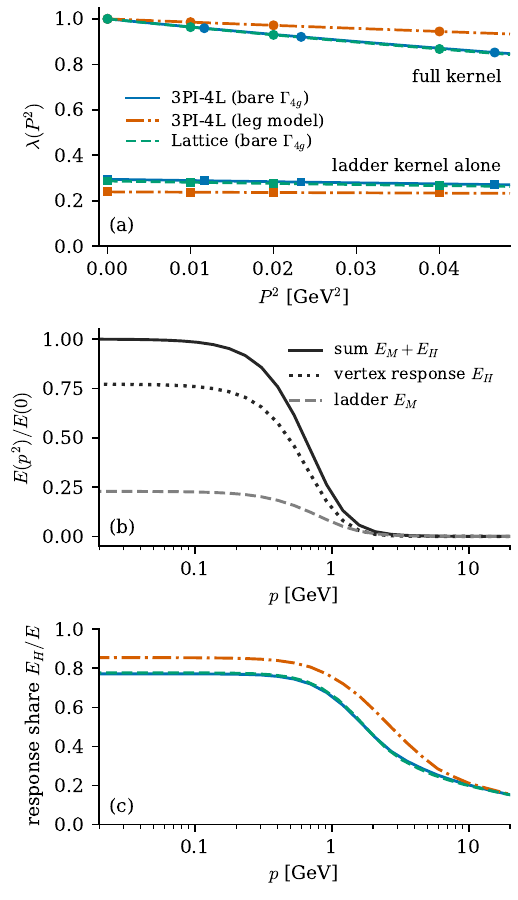}
  \caption{Chiral-limit pion BSE for the three gauge inputs. (a)~Eigenvalue $\lambda(P^2)$ at spacelike $P^2$ for the complete total-derivative kernel (circles) and for the ladder kernel alone ($\mathcal{K}_{\mathrm{aux}} = 0$, squares) with the same quark propagator and vertex; lines are polynomial fits. (b)~Decomposition $E(p^2) = E_M(p^2) + E_H(p^2)$ of the $P = 0$ amplitude (normalized to $E(0)$) into ladder ($\Gamma_M$) and vertex-response ($H$) contributions for the 3PI input, and (c)~the share of the vertex response for all inputs.}
  \label{fig:pion_combined}
\end{figure}

Figure~\ref{fig:pion_combined} confirms this identity numerically. Retaining only the explicit partial derivative $\mathcal{K}_{\mathrm{ladder}}$ ($\mathcal{K}_{\mathrm{aux}} = 0$) leaves the pion severely underbound, with $\lambda_{\mathrm{ladder}}(0) = 0.295$ (3PI), $0.239$ (leg model), and $0.287$ (lattice). The stronger the interaction, the smaller is the part that the ladder kernel captures. Solving Eq.~\eqref{eq:aux_response} and restoring $\mathcal{K}_{\mathrm{aux}}$ supplies the missing $71$--$76\%$ of the attraction. It brings $\lambda(0)$ to one within $10^{-6}$ for all three inputs with the trident, and it matches $E(p^2)$ to $B(p^2)$ within $\max|E-B|/\max|B| < 2\times10^{-6}$ across all momenta, without altering a single parameter of the vertex or gap equation.

We can quantify this division globally using both the propagator-weighted eigenvalue share and the quadratic norm induced by the second variation of $\Gamma_{\mathrm{q}}$,
\begin{align}
  \lambda_X &= \frac{\int\!\dd^4p\; E(p^2)\,E_X(p^2)/\big(p^2A^2(p^2) + B^2(p^2)\big)}{\int\!\dd^4p\; E^2(p^2)/\big(p^2A^2(p^2) + B^2(p^2)\big)}\;,
  \label{eq:lambda_shares}\\[3pt]
  N_M &= \Tr\big[\Gamma_M S\,\Gamma_M S\big]\;, \quad
  N_H = \Tr\big[S\,H^\mu S\,H^\nu D_{\mu\nu}\big]\;,
  \label{eq:norm_shares}
\end{align}
for $X \in \{M, H\}$, where $N_M > 0$ for Hermitian $\Gamma_M = \gamma_5 E$ ($\gamma_5 S \gamma_5 = S^\dagger$) and $N_H$ carries the factor $g^2 C_F$ of its two internal vertices and shares the same positive sign in the pion channel. These shares depend on the gauge and on the truncation, and the norm shares are distinct from the $P^2$-derivative canonical normalization. For the eigenvalue, the vertex response supplies $\lambda_H = 72\%$ for the 3PI input, $79\%$ with the leg model, and $73\%$ for the lattice input (projection shares on the full amplitude $E = B$, distinct from the standalone ladder deficit $1 - \lambda_{\mathrm{ladder}}(0) = 0.71$--$0.76$). For the Hessian norm, it supplies $N_H/(N_M + N_H) = 54\%$, $69\%$, and $56\%$. The response $H = \delta\Gamma_{qg}$ thus dominates $E(p^2)$ below $1.8$--$2.7\GeV$ [Fig.~\ref{fig:pion_combined}(b,c)] and carries more than half of the state's variational norm. Without the trident, the proportions are nearly the same: $\lambda_{\mathrm{ladder}}(0) = 0.308$ and $\lambda_H = 71\%$ for the 3PI input.

\subsection{Spacelike Eigenvalue Trajectory and Decay Constant}

We extend the pseudoscalar BSE to spacelike total momenta $P^2 > 0$, where all internal quark arguments remain real. The amplitude then has four covariants,
\begin{equation}
  \Gamma_M(p; P) = \gamma_5\Big[E + \ii\slashed{P}\,F + \ii\slashed{p}\,(p\cdot P)\,G + \tfrac{1}{2}[\slashed{P}, \slashed{p}]\,H_\pi\Big]\;,
  \label{eq:pion_covariants}
\end{equation}
whose dressings depend on $p^2$ and $\hat{p}\cdot\hat{P}$. The eigenvalue follows a smooth trajectory that intersects $\lambda(P^2) = 1$ at $P^2 = 0$ [Fig.~\ref{fig:pion_combined}(a)]. The slope there is $\dd\lambda/\dd P^2 = -3.64$, $-1.45$, and $-3.75\GeV^{-2}$ for the 3PI input, the 3PI input with the leg model, and the lattice input with the trident, and $-4.91$ and $-5.01\GeV^{-2}$ for the 3PI and the lattice input without it. The deviations of $\lambda(0)$ from one, at most $8\times10^{-7}$ with and $3\times10^{-6}$ without the trident, correspond to a numerical uncertainty of the pion mass below $1\MeV$. Switching off $\mathcal{K}_{\mathrm{aux}}$ reduces not only the intercept but also the slope, as the ladder kernel gives $\lambda = 0.289$, $0.238$, and $0.281$ at $P^2 = 0.01\GeV^2$ for the three inputs. From $P^2 = 0$ to $0.01\GeV^2$, its eigenvalue falls by $0.0055$, $0.0014$, and $0.0054$, compared with $0.035$, $0.014$, and $0.036$ for the complete kernel. The vertex response therefore governs the momentum dependence of the bound state as well as its Goldstone binding.

\begin{figure*}[t]
  \centering
  \includegraphics[width=0.98\textwidth]{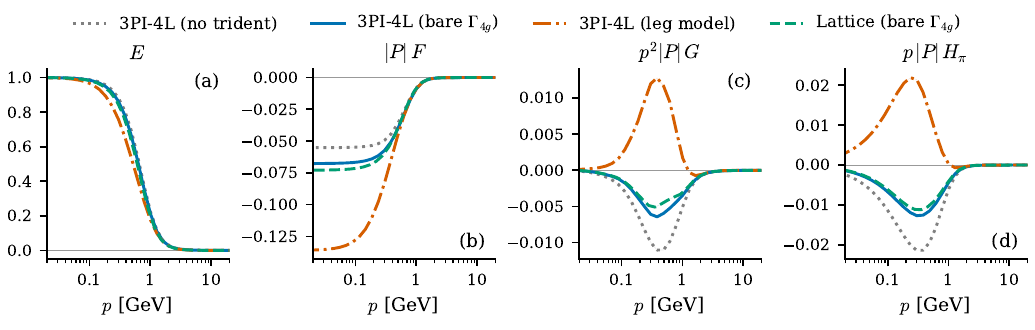}
  \caption{Dimensionless dressings of the chiral-limit pion amplitude, Eq.~\eqref{eq:pion_covariants}, at $P = 0.1\GeV$ for the three inputs with the four-loop quark sector and for the 3PI input without the trident, normalized to $E$ at the lowest momentum: (a)~$E$, (b)~$|P|\,F$, (c)~$p^2|P|\,G$, and (d)~$p\,|P|\,H_\pi$. Lines are averages over $\hat{p}\cdot\hat{P}$, and shaded bands (barely visible) show the full angular range.}
  \label{fig:pion_amplitudes}
\end{figure*}

Figure~\ref{fig:pion_amplitudes} shows the four dressings at $P = 0.1\GeV$. They depend only weakly on the angle, by less than $2\%$ of their maximum. The dressing $F$ grows with the strength of the interaction. The two smaller dressings $G$ and $H_\pi$ even change sign: they are negative for the 3PI and the lattice input, already smaller in size with the trident than without it (shown for the 3PI input), and positive with the leg model; the second solver reproduces this behaviour. The subleading amplitudes are thus more sensitive to the interaction than $E$, whose shape is nearly fixed by $B(p^2)$.

Using the Nakanishi eigenvalue-slope normalization~\cite{Nakanishi:1969ph,Fischer:2008wy} with flavour-explicit chiral-limit Goldberger--Treiman amplitude~\cite{Maris:1997hd} $\Gamma_\pi^a(k; 0) = \tau^a\gamma_5 B(k^2)/f_\pi$ (where $\tau^a$ are the Pauli matrices, $\tr_F[\tau^a\tau^b] = 2\delta^{ab}$ with fixed $a$ not summed below; equivalently $\Gamma_\pi^a = F^a\gamma_5\sqrt{2}\,B/f_\pi$ for unit-trace $F^a = \tau^a/\sqrt{2}$), the condition
\begin{align}
  -\left.\frac{\dd\lambda}{\dd P^2}\right|_{P^2 = 0}\,
  &\underbrace{\tr_F(\tau^a\tau^a)}_{2}\,N_c \nonumber\\
  &\times \int\frac{\dd^4 k}{(2\pi)^4}\,
  \tr_D\big[\gamma_5 S(k)\,\gamma_5 S(k)\big]\,\frac{B^2(k^2)}{f_\pi^2} = 1
  \label{eq:nakanishi_pion}
\end{align}
reduces immediately (with $N_c = 3$) to
\begin{equation}
  f_\pi^2 = 2\,\bigg|\frac{\dd\lambda}{\dd P^2}\bigg|_{P^2 = 0} I_B\;, \quad
  I_B = \frac{3}{4\pi^2}\int_0^{\Lambda^2}\!\dd k^2\,\frac{k^2 B^2}{k^2 A^2 + B^2}\;,
  \label{eq:fpi_slope}
\end{equation}
where the integrand is evaluated at $k^2$. Since $\lambda$ is the eigenvalue of the complete kernel, its slope includes the dependence of the vertex response on $P$. (In the exact axial-current matrix element, the current carries $\tau^a/2$ so $\tr_F[(\tau^a/2)\tau^a] = 1$, leaving no factor of $2$ in $f_\pi$.)

Using Eq.~\eqref{eq:fpi_slope}, we obtain $f_\pi = 68.1\MeV$ (3PI) and $67.3\MeV$ (lattice) for the parameter-free inputs with the trident, $55.5$ and $55.6\MeV$ for these inputs without the trident, and $89.8\MeV$ for the leg model on the 3PI input ($87.4\MeV$ on the lattice input). The axial-vector trace of the Bethe--Salpeter amplitude, which does not use the slope, gives $68.1$ and $67.2\MeV$ for the 3PI and the lattice input with the trident, $55.6\MeV$ for both without it, and $89.0\MeV$ ($86.6\MeV$) for the leg model. As usual, the Pagels--Stokar estimate~\cite{Pagels:1979hd} underestimates the decay constant, here by $16$--$17\%$ for the six values at $P = 0$. For the leg model on the 3PI input, the second solver agrees within $0.4\%$ in $M(0)$ and $A(0)$ and within $0.2\%$ in the Pagels--Stokar estimate, and it also finds $\lambda(0) = 1$ within $2\times10^{-5}$. On the lattice inputs, the two solvers agree to $1\%$ in $M(0)$ and $0.3\%$ in $f_\pi$ at $P = 0.1\GeV$ (where $\sim 3\%$ differences in the leg-model slope and in $I_B$ largely cancel in $f_\pi$).

\section{Conclusions and Outlook}
\label{sec:outlook}

We have shown how the $n$PI effective action has to be cut to obtain a consistent description of quarks and mesons beyond Rainbow--Ladder. Because global chiral transformations act linearly on closed quark traces while leaving gauge coordinates inert, any chirally invariant truncation of $\Gamma[S,\Psi]$ preserves the flavour non-singlet axial-vector Ward--Takahashi identity---provided one distinguishes internal variational vertices from external Green's functions and constructs the Bethe--Salpeter kernel from the \emph{total} derivative $\dd\Sigma/\dd S$ along the stationary manifold rather than a partial cut at frozen vertices.

What this argument does not fix is equally important. In the quenched theory, the gluon propagator, the three-gluon vertex, the four-gluon vertex, and the coupling are inputs of the quark sector. They determine the scale of the results, but the axWTI holds for each choice. The construction can therefore be used with gauge sectors from functional equations, from the lattice, or from a parametrization.

The explicit example, with the 3PI gauge sector of Ref.~\cite{PaperIb}, the same gauge sector with a model of the four-gluon vertex, and, for comparison, lattice propagators as input, supports these statements:
\begin{enumerate}
  \item \emph{Chromomagnetic origin of DCSB:} Chiral symmetry breaks dynamically without a parameter in the matter sector, with $M(0) = 183\MeV$ on the 3PI gauge sector and $184\MeV$ on lattice propagators. At least three quarters of $B(0)$ stem from the chirally odd chromomagnetic vertex dressings. Without them, chiral symmetry stays unbroken. Nonlinear self-consistency amplifies the $5\%$ direct contribution of the trident into a gain of $48\%$ in $M(0)$.
  \item \emph{Indispensability of the vertex response:} The linear response $H = \delta\Gamma_{qg}$ of these dressings supplies roughly three quarters of the pion's eigenvalue (projection share $\lambda_H = 72$--$79\%$ on $E = B$) and more than half of its variational norm. The ladder kernel alone gives $\lambda(0) = 0.24$--$0.29$ (leaving a deficit of $0.71$--$0.76$), whereas the complete kernel gives one to within $10^{-6}$.
  \item \emph{Independence of the gauge input:} $M(0)$ differs by almost a factor of two between the inputs, and the pion is massless for each of them, with and without the trident. The input sets the scale: $f_\pi \approx 68\MeV$ (3PI) and $67\MeV$ (lattice) without a parameter, and $90\MeV$ with the enhanced four-gluon vertex of the leg model.
\end{enumerate}

Two natural directions follow directly from these findings. First, treating $H = \delta\Gamma_{qg}$ as an independent amplitude rather than eliminating it via the Schur resolvent~\eqref{eq:schur_kernel} makes clear that the vertex response is an intrinsic dynamical sector of the bound-state problem---not a perturbative add-on, as underscored by its $>50\%$ norm share. Reformulating the system in this way replaces the inverse in Eq.~\eqref{eq:schur_kernel} by a linear eigenvalue problem in a larger space, avoiding the singularities of the inverse at timelike momenta; this formulation and the resulting spectrum are the subject of a subsequent publication. Second, the gap between the parameter-free results ($M(0) \approx 183$--$184\MeV$, $f_\pi \approx 67$--$68\MeV$) and the phenomenological scales in the chiral limit ($M(0) \approx 300$--$350\MeV$, $f_\pi^0 \approx 86$--$88\MeV$) shows how much attraction is missing. The leg model shows that additional strength at a few$\GeV$ in a single graph, the trident, can close this gap without affecting the massless pion, though it should not be taken to identify the four-gluon vertex itself as the physical source. The missing attraction is more plausibly distributed across higher $n$PI correlations---most notably multi-gluon--quark ($\bar{q}qgg$) and four-quark ($\bar{q}q\bar{q}q$) vertices, alongside higher-loop topologies and dynamical four-gluon effects---together with unquenched $\mathcal{O}(N_f)$ back-reaction. Because chiral invariance holds graph by graph under the rules of Sec.~\ref{sec:modelling}, each of these extensions can be incorporated systematically on top of an already consistent chiral baseline.

\begin{acknowledgments}
This paper completes unpublished notes prepared following our last 3PI bound-state study eleven years ago~\cite{Williams:2015cvx}. Although we left active research several years ago, we felt it timely to set out the full argument here with concrete numerical examples.

R.W.\ acknowledges the German Meteorological Service (Deutscher Wetterdienst, DWD) as his home institution, noting that no DWD computational or institutional resources were used for this study. Large language models were used to assist with code development, numerical calculations, equation checks, and the preparation of the manuscript and figures. The authors have verified the results and take full responsibility for them.
\end{acknowledgments}

\appendix

\section{Conventions and the Quark--Gluon Vertex}
\label{app:conventions}

We work in four-dimensional Euclidean space with metric $\delta_{\mu\nu}$ ($p^2 \ge 0$) and Hermitian Dirac matrices $\{\gamma_\mu, \gamma_\nu\} = 2\delta_{\mu\nu}$, $\gamma_5 = -\gamma_1\gamma_2\gamma_3\gamma_4$. In Landau gauge, the dressed propagators read
\begin{align}
  S^{-1}(p) &= \ii\slashed{p}\,A(p^2) + B(p^2)
  = Z_f^{-1}(p^2)\big(\ii\slashed{p} + M(p^2)\big)\;, \nonumber\\
  D_{\mu\nu}(k) &= T_{\mu\nu}(k)\,\frac{Z(k^2)}{k^2}\;, \qquad
  D_{\mathrm{gh}}(k) = -\frac{G(k^2)}{k^2}\;,
  \label{eq:app_props}
\end{align}
with $T_{\mu\nu}(k) = \delta_{\mu\nu} - k_\mu k_\nu / k^2$. Multiplicative renormalization is imposed in the MiniMOM/Taylor scheme~\cite{Taylor:1971ff,Boucaud:2008gn,vonSmekal:2009ae} at $\mu^2 = 125\GeV^2$ via $\tilde{Z}_1 = 1$, $Z(\mu^2) = G(\mu^2) = A(\mu^2) = 1$, $Z_1 = Z_3/\tilde{Z}_3$, $Z_4 = Z_3/\tilde{Z}_3^2$, and $Z_{1F} = Z_2/\tilde{Z}_3$ ($Z_m m_q = 0$). The gauge-sector constants are part of the input, and only $Z_2$ is determined in the quark sector. The gauge inputs are characterized by $r = G(p_0^2)/G(\mu^2)$ and $D(p_0^2)$ at $p_0^2 = 1.25\times 10^{-5}\GeV^2$ and by the coupling $\alpha(\mu^2)$: $r = 3.29$, $D(p_0^2) = 12.85\GeV^{-2}$, and $\alpha(\mu^2) = 0.142$ for the 3PI input~\cite{PaperIb} in the units in which it is solved, and $r = 3.13$, $13.3\GeV^{-2}$, and $0.137$ for the lattice input. As in Ref.~\cite{PaperIb}, all momenta of the 3PI input are then multiplied by $s = 1.08$, which adjusts its scale to the lattice propagators; at the renormalization point $\mu^2 = 125\GeV^2$, the values read $r = 3.27$, $10.87\GeV^{-2}$, and $0.146$. The chiral quark sector contains no other scale, so its solution on the rescaled input follows without a new calculation: momenta, masses, and $f_\pi$ are multiplied by $s$, $\dd\lambda/\dd P^2$ is divided by $s^2$, and dimensionless dressings keep their values at the rescaled momenta. The scale $m_{4g}$ of the leg model is tied to the gluon peak and is rescaled with it. The cutoff and the renormalization point are rescaled along with the momenta; we do not renormalize $A$ back to $125\GeV^2$, which would change it by less than $0.1\%$.

\begin{table*}[t]
  \centering
  \caption{Transverse quark--gluon vertex basis $T_{\mu\nu}(k)\Gamma_{qg}^\nu(p_{\mathrm{out}}, p_{\mathrm{in}}) = \sum_{i=0}^7 g_i\,\tau_i^\mu$ (colour factor $\ii g T^a$ factored out), with $K = k/\sqrt{S_0}$ ($k = p_{\mathrm{out}} - p_{\mathrm{in}}$), $\bar{p} = (p_{\mathrm{out}} + p_{\mathrm{in}})/(2\sqrt{S_0})$, and $S_0 = (p_{\mathrm{out}}^2 + p_{\mathrm{in}}^2 + k^2)/6$. ``Exchange'' gives the parity of $g_i$ under $p_{\mathrm{out}}^2 \leftrightarrow p_{\mathrm{in}}^2$; the bare vertex has $g_0 = Z_{1F}$ and $g_{i>0} = 0$.}
  \label{tab:qg_tensors}
  \begin{ruledtabular}
  \begin{tabular}{llccl}
    Dressing & Tensor & Chirality & Exchange & $\tau_i^\mu$ vanishes for \\
    \hline
    $g_0$ & $\tau_0^\mu = \gamma_T^\mu$ & even & $+$ & --- \\
    $g_1$ & $\tau_1^\mu = \bar{p}_T^\mu\,\slashed{\bar{p}}$ & even & $+$ & soft quark \\
    $g_5$ & $\tau_5^\mu = \bar{p}_T^\mu\,\slashed{K}$ & even & $-$ & soft gluon, soft quark \\
    $g_6$ & $\tau_6^\mu = \tfrac14\big\{\gamma_T^\mu, [\slashed{\bar{p}}, \slashed{K}]\big\}$ & even & $+$ & soft gluon, soft quark \\
    $g_2$ & $\tau_2^\mu = \ii \bar{p}_T^\mu$ & odd & $+$ & soft quark \\
    $g_3$ & $\tau_3^\mu = \tfrac{\ii}{2}[\gamma_T^\mu, \slashed{\bar{p}}]$ & odd & $-$ & --- \\
    $g_4$ & $\tau_4^\mu = \tfrac{\ii}{2}[\gamma_T^\mu, \slashed{K}]$ & odd & $+$ & soft gluon \\
    $g_7$ & $\tau_7^\mu = \tfrac{\ii}{2}\bar{p}_T^\mu[\slashed{\bar{p}}, \slashed{K}]$ & odd & $+$ & soft gluon, soft quark \\
  \end{tabular}
  \end{ruledtabular}
\end{table*}

Because every internal gluon leg carries $T_{\mu\nu}(k)$, only transversely projected vertices enter the loop integrals. The quark--gluon vertex is expanded in the eight kinematic-singularity-free tensors~\cite{Williams:2014iea,Eichmann:2026ttr} of Table~\ref{tab:qg_tensors}. The three-gluon vertex enters with its four transverse tensors in the representation of Ref.~\cite{PaperIb}.

The dressings $g_i$ depend on three momentum variables. We store them on the fundamental wedge of the momentum triangle under charge conjugation, $p_{\mathrm{out}}^2 \leftrightarrow p_{\mathrm{in}}^2$, and obtain the other half from the exchange parities of Table~\ref{tab:qg_tensors}. The wedge consists of two sectors, one in which the gluon and one in which a quark is the softest leg. Letting $p_{\min}$ denote the softest leg and $q_{\mathrm{rel}}$ half the difference of the remaining two momenta, we use the coordinates
\begin{gather}
  S_0 = \frac{p_{\mathrm{out}}^2 + p_{\mathrm{in}}^2 + k^2}{6}\;, \qquad
  u = \frac{z}{z_{\max}}\;, \nonumber\\
  \xi = \frac{\ln(1 + p_{\min}^2/m_0^2)}{\ln(1 + 2S_0/m_0^2)}\;,
  \label{eq:vertex_variables}
\end{gather}
with $z = \hat{q}_{\mathrm{rel}}\cdot\hat{p}_{\min}$, its maximum allowed value $z_{\max}$ at fixed $p_{\min}$ and $S_0$, and $m_0^2 = 0.1\GeV^2$, so that $\xi = 0$ is a soft leg and $\xi = 1$ the symmetric point. The same coordinates are used for the vertices of the gauge sector~\cite{PaperIb}, where they are illustrated.

\begin{figure*}[t]
  \centering
  \includegraphics[width=0.98\textwidth]{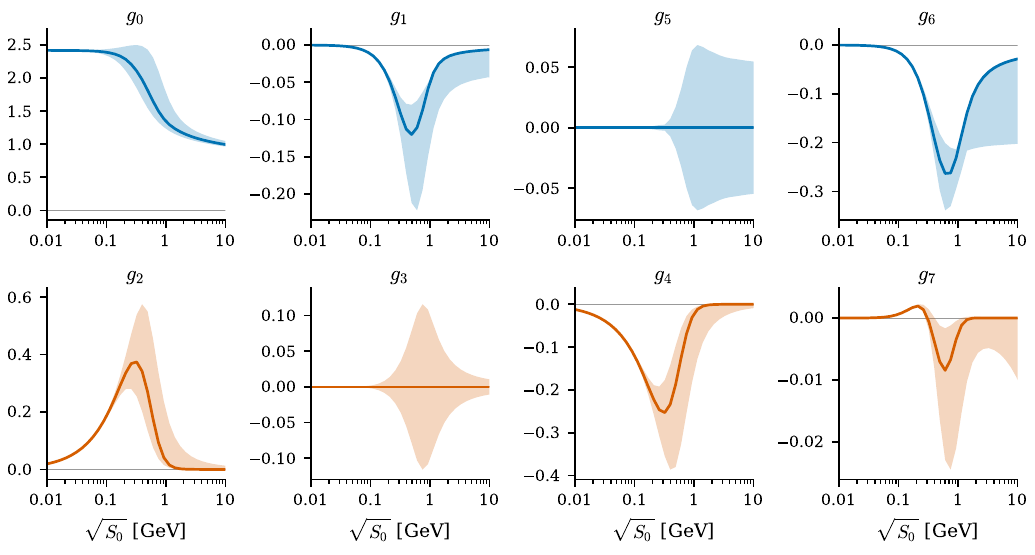}
  \caption{Complete transverse quark--gluon vertex dressings of the chiral-limit solution for the 3PI gauge input with the bare four-gluon vertex ($M(0) = 183\MeV$) in the basis of Table~\ref{tab:qg_tensors}; upper row chirally even, lower row chirally odd. Solid curves denote the symmetric point $p_{\mathrm{out}}^2 = p_{\mathrm{in}}^2 = k^2 = 2S_0$; shaded bands span all triangle kinematics at fixed $S_0$. Exchange-odd dressings $g_3, g_5$ vanish at the symmetric point; momenta above $10\GeV$ are omitted.}
  \label{fig:vertex_quark_gluon}
\end{figure*}

Figure~\ref{fig:vertex_quark_gluon} displays all eight dressings for the 3PI input with the bare four-gluon vertex. The chirally odd dressings ($g_2, g_3, g_4$) peak sharply in the $0.2$--$1\GeV$ DCSB window and exhibit substantially stronger angular spreads than $g_0$, confirming earlier DSE findings~\cite{Williams:2014iea}. The angular dependence of $\Gamma_{qg}$ is also studied in Ref.~\cite{Wieland:2026iml}, which finds that even a weak dependence cannot be neglected in the quark propagator, but approximates the input $\Gamma_{3g}$ by its tree tensor with a dressing that depends on $S_0$ only. Here the full angular dependence of both $\Gamma_{3g}$ and $\Gamma_{qg}$ is kept.

\section{The Axial-Vector Ward--Takahashi Identity}
\label{app:axwti_proof}

\subsection{Exact Cancellation Between Ladder and Auxiliary Response}

Writing the stationary quark self-energy $\Sigma[S, \Gamma_{qg}]$ alongside the internal vertex equation $F_{qg}[S, \Gamma_{qg}] \equiv \Gamma_{qg} - Z_{1F}\gamma - \Lambda_{qg}[S, \Gamma_{qg}] = 0$, global chiral covariance under Eq.~\eqref{eq:chiral_trans} (with $\lambda^a/2$ factored out and $\{\gamma_5, Z_{1F}\gamma^\mu\} = 0$) implies
\begin{align}
  \delta_5 \Sigma &= -\ii\{\gamma_5, \Sigma\}
  = \frac{\partial\Sigma}{\partial S}\cdot\delta_5 S
  + \frac{\partial\Sigma}{\partial\Gamma_{qg}}\cdot\delta_5\Gamma_{qg}\;,
  \label{eq:app_dsigma}\\[2pt]
  \delta_5 F_{qg} &= -\ii\{\gamma_5, F_{qg}\} = 0 \nonumber\\
  &\Longrightarrow\quad
  \left(\mathbf{1} - \frac{\partial\Lambda_{qg}}{\partial\Gamma_{qg}}\right)\delta_5\Gamma_{qg}
  = \frac{\partial\Lambda_{qg}}{\partial S}\cdot\delta_5 S\;.
  \label{eq:app_dfqg}
\end{align}
Using $\{\gamma_5, S^{-1}(p)\} = 2\gamma_5 B(p^2) = \{\gamma_5, \Sigma(p)\}$ and $\delta_5 S(p) = \ii\{\gamma_5, S(p)\} = 2\ii\,S(p)\,\gamma_5 B(p^2)\,S(p)$, eliminating $\delta_5\Gamma_{qg}$ via Eq.~\eqref{eq:app_dfqg} yields
\begin{align}
  -2\ii\gamma_5 B(p^2)
  &= \bigg[\frac{\partial\Sigma}{\partial S}
  + \frac{\partial\Sigma}{\partial\Gamma_{qg}}
  \left(\mathbf{1} - \frac{\partial\Lambda_{qg}}{\partial\Gamma_{qg}}\right)^{-1}
  \frac{\partial\Lambda_{qg}}{\partial S}\bigg] \nonumber\\
  &\quad \times \Big(2\ii\,S\,\gamma_5 B\,S\Big)\;.
\end{align}
Dividing by $-2\ii$ reproduces Eq.~\eqref{eq:exact_goldstone} identically. Omitting $\mathcal{K}_{\mathrm{aux}}$ leaves an axWTI violation $(\partial\Sigma/\partial\Gamma_{qg})\cdot\delta_5\Gamma_{qg}$, which kernel-first schemes~\cite{Williams:2015cvx,Hagel:Thesis} absorb by modifying the scalar projection of $\Sigma$.

\subsection{The Identity at $P \neq 0$ and for Massive Quarks}
\label{app:axwti_finite_p}

The derivation above uses a constant rotation angle and therefore tests the kernel at $P = 0$ only. At total momentum $P$ and for a quark mass $m_q$ (degenerate flavours), the identity reads
\begin{equation}
  P_\mu \Gamma_{5\mu}(k;P) + 2m_q\,\Gamma_5(k;P)
  = S^{-1}(k_+)\gamma_5 + \gamma_5 S^{-1}(k_-)\;,
  \label{eq:app_axwti_full}
\end{equation}
with $k_\pm = k \pm P/2$ and the amputated flavour non-singlet axial-vector and pseudoscalar vertices $\Gamma_{5\mu}$ and $\Gamma_5$, from which the flavour matrix $\lambda^a/2$ is factored out. We derive it in three steps.

\emph{(i) Vertices as linear responses.} We add a source $J$ for a quark bilinear to the gap equation, $S^{-1} = S_0^{-1} + J + \Sigma[S, \Gamma_{qg}]$ with $S_0^{-1}(k) = Z_2(\ii\slashed{k} + Z_m m_q)$. The source does not enter the vertex equation~\eqref{eq:qgv_fixedpt}, and the pure-glue functions do not respond in the non-singlet channel. To first order in $J$, the response $\Gamma_J = \delta S^{-1}$, with $\delta S = -S(k_+)\,\Gamma_J\,S(k_-)$, therefore obeys
\begin{equation}
  \Gamma_J = J + \mathcal{K}\,\Gamma_J\;, \qquad
  \mathcal{K} = \mathcal{K}_{\mathrm{ladder}} + \mathcal{K}_{\mathrm{aux}}\;,
  \label{eq:app_inhom}
\end{equation}
with the kernel of Eq.~\eqref{eq:bse_resolvent}. The sources $J = \ii Z_2\gamma_\mu\gamma_5$ and $J = Z_2 Z_m\gamma_5$ define $\Gamma_{5\mu}$ and $\Gamma_5$. By linearity, the left-hand side of Eq.~\eqref{eq:app_axwti_full} solves Eq.~\eqref{eq:app_inhom} with the source $Z_2(\ii\slashed{P} + 2Z_m m_q)\gamma_5$.

\emph{(ii) Local rotation.} We now let the angle depend on position, $U(x) = \exp[\ii\alpha^a(x)\tfrac{\lambda^a}{2}\gamma_5]$, with
\begin{align}
  S(x,y) &\to U(x)\,S(x,y)\,U(y)\;, \nonumber\\
  \Gamma_{qg}^\nu(x,y;z) &\to U^\dagger(x)\,\Gamma_{qg}^\nu(x,y;z)\,U^\dagger(y)\;.
  \label{eq:app_local_rotation}
\end{align}
In every graph of $\Gamma_{\mathrm{int}}$, a quark propagator meets a quark leg of a vertex at the same point, where $U(x)U^\dagger(x) = \mathbf{1}$. In the bare vertex both quark legs sit at one point, and $U^\dagger\gamma^\nu U^\dagger = \gamma^\nu$. Hence $\Gamma_{\mathrm{int}}$ is invariant graph by graph under local rotations as well, and $\Sigma$ and $\Lambda_{qg}$ are covariant. Only the term $\Tr(S_0^{-1}S)$ of Eq.~\eqref{eq:gamma_3pi} is not invariant. For an infinitesimal angle carrying momentum $P$, and with the common factor $-\ii\lambda^a/2$ removed, the variations are
\begin{align}
  \delta_5 X(k;P) &= X(k_+)\gamma_5 + \gamma_5 X(k_-)\;,
  \; X \in \{S^{-1}\!, S_0^{-1}\!, \Sigma\}\;, \nonumber\\
  \delta_5 S(k;P) &= -S(k_+)\,\big[\delta_5 S^{-1}(k;P)\big]\,S(k_-)\;, \nonumber\\
  \delta_5\Gamma_{qg}^\nu &= \Gamma_{qg}^\nu(p_{\mathrm{out}}, p_{\mathrm{in}}{+}P)\gamma_5
  + \gamma_5\Gamma_{qg}^\nu(p_{\mathrm{out}}{-}P, p_{\mathrm{in}})\;,
  \label{eq:app_local_var}
\end{align}
where the gluon momentum $p_{\mathrm{out}} - p_{\mathrm{in}} - P$ is the same in both terms of the last line. With these variations, the second equality of Eq.~\eqref{eq:app_dsigma} and the linear equation~\eqref{eq:app_dfqg} hold at any $P$. The rotated vertex thus solves the response equation~\eqref{eq:aux_response} with $\delta S = \delta_5 S$, so that $\delta_5\Sigma = \mathcal{K}\,\delta_5 S^{-1}$. The gap equation $S^{-1} = S_0^{-1} + \Sigma$ then gives
\begin{align}
  \delta_5 S^{-1} &= \delta_5 S_0^{-1} + \mathcal{K}\,\delta_5 S^{-1}\;, \nonumber\\
  \delta_5 S_0^{-1} &= Z_2\big(\ii\slashed{P} + 2Z_m m_q\big)\gamma_5\;,
  \label{eq:app_wti_bse}
\end{align}
where $\ii\slashed{P}\gamma_5$ arises because the two legs differ in momentum by $P$, and the mass term because it commutes with $\gamma_5$.

\emph{(iii) Uniqueness.} Both sides of Eq.~\eqref{eq:app_axwti_full} solve the same linear equation with the same source. Their difference solves the homogeneous equation~\eqref{eq:bse_resolvent} with $\lambda = 1$ and vanishes unless there is a bound state at this $P^2$. For spacelike $P^2 > 0$ there is none, since it would be tachyonic, and Eq.~\eqref{eq:app_axwti_full} follows; analytic continuation extends it to timelike $P^2$ provided no non-analyticities from the regulator or internal propagator singularities intervene between $P^2 > 0$ and the pole. At $P^2 = -m_\pi^2$ both vertices have a pole while $S^{-1}$ has none, so the residues cancel on the left-hand side, which relates $m_\pi^2 f_\pi$ to $m_q$~\cite{Maris:1997hd}. For $m_q = 0$ and $P \to 0$, the source in Eq.~\eqref{eq:app_wti_bse} vanishes and Eq.~\eqref{eq:exact_goldstone} is recovered.

The vertex response obeys an identity of its own. If $H_{5\mu}^\nu$ and $H_5^\nu$ denote the solutions $\delta\Gamma_{qg}^\nu$ of Eq.~\eqref{eq:aux_response} that belong to $\Gamma_{5\mu}$ and $\Gamma_5$, steps (ii) and (iii) give
\begin{equation}
  P_\mu H_{5\mu}^\nu + 2m_q H_5^\nu = \delta_5\Gamma_{qg}^\nu\;,
  \label{eq:app_wti_vertex}
\end{equation}
with the right-hand side of Eq.~\eqref{eq:app_local_var}. The proof requires that the gap equation and the vertex equation are both solved, that every function with quark legs is a variable of the action (from 4PI on, the higher vertices join $\Psi$ and rotate with one factor $U^\dagger$ per quark leg), and that loop momenta can be shifted. The shift is needed to route the momentum $P$ of the local rotation through the loops. At $P = 0$ none is needed, so the massless pion does not depend on it.

\subsection{Relation to Earlier Proofs}
\label{app:axwti_relation}

Equation~\eqref{eq:app_axwti_full} was derived for $m_q = 0$ in Ref.~\cite{Miramontes:2025imd} by a different route. There the DSE of $\Gamma_{5\mu}$ is written from the antiquark leg, which splits its loop corrections into a graph with $\Gamma_{5\mu}$ and a graph with a gluon--axial-vector vertex $G_5^{\mu\nu}$. When the equation is contracted with $P_\mu$ and the identity for $\Gamma_{5\mu}$ is inserted under the integral, the first graph reproduces the quark self-energies up to a remainder that contains $\delta_5\Gamma_{qg}^\nu$. The second graph cancels this remainder because $G_5^{\mu\nu}$ satisfies Eq.~\eqref{eq:app_wti_vertex} at $m_q = 0$, an identity that goes back to Ref.~\cite{Chang:2009zb}. Reference~\cite{Miramontes:2025imd} derives it from the chiral transformation of the exact correlation functions, and then verifies it graph by graph in the one-loop dressed truncation.

The two formulations describe the same equations. Up to conventions, $G_5^{\mu\nu}$ is the vertex response $H_{5\mu}^\nu$, and the two graphs are $\mathcal{K}_{\mathrm{ladder}}$ and $\mathcal{K}_{\mathrm{aux}}$ acting on $\Gamma_{5\mu}$. At 3PI-3L, the eight one-loop dressed graphs of $G_5^{\mu\nu}$ are those of Eq.~\eqref{eq:aux_response} and Fig.~\ref{fig:cuts}: three from cutting a quark propagator in the Abelian and non-Abelian triangles, and five from replacing a quark--gluon vertex by its response. The proofs differ in what they assume and how far they reach. In Ref.~\cite{Miramontes:2025imd}, the identity for $G_5^{\mu\nu}$ is the central input and has to be verified for each truncation. Here it is a consequence of the solved vertex equation and the invariance of the action. No individual graph has to be examined, and the result holds for every truncation of an $n$PI action, including the four-loop trident used in this work, and for $m_q \neq 0$, which Ref.~\cite{Miramontes:2025imd} leaves to future work. On the other hand, the identities derived there for the exact correlation functions do not refer to an effective action. In both approaches, the calculation shows that the right-hand side of Eq.~\eqref{eq:app_axwti_full} solves the contracted vertex equation; the equality itself rests on the uniqueness argument of step (iii).

Reference~\cite{Ferreira:2025wpu} simplifies this system, again for $m_q = 0$. It drops the five graphs that contain $G_5^{\mu\nu}$ on the right-hand side, and at the same time replaces every quark--gluon vertex inside the loops of the vertex equation by $\gamma^\mu V(k^2)$, where $V$ depends on the momentum of the attached gluon only. In our notation, $\Gamma_{qg} = Z_{1F}\gamma + \Lambda_{qg}[S;V]$ is then an explicit functional of $S$. With $\partial\Lambda_{qg}/\partial\Gamma_{qg} = 0$, the three quark cuts are the complete response, and the kernel is still the total derivative of the self-energy. The input vertex is inert, $U^\dagger\gamma^\mu U^\dagger\,V = \gamma^\mu V$, so that $V$ plays the role of a gauge input in the sense of Sec.~\ref{sec:modelling}. Steps (i)--(iii) therefore apply unchanged for any $V$ and any $P$, and also for $m_q \neq 0$, where Ref.~\cite{Ferreira:2026gbe} extends the proof of Ref.~\cite{Ferreira:2025wpu} and identifies the kernel with the derivative of the self-energy. The identity is exact, but for a modified vertex equation: chirally odd dressings are generated in $\Gamma_{qg}$ and enter the gap equation, but do not feed back into the loops of the vertex equation. Here this feedback is kept, and its counterpart in the kernel is the term $\partial\Lambda_{qg}/\partial\Gamma_{qg}$ of Eq.~\eqref{eq:aux_response}.

\subsection{Consequences of Approximate Vertex Equations}
\label{app:approx_eom}

Even exact $n$PI vertex equations match 1PI DSEs only up to the truncation order~\cite{Carrington:2011dw}. An approximate vertex $\tilde{\Gamma}[S]$ has a non-zero stationarity defect $\Delta E_\Gamma[S] \equiv E_\Gamma[S, \tilde{\Gamma}[S]]$. We insert it into $\Gamma_{\mathrm{int}}[S, \Gamma] = \tfrac{1}{2}\Tr[S(2\Gamma_0 - \Gamma)S\Gamma]D + \mathcal{T}[S, \Gamma]$, where the factors $\ii g T^a$ are kept inside $\Gamma_0$ and $\Gamma$ for brevity. At exact stationarity, $E_\Gamma = DS(\Gamma_0 - \Gamma)S + \delta\mathcal{T}/\delta\Gamma = 0$, contracting with $\Gamma$, applying Eq.~\eqref{eq:counting}, and amputating the outer $S$ reduces the self-energy $\Sigma = -(2\Gamma_0 - \Gamma)S\Gamma D - \delta\mathcal{T}/\delta S^T$ to $\Sigma_{\mathrm{DSE}} = -\Gamma_0 S\Gamma D$. With $\tilde{\Gamma}[S]$ inserted before $S$ is varied, this no longer holds, and a spurious derivative term appears:
\begin{equation}
  \frac{\dd\Gamma[S, \tilde{\Gamma}[S]]}{\dd S}
  = \left.\frac{\partial\Gamma}{\partial S}\right|_{\tilde{\Gamma}}
  + \Delta E_\Gamma[S] \cdot \frac{\delta\tilde{\Gamma}}{\delta S}
  \neq \left.\frac{\partial\Gamma}{\partial S}\right|_{\tilde{\Gamma}}\;.
  \label{eq:eom_defect}
\end{equation}
The back-substituted variation, Eq.~\eqref{eq:one_bare} at $\tilde{\Gamma}$, and the unreduced self-energy are then three distinct gap equations:
\begin{itemize}
  \item If $\tilde{\Gamma}[S]$ remains a chirally covariant functional of $S$ (e.g., a single skeleton iteration~\cite{Munczek:1994zz,Bender:1996bb}) and $K = \dd\tilde{\Sigma}/\dd S$ is differentiated consistently, $m_\pi = 0$ survives, though $\dd(-\Gamma_0 S\tilde{\Gamma}D)/\dd S$ ceases to be a symmetric Hessian derivative, losing guaranteed exchange symmetry and canonical normalization.
  \item If the kernel omits $\delta\tilde{\Gamma}/\delta S$ (explicit cut alone) or mixes the stationary kernel with an approximate $\tilde{\Sigma}$, the axWTI fails at $\mathcal{O}(\Delta E_\Gamma)$.
  \item If $\tilde{\Gamma}$ is a frozen input carrying chirally odd dressings, Eq.~\eqref{eq:sigma_covariance} fails outright and no cut kernel restores a massless pion.
\end{itemize}
By contrast, gauge-sector residuals multiply $\delta_5\mathcal{G} = 0$ and never disturb chiral symmetry.

\section{Numerical Implementation}
\label{app:numerics}

All loop integrals use an ultraviolet cutoff $\Lambda^2 = 10^5\GeV^2$ (before the rescaling of the 3PI input by $1.08$, Appendix~\ref{app:conventions}), matching the gauge sector, whose solution is evaluated directly on its native grid~\cite{PaperIb}. The quark dressings $A(p^2)$ and $B(p^2)$ are discretized on $48$ logarithmic radial nodes, and the eight transverse dressings of $\Gamma_{qg}$ on $55$ slices in $S_0$ across the $(\xi, u)$ wedge of Eq.~\eqref{eq:vertex_variables}, covering both the soft-gluon and soft-quark sectors. Dressings are interpolated cubically in $\ln S_0$, monotonically on Chebyshev--Lobatto nodes in $\xi$, and by low-order polynomials in $u$ (quadratic in the soft-gluon sector and quartic in the soft-quark sector). To avoid evaluating a nested loop repeatedly, the inner loop of the trident is pre-tabulated over its three kinematic invariants.

The coupled propagator and vertex equations are solved by Anderson acceleration to a relative residual below $10^{-5}$. Inside each application of the Bethe--Salpeter kernel, the linear vertex-response equation~\eqref{eq:aux_response} is solved by GMRES using exact analytical linearizations of all vertex diagrams (Fig.~\ref{fig:cuts}). At $P^2 > 0$, the angular dependence of the four pion dressings on $\hat{p}\cdot\hat{P}$ is integrated with an eight-point Gauss--Legendre rule (four independent nodes by charge conjugation), while the $24$ dressings of the vertex response are sampled over the two angles specifying the direction of $P$ relative to the vertex momentum plane. The slope $-\dd\lambda/\dd P^2$ at $P^2 = 0$ (entering $f_\pi$ via Eq.~\eqref{eq:fpi_slope}) is extracted by extrapolating $(1 - \lambda)/P^2$ quadratically from $P^2 = 0.01$, $0.02$, and $0.04\GeV^2$. For the 3PI input without the leg model, these are the values before the rescaling, and results quoted at $P = 0.1\GeV$ are read from polynomials in $P^2$ through the calculated points. Key quark and pion observables were cross-checked with a second, independent solver implementation.

\bibliography{references}

\begin{thebibliography}{74}%
\makeatletter
\providecommand \@ifxundefined [1]{%
 \@ifx{#1\undefined}
}%
\providecommand \@ifnum [1]{%
 \ifnum #1\expandafter \@firstoftwo
 \else \expandafter \@secondoftwo
 \fi
}%
\providecommand \@ifx [1]{%
 \ifx #1\expandafter \@firstoftwo
 \else \expandafter \@secondoftwo
 \fi
}%
\providecommand \natexlab [1]{#1}%
\providecommand \enquote  [1]{``#1''}%
\providecommand \bibnamefont  [1]{#1}%
\providecommand \bibfnamefont [1]{#1}%
\providecommand \citenamefont [1]{#1}%
\providecommand \href@noop [0]{\@secondoftwo}%
\providecommand \href [0]{\begingroup \@sanitize@url \@href}%
\providecommand \@href[1]{\@@startlink{#1}\@@href}%
\providecommand \@@href[1]{\endgroup#1\@@endlink}%
\providecommand \@sanitize@url [0]{\catcode `\\12\catcode `\$12\catcode
  `\&12\catcode `\#12\catcode `\^12\catcode `\_12\catcode `\%12\relax}%
\providecommand \@@startlink[1]{}%
\providecommand \@@endlink[0]{}%
\providecommand \url  [0]{\begingroup\@sanitize@url \@url }%
\providecommand \@url [1]{\endgroup\@href {#1}{\urlprefix }}%
\providecommand \urlprefix  [0]{URL }%
\providecommand \Eprint [0]{\href }%
\providecommand \doibase [0]{https://doi.org/}%
\providecommand \selectlanguage [0]{\@gobble}%
\providecommand \bibinfo  [0]{\@secondoftwo}%
\providecommand \bibfield  [0]{\@secondoftwo}%
\providecommand \translation [1]{[#1]}%
\providecommand \BibitemOpen [0]{}%
\providecommand \bibitemStop [0]{}%
\providecommand \bibitemNoStop [0]{.\EOS\space}%
\providecommand \EOS [0]{\spacefactor3000\relax}%
\providecommand \BibitemShut  [1]{\csname bibitem#1\endcsname}%
\let\auto@bib@innerbib\@empty
\bibitem [{\citenamefont {Roberts}\ and\ \citenamefont
  {Williams}(1994)}]{Roberts:1994dr}%
  \BibitemOpen
  \bibfield  {author} {\bibinfo {author} {\bibfnamefont {C.~D.}\ \bibnamefont
  {Roberts}}\ and\ \bibinfo {author} {\bibfnamefont {A.~G.}\ \bibnamefont
  {Williams}},\ }\bibfield  {title} {\bibinfo {title} {{Dyson-Schwinger
  equations and their application to hadronic physics}},\ }\href
  {https://doi.org/10.1016/0146-6410(94)90049-3} {\bibfield  {journal}
  {\bibinfo  {journal} {Prog. Part. Nucl. Phys.}\ }\textbf {\bibinfo {volume}
  {33}},\ \bibinfo {pages} {477} (\bibinfo {year} {1994})},\ \Eprint
  {https://arxiv.org/abs/hep-ph/9403224} {arXiv:hep-ph/9403224} \BibitemShut
  {NoStop}%
\bibitem [{\citenamefont {Alkofer}\ and\ \citenamefont {von
  Smekal}(2001)}]{Alkofer:2000wg}%
  \BibitemOpen
  \bibfield  {author} {\bibinfo {author} {\bibfnamefont {R.}~\bibnamefont
  {Alkofer}}\ and\ \bibinfo {author} {\bibfnamefont {L.}~\bibnamefont {von
  Smekal}},\ }\bibfield  {title} {\bibinfo {title} {{The infrared behavior of
  QCD Green's functions: Confinement, dynamical symmetry breaking, and hadrons
  as relativistic bound states}},\ }\href
  {https://doi.org/10.1016/S0370-1573(01)00010-2} {\bibfield  {journal}
  {\bibinfo  {journal} {Phys. Rept.}\ }\textbf {\bibinfo {volume} {353}},\
  \bibinfo {pages} {281} (\bibinfo {year} {2001})},\ \Eprint
  {https://arxiv.org/abs/hep-ph/0007355} {arXiv:hep-ph/0007355} \BibitemShut
  {NoStop}%
\bibitem [{\citenamefont {Maris}\ and\ \citenamefont
  {Roberts}(2003)}]{Maris:2003vk}%
  \BibitemOpen
  \bibfield  {author} {\bibinfo {author} {\bibfnamefont {P.}~\bibnamefont
  {Maris}}\ and\ \bibinfo {author} {\bibfnamefont {C.~D.}\ \bibnamefont
  {Roberts}},\ }\bibfield  {title} {\bibinfo {title} {{Dyson-Schwinger
  equations: A Tool for hadron physics}},\ }\href
  {https://doi.org/10.1142/S0218301303001326} {\bibfield  {journal} {\bibinfo
  {journal} {Int. J. Mod. Phys. E}\ }\textbf {\bibinfo {volume} {12}},\
  \bibinfo {pages} {297} (\bibinfo {year} {2003})},\ \Eprint
  {https://arxiv.org/abs/nucl-th/0301049} {arXiv:nucl-th/0301049} \BibitemShut
  {NoStop}%
\bibitem [{\citenamefont {Fischer}(2006)}]{Fischer:2006ub}%
  \BibitemOpen
  \bibfield  {author} {\bibinfo {author} {\bibfnamefont {C.~S.}\ \bibnamefont
  {Fischer}},\ }\bibfield  {title} {\bibinfo {title} {{Infrared properties of
  QCD from Dyson-Schwinger equations}},\ }\href
  {https://doi.org/10.1088/0954-3899/32/8/R02} {\bibfield  {journal} {\bibinfo
  {journal} {J. Phys. G}\ }\textbf {\bibinfo {volume} {32}},\ \bibinfo {pages}
  {R253} (\bibinfo {year} {2006})},\ \Eprint
  {https://arxiv.org/abs/hep-ph/0605173} {arXiv:hep-ph/0605173} \BibitemShut
  {NoStop}%
\bibitem [{\citenamefont {Pawlowski}(2007)}]{Pawlowski:2005xe}%
  \BibitemOpen
  \bibfield  {author} {\bibinfo {author} {\bibfnamefont {J.~M.}\ \bibnamefont
  {Pawlowski}},\ }\bibfield  {title} {\bibinfo {title} {{Aspects of the
  functional renormalisation group}},\ }\href
  {https://doi.org/10.1016/j.aop.2007.01.007} {\bibfield  {journal} {\bibinfo
  {journal} {Annals Phys.}\ }\textbf {\bibinfo {volume} {322}},\ \bibinfo
  {pages} {2831} (\bibinfo {year} {2007})},\ \Eprint
  {https://arxiv.org/abs/hep-th/0512261} {arXiv:hep-th/0512261} \BibitemShut
  {NoStop}%
\bibitem [{\citenamefont {Bashir}\ \emph {et~al.}(2012)\citenamefont {Bashir},
  \citenamefont {Chang}, \citenamefont {Cloet}, \citenamefont {El-Bennich},
  \citenamefont {Liu}, \citenamefont {Roberts},\ and\ \citenamefont
  {Tandy}}]{Bashir:2012fs}%
  \BibitemOpen
  \bibfield  {author} {\bibinfo {author} {\bibfnamefont {A.}~\bibnamefont
  {Bashir}}, \bibinfo {author} {\bibfnamefont {L.}~\bibnamefont {Chang}},
  \bibinfo {author} {\bibfnamefont {I.~C.}\ \bibnamefont {Cloet}}, \bibinfo
  {author} {\bibfnamefont {B.}~\bibnamefont {El-Bennich}}, \bibinfo {author}
  {\bibfnamefont {Y.-X.}\ \bibnamefont {Liu}}, \bibinfo {author} {\bibfnamefont
  {C.~D.}\ \bibnamefont {Roberts}},\ and\ \bibinfo {author} {\bibfnamefont
  {P.~C.}\ \bibnamefont {Tandy}},\ }\bibfield  {title} {\bibinfo {title}
  {{Collective perspective on advances in Dyson-Schwinger Equation QCD}},\
  }\href {https://doi.org/10.1088/0253-6102/58/1/16} {\bibfield  {journal}
  {\bibinfo  {journal} {Commun. Theor. Phys.}\ }\textbf {\bibinfo {volume}
  {58}},\ \bibinfo {pages} {79} (\bibinfo {year} {2012})},\ \Eprint
  {https://arxiv.org/abs/1201.3366} {arXiv:1201.3366 [nucl-th]} \BibitemShut
  {NoStop}%
\bibitem [{\citenamefont {Eichmann}\ \emph {et~al.}(2016)\citenamefont
  {Eichmann}, \citenamefont {Sanchis-Alepuz}, \citenamefont {Williams},
  \citenamefont {Alkofer},\ and\ \citenamefont {Fischer}}]{Eichmann:2016yit}%
  \BibitemOpen
  \bibfield  {author} {\bibinfo {author} {\bibfnamefont {G.}~\bibnamefont
  {Eichmann}}, \bibinfo {author} {\bibfnamefont {H.}~\bibnamefont
  {Sanchis-Alepuz}}, \bibinfo {author} {\bibfnamefont {R.}~\bibnamefont
  {Williams}}, \bibinfo {author} {\bibfnamefont {R.}~\bibnamefont {Alkofer}},\
  and\ \bibinfo {author} {\bibfnamefont {C.~S.}\ \bibnamefont {Fischer}},\
  }\bibfield  {title} {\bibinfo {title} {{Baryons as relativistic three-quark
  bound states}},\ }\href {https://doi.org/10.1016/j.ppnp.2016.07.001}
  {\bibfield  {journal} {\bibinfo  {journal} {Prog. Part. Nucl. Phys.}\
  }\textbf {\bibinfo {volume} {91}},\ \bibinfo {pages} {1} (\bibinfo {year}
  {2016})},\ \Eprint {https://arxiv.org/abs/1606.09602} {arXiv:1606.09602
  [hep-ph]} \BibitemShut {NoStop}%
\bibitem [{\citenamefont {Huber}(2020{\natexlab{a}})}]{Huber:2018ned}%
  \BibitemOpen
  \bibfield  {author} {\bibinfo {author} {\bibfnamefont {M.~Q.}\ \bibnamefont
  {Huber}},\ }\bibfield  {title} {\bibinfo {title} {{Nonperturbative properties
  of Yang{\textendash}Mills theories}},\ }\href
  {https://doi.org/10.1016/j.physrep.2020.04.004} {\bibfield  {journal}
  {\bibinfo  {journal} {Phys. Rept.}\ }\textbf {\bibinfo {volume} {879}},\
  \bibinfo {pages} {1} (\bibinfo {year} {2020}{\natexlab{a}})},\ \Eprint
  {https://arxiv.org/abs/1808.05227} {arXiv:1808.05227 [hep-ph]} \BibitemShut
  {NoStop}%
\bibitem [{\citenamefont {Dupuis}\ \emph {et~al.}(2021)\citenamefont {Dupuis},
  \citenamefont {Canet}, \citenamefont {Eichhorn}, \citenamefont {Metzner},
  \citenamefont {Pawlowski}, \citenamefont {Tissier},\ and\ \citenamefont
  {Wschebor}}]{Dupuis:2020fhh}%
  \BibitemOpen
  \bibfield  {author} {\bibinfo {author} {\bibfnamefont {N.}~\bibnamefont
  {Dupuis}}, \bibinfo {author} {\bibfnamefont {L.}~\bibnamefont {Canet}},
  \bibinfo {author} {\bibfnamefont {A.}~\bibnamefont {Eichhorn}}, \bibinfo
  {author} {\bibfnamefont {W.}~\bibnamefont {Metzner}}, \bibinfo {author}
  {\bibfnamefont {J.~M.}\ \bibnamefont {Pawlowski}}, \bibinfo {author}
  {\bibfnamefont {M.}~\bibnamefont {Tissier}},\ and\ \bibinfo {author}
  {\bibfnamefont {N.}~\bibnamefont {Wschebor}},\ }\bibfield  {title} {\bibinfo
  {title} {{The nonperturbative functional renormalization group and its
  applications}},\ }\href {https://doi.org/10.1016/j.physrep.2021.01.001}
  {\bibfield  {journal} {\bibinfo  {journal} {Phys. Rept.}\ }\textbf {\bibinfo
  {volume} {910}},\ \bibinfo {pages} {1} (\bibinfo {year} {2021})},\ \Eprint
  {https://arxiv.org/abs/2006.04853} {arXiv:2006.04853 [cond-mat.stat-mech]}
  \BibitemShut {NoStop}%
\bibitem [{\citenamefont {Eichmann}(2026{\natexlab{a}})}]{Eichmann:2025wgs}%
  \BibitemOpen
  \bibfield  {author} {\bibinfo {author} {\bibfnamefont {G.}~\bibnamefont
  {Eichmann}},\ }\bibfield  {title} {\bibinfo {title} {{Hadron physics with
  functional methods}},\ }in\ \href
  {https://doi.org/10.1016/B978-0-443-26598-3.00032-8} {\emph {\bibinfo
  {booktitle} {{Encyclopedia of Particle Physics}}}},\ Vol.~\bibinfo {volume}
  {1},\ \bibinfo {editor} {edited by\ \bibinfo {editor} {\bibfnamefont {C.~S.}\
  \bibnamefont {Fischer}}}\ (\bibinfo  {publisher} {Elsevier},\ \bibinfo {year}
  {2026})\ pp.\ \bibinfo {pages} {465--484},\ \Eprint
  {https://arxiv.org/abs/2503.10397} {arXiv:2503.10397 [hep-ph]} \BibitemShut
  {NoStop}%
\bibitem [{\citenamefont {Binosi}\ \emph {et~al.}(2015)\citenamefont {Binosi},
  \citenamefont {Chang}, \citenamefont {Papavassiliou},\ and\ \citenamefont
  {Roberts}}]{Binosi:2014aea}%
  \BibitemOpen
  \bibfield  {author} {\bibinfo {author} {\bibfnamefont {D.}~\bibnamefont
  {Binosi}}, \bibinfo {author} {\bibfnamefont {L.}~\bibnamefont {Chang}},
  \bibinfo {author} {\bibfnamefont {J.}~\bibnamefont {Papavassiliou}},\ and\
  \bibinfo {author} {\bibfnamefont {C.~D.}\ \bibnamefont {Roberts}},\
  }\bibfield  {title} {\bibinfo {title} {{Bridging a gap between continuum-QCD
  and ab initio predictions of hadron observables}},\ }\href
  {https://doi.org/10.1016/j.physletb.2015.01.031} {\bibfield  {journal}
  {\bibinfo  {journal} {Phys. Lett. B}\ }\textbf {\bibinfo {volume} {742}},\
  \bibinfo {pages} {183} (\bibinfo {year} {2015})},\ \Eprint
  {https://arxiv.org/abs/1412.4782} {arXiv:1412.4782 [nucl-th]} \BibitemShut
  {NoStop}%
\bibitem [{\citenamefont {Maris}\ and\ \citenamefont
  {Roberts}(1997)}]{Maris:1997tm}%
  \BibitemOpen
  \bibfield  {author} {\bibinfo {author} {\bibfnamefont {P.}~\bibnamefont
  {Maris}}\ and\ \bibinfo {author} {\bibfnamefont {C.~D.}\ \bibnamefont
  {Roberts}},\ }\bibfield  {title} {\bibinfo {title} {{Pi- and K meson
  Bethe-Salpeter amplitudes}},\ }\href
  {https://doi.org/10.1103/PhysRevC.56.3369} {\bibfield  {journal} {\bibinfo
  {journal} {Phys. Rev. C}\ }\textbf {\bibinfo {volume} {56}},\ \bibinfo
  {pages} {3369} (\bibinfo {year} {1997})},\ \Eprint
  {https://arxiv.org/abs/nucl-th/9708029} {arXiv:nucl-th/9708029} \BibitemShut
  {NoStop}%
\bibitem [{\citenamefont {Maris}\ and\ \citenamefont
  {Tandy}(1999)}]{Maris:1999nt}%
  \BibitemOpen
  \bibfield  {author} {\bibinfo {author} {\bibfnamefont {P.}~\bibnamefont
  {Maris}}\ and\ \bibinfo {author} {\bibfnamefont {P.~C.}\ \bibnamefont
  {Tandy}},\ }\bibfield  {title} {\bibinfo {title} {{Bethe-Salpeter study of
  vector meson masses and decay constants}},\ }\href
  {https://doi.org/10.1103/PhysRevC.60.055214} {\bibfield  {journal} {\bibinfo
  {journal} {Phys. Rev. C}\ }\textbf {\bibinfo {volume} {60}},\ \bibinfo
  {pages} {055214} (\bibinfo {year} {1999})},\ \Eprint
  {https://arxiv.org/abs/nucl-th/9905056} {arXiv:nucl-th/9905056} \BibitemShut
  {NoStop}%
\bibitem [{\citenamefont {Munczek}(1995)}]{Munczek:1994zz}%
  \BibitemOpen
  \bibfield  {author} {\bibinfo {author} {\bibfnamefont {H.~J.}\ \bibnamefont
  {Munczek}},\ }\bibfield  {title} {\bibinfo {title} {{Dynamical chiral
  symmetry breaking, Goldstone's theorem and the consistency of the
  Schwinger-Dyson and Bethe-Salpeter Equations}},\ }\href
  {https://doi.org/10.1103/PhysRevD.52.4736} {\bibfield  {journal} {\bibinfo
  {journal} {Phys. Rev. D}\ }\textbf {\bibinfo {volume} {52}},\ \bibinfo
  {pages} {4736} (\bibinfo {year} {1995})},\ \Eprint
  {https://arxiv.org/abs/hep-th/9411239} {arXiv:hep-th/9411239} \BibitemShut
  {NoStop}%
\bibitem [{\citenamefont {Bender}\ \emph {et~al.}(1996)\citenamefont {Bender},
  \citenamefont {Roberts},\ and\ \citenamefont {Von~Smekal}}]{Bender:1996bb}%
  \BibitemOpen
  \bibfield  {author} {\bibinfo {author} {\bibfnamefont {A.}~\bibnamefont
  {Bender}}, \bibinfo {author} {\bibfnamefont {C.~D.}\ \bibnamefont
  {Roberts}},\ and\ \bibinfo {author} {\bibfnamefont {L.}~\bibnamefont
  {Von~Smekal}},\ }\bibfield  {title} {\bibinfo {title} {{Goldstone theorem and
  diquark confinement beyond rainbow ladder approximation}},\ }\href
  {https://doi.org/10.1016/0370-2693(96)00372-3} {\bibfield  {journal}
  {\bibinfo  {journal} {Phys. Lett. B}\ }\textbf {\bibinfo {volume} {380}},\
  \bibinfo {pages} {7} (\bibinfo {year} {1996})},\ \Eprint
  {https://arxiv.org/abs/nucl-th/9602012} {arXiv:nucl-th/9602012} \BibitemShut
  {NoStop}%
\bibitem [{\citenamefont {Fischer}\ and\ \citenamefont
  {Williams}(2009)}]{Fischer:2009jm}%
  \BibitemOpen
  \bibfield  {author} {\bibinfo {author} {\bibfnamefont {C.~S.}\ \bibnamefont
  {Fischer}}\ and\ \bibinfo {author} {\bibfnamefont {R.}~\bibnamefont
  {Williams}},\ }\bibfield  {title} {\bibinfo {title} {{Probing the gluon
  self-interaction in light mesons}},\ }\href
  {https://doi.org/10.1103/PhysRevLett.103.122001} {\bibfield  {journal}
  {\bibinfo  {journal} {Phys. Rev. Lett.}\ }\textbf {\bibinfo {volume} {103}},\
  \bibinfo {pages} {122001} (\bibinfo {year} {2009})},\ \Eprint
  {https://arxiv.org/abs/0905.2291} {arXiv:0905.2291 [hep-ph]} \BibitemShut
  {NoStop}%
\bibitem [{\citenamefont {Chang}\ and\ \citenamefont
  {Roberts}(2009)}]{Chang:2009zb}%
  \BibitemOpen
  \bibfield  {author} {\bibinfo {author} {\bibfnamefont {L.}~\bibnamefont
  {Chang}}\ and\ \bibinfo {author} {\bibfnamefont {C.~D.}\ \bibnamefont
  {Roberts}},\ }\bibfield  {title} {\bibinfo {title} {{Sketching the
  Bethe-Salpeter kernel}},\ }\href
  {https://doi.org/10.1103/PhysRevLett.103.081601} {\bibfield  {journal}
  {\bibinfo  {journal} {Phys. Rev. Lett.}\ }\textbf {\bibinfo {volume} {103}},\
  \bibinfo {pages} {081601} (\bibinfo {year} {2009})},\ \Eprint
  {https://arxiv.org/abs/0903.5461} {arXiv:0903.5461 [nucl-th]} \BibitemShut
  {NoStop}%
\bibitem [{\citenamefont {Qin}\ \emph {et~al.}(2012)\citenamefont {Qin},
  \citenamefont {Chang}, \citenamefont {Liu}, \citenamefont {Roberts},\ and\
  \citenamefont {Wilson}}]{Qin:2011xq}%
  \BibitemOpen
  \bibfield  {author} {\bibinfo {author} {\bibfnamefont {S.-x.}\ \bibnamefont
  {Qin}}, \bibinfo {author} {\bibfnamefont {L.}~\bibnamefont {Chang}}, \bibinfo
  {author} {\bibfnamefont {Y.-x.}\ \bibnamefont {Liu}}, \bibinfo {author}
  {\bibfnamefont {C.~D.}\ \bibnamefont {Roberts}},\ and\ \bibinfo {author}
  {\bibfnamefont {D.~J.}\ \bibnamefont {Wilson}},\ }\bibfield  {title}
  {\bibinfo {title} {{Investigation of rainbow-ladder truncation for excited
  and exotic mesons}},\ }\href {https://doi.org/10.1103/PhysRevC.85.035202}
  {\bibfield  {journal} {\bibinfo  {journal} {Phys. Rev. C}\ }\textbf {\bibinfo
  {volume} {85}},\ \bibinfo {pages} {035202} (\bibinfo {year} {2012})},\
  \Eprint {https://arxiv.org/abs/1109.3459} {arXiv:1109.3459 [nucl-th]}
  \BibitemShut {NoStop}%
\bibitem [{\citenamefont {Williams}\ \emph {et~al.}(2016)\citenamefont
  {Williams}, \citenamefont {Fischer},\ and\ \citenamefont
  {Heupel}}]{Williams:2015cvx}%
  \BibitemOpen
  \bibfield  {author} {\bibinfo {author} {\bibfnamefont {R.}~\bibnamefont
  {Williams}}, \bibinfo {author} {\bibfnamefont {C.~S.}\ \bibnamefont
  {Fischer}},\ and\ \bibinfo {author} {\bibfnamefont {W.}~\bibnamefont
  {Heupel}},\ }\bibfield  {title} {\bibinfo {title} {{Light mesons in QCD and
  unquenching effects from the 3PI effective action}},\ }\href
  {https://doi.org/10.1103/PhysRevD.93.034026} {\bibfield  {journal} {\bibinfo
  {journal} {Phys. Rev. D}\ }\textbf {\bibinfo {volume} {93}},\ \bibinfo
  {pages} {034026} (\bibinfo {year} {2016})},\ \Eprint
  {https://arxiv.org/abs/1512.00455} {arXiv:1512.00455 [hep-ph]} \BibitemShut
  {NoStop}%
\bibitem [{\citenamefont {Alkofer}\ \emph {et~al.}(2009)\citenamefont
  {Alkofer}, \citenamefont {Fischer}, \citenamefont {Llanes-Estrada},\ and\
  \citenamefont {Schwenzer}}]{Alkofer:2008tt}%
  \BibitemOpen
  \bibfield  {author} {\bibinfo {author} {\bibfnamefont {R.}~\bibnamefont
  {Alkofer}}, \bibinfo {author} {\bibfnamefont {C.~S.}\ \bibnamefont
  {Fischer}}, \bibinfo {author} {\bibfnamefont {F.~J.}\ \bibnamefont
  {Llanes-Estrada}},\ and\ \bibinfo {author} {\bibfnamefont {K.}~\bibnamefont
  {Schwenzer}},\ }\bibfield  {title} {\bibinfo {title} {{The Quark-gluon vertex
  in Landau gauge QCD: Its role in dynamical chiral symmetry breaking and quark
  confinement}},\ }\href {https://doi.org/10.1016/j.aop.2008.07.001} {\bibfield
   {journal} {\bibinfo  {journal} {Annals Phys.}\ }\textbf {\bibinfo {volume}
  {324}},\ \bibinfo {pages} {106} (\bibinfo {year} {2009})},\ \Eprint
  {https://arxiv.org/abs/0804.3042} {arXiv:0804.3042 [hep-ph]} \BibitemShut
  {NoStop}%
\bibitem [{\citenamefont {Williams}(2015)}]{Williams:2014iea}%
  \BibitemOpen
  \bibfield  {author} {\bibinfo {author} {\bibfnamefont {R.}~\bibnamefont
  {Williams}},\ }\bibfield  {title} {\bibinfo {title} {{The quark-gluon vertex
  in Landau gauge bound-state studies}},\ }\href
  {https://doi.org/10.1140/epja/i2015-15057-4} {\bibfield  {journal} {\bibinfo
  {journal} {Eur. Phys. J. A}\ }\textbf {\bibinfo {volume} {51}},\ \bibinfo
  {pages} {57} (\bibinfo {year} {2015})},\ \Eprint
  {https://arxiv.org/abs/1404.2545} {arXiv:1404.2545 [hep-ph]} \BibitemShut
  {NoStop}%
\bibitem [{\citenamefont {Cyrol}\ \emph {et~al.}(2018)\citenamefont {Cyrol},
  \citenamefont {Mitter}, \citenamefont {Pawlowski},\ and\ \citenamefont
  {Strodthoff}}]{Cyrol:2017ewj}%
  \BibitemOpen
  \bibfield  {author} {\bibinfo {author} {\bibfnamefont {A.~K.}\ \bibnamefont
  {Cyrol}}, \bibinfo {author} {\bibfnamefont {M.}~\bibnamefont {Mitter}},
  \bibinfo {author} {\bibfnamefont {J.~M.}\ \bibnamefont {Pawlowski}},\ and\
  \bibinfo {author} {\bibfnamefont {N.}~\bibnamefont {Strodthoff}},\ }\bibfield
   {title} {\bibinfo {title} {{Nonperturbative quark, gluon, and meson
  correlators of unquenched QCD}},\ }\href
  {https://doi.org/10.1103/PhysRevD.97.054006} {\bibfield  {journal} {\bibinfo
  {journal} {Phys. Rev. D}\ }\textbf {\bibinfo {volume} {97}},\ \bibinfo
  {pages} {054006} (\bibinfo {year} {2018})},\ \Eprint
  {https://arxiv.org/abs/1706.06326} {arXiv:1706.06326 [hep-ph]} \BibitemShut
  {NoStop}%
\bibitem [{\citenamefont {Bermudez}\ \emph {et~al.}(2017)\citenamefont
  {Bermudez}, \citenamefont {Albino}, \citenamefont {Bashir}, \citenamefont
  {Rovira},\ and\ \citenamefont {Rodr{\'\i}guez-Quintero}}]{Bermudez:2017bpo}%
  \BibitemOpen
  \bibfield  {author} {\bibinfo {author} {\bibfnamefont {R.}~\bibnamefont
  {Bermudez}}, \bibinfo {author} {\bibfnamefont {L.}~\bibnamefont {Albino}},
  \bibinfo {author} {\bibfnamefont {A.}~\bibnamefont {Bashir}}, \bibinfo
  {author} {\bibfnamefont {M.~J.}\ \bibnamefont {Rovira}},\ and\ \bibinfo
  {author} {\bibfnamefont {J.}~\bibnamefont {Rodr{\'\i}guez-Quintero}},\
  }\bibfield  {title} {\bibinfo {title} {{Quark-gluon vertex: A perturbation
  theory primer and beyond}},\ }\href
  {https://doi.org/10.1103/PhysRevD.95.034041} {\bibfield  {journal} {\bibinfo
  {journal} {Phys. Rev. D}\ }\textbf {\bibinfo {volume} {95}},\ \bibinfo
  {pages} {034041} (\bibinfo {year} {2017})},\ \Eprint
  {https://arxiv.org/abs/1702.04437} {arXiv:1702.04437 [hep-ph]} \BibitemShut
  {NoStop}%
\bibitem [{\citenamefont {Oliveira}\ \emph {et~al.}(2018)\citenamefont
  {Oliveira}, \citenamefont {Frederico}, \citenamefont {de~Paula},\ and\
  \citenamefont {de~Melo}}]{Oliveira:2018fkj}%
  \BibitemOpen
  \bibfield  {author} {\bibinfo {author} {\bibfnamefont {O.}~\bibnamefont
  {Oliveira}}, \bibinfo {author} {\bibfnamefont {T.}~\bibnamefont {Frederico}},
  \bibinfo {author} {\bibfnamefont {W.}~\bibnamefont {de~Paula}},\ and\
  \bibinfo {author} {\bibfnamefont {J.~P. B.~C.}\ \bibnamefont {de~Melo}},\
  }\bibfield  {title} {\bibinfo {title} {{Exploring the Quark-Gluon Vertex with
  Slavnov-Taylor Identities and Lattice Simulations}},\ }\href
  {https://doi.org/10.1140/epjc/s10052-018-6037-0} {\bibfield  {journal}
  {\bibinfo  {journal} {Eur. Phys. J. C}\ }\textbf {\bibinfo {volume} {78}},\
  \bibinfo {pages} {553} (\bibinfo {year} {2018})},\ \Eprint
  {https://arxiv.org/abs/1807.00675} {arXiv:1807.00675 [hep-ph]} \BibitemShut
  {NoStop}%
\bibitem [{\citenamefont {Gao}\ \emph {et~al.}(2021)\citenamefont {Gao},
  \citenamefont {Papavassiliou},\ and\ \citenamefont
  {Pawlowski}}]{Gao:2021wun}%
  \BibitemOpen
  \bibfield  {author} {\bibinfo {author} {\bibfnamefont {F.}~\bibnamefont
  {Gao}}, \bibinfo {author} {\bibfnamefont {J.}~\bibnamefont {Papavassiliou}},\
  and\ \bibinfo {author} {\bibfnamefont {J.~M.}\ \bibnamefont {Pawlowski}},\
  }\bibfield  {title} {\bibinfo {title} {{Fully coupled functional equations
  for the quark sector of QCD}},\ }\href
  {https://doi.org/10.1103/PhysRevD.103.094013} {\bibfield  {journal} {\bibinfo
   {journal} {Phys. Rev. D}\ }\textbf {\bibinfo {volume} {103}},\ \bibinfo
  {pages} {094013} (\bibinfo {year} {2021})},\ \Eprint
  {https://arxiv.org/abs/2102.13053} {arXiv:2102.13053 [hep-ph]} \BibitemShut
  {NoStop}%
\bibitem [{\citenamefont {Aguilar}\ \emph {et~al.}(2024)\citenamefont
  {Aguilar}, \citenamefont {Ferreira}, \citenamefont {Oliveira}, \citenamefont
  {Papavassiliou},\ and\ \citenamefont {Linhares}}]{Aguilar:2024ciu}%
  \BibitemOpen
  \bibfield  {author} {\bibinfo {author} {\bibfnamefont {A.~C.}\ \bibnamefont
  {Aguilar}}, \bibinfo {author} {\bibfnamefont {M.~N.}\ \bibnamefont
  {Ferreira}}, \bibinfo {author} {\bibfnamefont {B.~M.}\ \bibnamefont
  {Oliveira}}, \bibinfo {author} {\bibfnamefont {J.}~\bibnamefont
  {Papavassiliou}},\ and\ \bibinfo {author} {\bibfnamefont {G.~T.}\
  \bibnamefont {Linhares}},\ }\bibfield  {title} {\bibinfo {title} {{Infrared
  properties of the quark-gluon vertex in general kinematics}},\ }\href
  {https://doi.org/10.1140/epjc/s10052-024-13605-9} {\bibfield  {journal}
  {\bibinfo  {journal} {Eur. Phys. J. C}\ }\textbf {\bibinfo {volume} {84}},\
  \bibinfo {pages} {1231} (\bibinfo {year} {2024})},\ \Eprint
  {https://arxiv.org/abs/2408.15370} {arXiv:2408.15370 [hep-ph]} \BibitemShut
  {NoStop}%
\bibitem [{\citenamefont {Wieland}\ and\ \citenamefont
  {Alkofer}(2026)}]{Wieland:2026iml}%
  \BibitemOpen
  \bibfield  {author} {\bibinfo {author} {\bibfnamefont {G.}~\bibnamefont
  {Wieland}}\ and\ \bibinfo {author} {\bibfnamefont {R.}~\bibnamefont
  {Alkofer}},\ }\bibfield  {title} {\bibinfo {title} {{No planar degeneracy for
  the Landau gauge quark-gluon vertex}},\ }\href
  {https://doi.org/10.1140/epjc/s10052-026-16422-4} {\bibfield  {journal}
  {\bibinfo  {journal} {Eur. Phys. J. C}\ }\textbf {\bibinfo {volume} {86}},\
  \bibinfo {pages} {1202} (\bibinfo {year} {2026})},\ \Eprint
  {https://arxiv.org/abs/2604.20235} {arXiv:2604.20235 [hep-ph]} \BibitemShut
  {NoStop}%
\bibitem [{\citenamefont {Bender}\ \emph {et~al.}(2002)\citenamefont {Bender},
  \citenamefont {Detmold}, \citenamefont {Roberts},\ and\ \citenamefont
  {Thomas}}]{Bender:2002as}%
  \BibitemOpen
  \bibfield  {author} {\bibinfo {author} {\bibfnamefont {A.}~\bibnamefont
  {Bender}}, \bibinfo {author} {\bibfnamefont {W.}~\bibnamefont {Detmold}},
  \bibinfo {author} {\bibfnamefont {C.~D.}\ \bibnamefont {Roberts}},\ and\
  \bibinfo {author} {\bibfnamefont {A.~W.}\ \bibnamefont {Thomas}},\ }\bibfield
   {title} {\bibinfo {title} {{Bethe-Salpeter equation and a nonperturbative
  quark gluon vertex}},\ }\href {https://doi.org/10.1103/PhysRevC.65.065203}
  {\bibfield  {journal} {\bibinfo  {journal} {Phys. Rev. C}\ }\textbf {\bibinfo
  {volume} {65}},\ \bibinfo {pages} {065203} (\bibinfo {year} {2002})},\
  \Eprint {https://arxiv.org/abs/nucl-th/0202082} {arXiv:nucl-th/0202082}
  \BibitemShut {NoStop}%
\bibitem [{\citenamefont {Watson}\ \emph {et~al.}(2004)\citenamefont {Watson},
  \citenamefont {Cassing},\ and\ \citenamefont {Tandy}}]{Watson:2004kd}%
  \BibitemOpen
  \bibfield  {author} {\bibinfo {author} {\bibfnamefont {P.}~\bibnamefont
  {Watson}}, \bibinfo {author} {\bibfnamefont {W.}~\bibnamefont {Cassing}},\
  and\ \bibinfo {author} {\bibfnamefont {P.~C.}\ \bibnamefont {Tandy}},\
  }\bibfield  {title} {\bibinfo {title} {{Bethe-Salpeter meson masses beyond
  ladder approximation}},\ }\href {https://doi.org/10.1007/s00601-004-0067-x}
  {\bibfield  {journal} {\bibinfo  {journal} {Few Body Syst.}\ }\textbf
  {\bibinfo {volume} {35}},\ \bibinfo {pages} {129} (\bibinfo {year} {2004})},\
  \Eprint {https://arxiv.org/abs/hep-ph/0406340} {arXiv:hep-ph/0406340}
  \BibitemShut {NoStop}%
\bibitem [{\citenamefont {Bhagwat}\ \emph {et~al.}(2004)\citenamefont
  {Bhagwat}, \citenamefont {H{\"o}ll}, \citenamefont {Krassnigg}, \citenamefont
  {Roberts},\ and\ \citenamefont {Tandy}}]{Bhagwat:2004hn}%
  \BibitemOpen
  \bibfield  {author} {\bibinfo {author} {\bibfnamefont {M.~S.}\ \bibnamefont
  {Bhagwat}}, \bibinfo {author} {\bibfnamefont {A.}~\bibnamefont {H{\"o}ll}},
  \bibinfo {author} {\bibfnamefont {A.}~\bibnamefont {Krassnigg}}, \bibinfo
  {author} {\bibfnamefont {C.~D.}\ \bibnamefont {Roberts}},\ and\ \bibinfo
  {author} {\bibfnamefont {P.~C.}\ \bibnamefont {Tandy}},\ }\bibfield  {title}
  {\bibinfo {title} {{Aspects and consequences of a dressed quark gluon
  vertex}},\ }\href {https://doi.org/10.1103/PhysRevC.70.035205} {\bibfield
  {journal} {\bibinfo  {journal} {Phys. Rev. C}\ }\textbf {\bibinfo {volume}
  {70}},\ \bibinfo {pages} {035205} (\bibinfo {year} {2004})},\ \Eprint
  {https://arxiv.org/abs/nucl-th/0403012} {arXiv:nucl-th/0403012} \BibitemShut
  {NoStop}%
\bibitem [{\citenamefont {Williams}(2010)}]{Williams:2009wx}%
  \BibitemOpen
  \bibfield  {author} {\bibinfo {author} {\bibfnamefont {R.}~\bibnamefont
  {Williams}},\ }\bibfield  {title} {\bibinfo {title} {{Bethe-Salpeter studies
  of mesons beyond rainbow-ladder}},\ }\href
  {https://doi.org/10.1051/epjconf/20100303005} {\bibfield  {journal} {\bibinfo
   {journal} {EPJ Web Conf.}\ }\textbf {\bibinfo {volume} {3}},\ \bibinfo
  {pages} {03005} (\bibinfo {year} {2010})},\ \Eprint
  {https://arxiv.org/abs/0912.3494} {arXiv:0912.3494 [hep-ph]} \BibitemShut
  {NoStop}%
\bibitem [{\citenamefont {Chang}\ \emph
  {et~al.}(2011{\natexlab{a}})\citenamefont {Chang}, \citenamefont {Liu},\ and\
  \citenamefont {Roberts}}]{Chang:2010hb}%
  \BibitemOpen
  \bibfield  {author} {\bibinfo {author} {\bibfnamefont {L.}~\bibnamefont
  {Chang}}, \bibinfo {author} {\bibfnamefont {Y.-X.}\ \bibnamefont {Liu}},\
  and\ \bibinfo {author} {\bibfnamefont {C.~D.}\ \bibnamefont {Roberts}},\
  }\bibfield  {title} {\bibinfo {title} {{Dressed-quark anomalous magnetic
  moments}},\ }\href {https://doi.org/10.1103/PhysRevLett.106.072001}
  {\bibfield  {journal} {\bibinfo  {journal} {Phys. Rev. Lett.}\ }\textbf
  {\bibinfo {volume} {106}},\ \bibinfo {pages} {072001} (\bibinfo {year}
  {2011}{\natexlab{a}})},\ \Eprint {https://arxiv.org/abs/1009.3458}
  {arXiv:1009.3458 [nucl-th]} \BibitemShut {NoStop}%
\bibitem [{\citenamefont {Chang}\ and\ \citenamefont
  {Roberts}(2012)}]{Chang:2011ei}%
  \BibitemOpen
  \bibfield  {author} {\bibinfo {author} {\bibfnamefont {L.}~\bibnamefont
  {Chang}}\ and\ \bibinfo {author} {\bibfnamefont {C.~D.}\ \bibnamefont
  {Roberts}},\ }\bibfield  {title} {\bibinfo {title} {{Tracing masses of
  ground-state light-quark mesons}},\ }\href
  {https://doi.org/10.1103/PhysRevC.85.052201} {\bibfield  {journal} {\bibinfo
  {journal} {Phys. Rev. C}\ }\textbf {\bibinfo {volume} {85}},\ \bibinfo
  {pages} {052201} (\bibinfo {year} {2012})},\ \Eprint
  {https://arxiv.org/abs/1104.4821} {arXiv:1104.4821 [nucl-th]} \BibitemShut
  {NoStop}%
\bibitem [{\citenamefont {Chang}\ \emph
  {et~al.}(2011{\natexlab{b}})\citenamefont {Chang}, \citenamefont {Roberts},\
  and\ \citenamefont {Tandy}}]{Chang:2011vu}%
  \BibitemOpen
  \bibfield  {author} {\bibinfo {author} {\bibfnamefont {L.}~\bibnamefont
  {Chang}}, \bibinfo {author} {\bibfnamefont {C.~D.}\ \bibnamefont {Roberts}},\
  and\ \bibinfo {author} {\bibfnamefont {P.~C.}\ \bibnamefont {Tandy}},\
  }\bibfield  {title} {\bibinfo {title} {{Selected highlights from the study of
  mesons}},\ }\href@noop {} {\bibfield  {journal} {\bibinfo  {journal} {Chin.
  J. Phys.}\ }\textbf {\bibinfo {volume} {49}},\ \bibinfo {pages} {955}
  (\bibinfo {year} {2011}{\natexlab{b}})},\ \Eprint
  {https://arxiv.org/abs/1107.4003} {arXiv:1107.4003 [nucl-th]} \BibitemShut
  {NoStop}%
\bibitem [{\citenamefont {Qin}\ and\ \citenamefont
  {Roberts}(2021)}]{Qin:2020jig}%
  \BibitemOpen
  \bibfield  {author} {\bibinfo {author} {\bibfnamefont {S.-x.}\ \bibnamefont
  {Qin}}\ and\ \bibinfo {author} {\bibfnamefont {C.~D.}\ \bibnamefont
  {Roberts}},\ }\bibfield  {title} {\bibinfo {title} {{Resolving the
  Bethe-Salpeter kernel}},\ }\href
  {https://doi.org/10.1088/0256-307X/38/7/071201} {\bibfield  {journal}
  {\bibinfo  {journal} {Chin. Phys. Lett.}\ }\textbf {\bibinfo {volume} {38}},\
  \bibinfo {pages} {071201} (\bibinfo {year} {2021})},\ \Eprint
  {https://arxiv.org/abs/2009.13637} {arXiv:2009.13637 [hep-ph]} \BibitemShut
  {NoStop}%
\bibitem [{\citenamefont {Xu}\ \emph {et~al.}(2023)\citenamefont {Xu},
  \citenamefont {Yao}, \citenamefont {Qin}, \citenamefont {Cui},\ and\
  \citenamefont {Roberts}}]{Xu:2022kng}%
  \BibitemOpen
  \bibfield  {author} {\bibinfo {author} {\bibfnamefont {Z.-N.}\ \bibnamefont
  {Xu}}, \bibinfo {author} {\bibfnamefont {Z.-Q.}\ \bibnamefont {Yao}},
  \bibinfo {author} {\bibfnamefont {S.-X.}\ \bibnamefont {Qin}}, \bibinfo
  {author} {\bibfnamefont {Z.-F.}\ \bibnamefont {Cui}},\ and\ \bibinfo {author}
  {\bibfnamefont {C.~D.}\ \bibnamefont {Roberts}},\ }\bibfield  {title}
  {\bibinfo {title} {{Bethe{\textendash}Salpeter kernel and properties of
  strange-quark mesons}},\ }\href
  {https://doi.org/10.1140/epja/s10050-023-00951-7} {\bibfield  {journal}
  {\bibinfo  {journal} {Eur. Phys. J. A}\ }\textbf {\bibinfo {volume} {59}},\
  \bibinfo {pages} {39} (\bibinfo {year} {2023})},\ \Eprint
  {https://arxiv.org/abs/2208.13903} {arXiv:2208.13903 [hep-ph]} \BibitemShut
  {NoStop}%
\bibitem [{\citenamefont {Cornwall}\ \emph {et~al.}(1974)\citenamefont
  {Cornwall}, \citenamefont {Jackiw},\ and\ \citenamefont
  {Tomboulis}}]{Cornwall:1974vz}%
  \BibitemOpen
  \bibfield  {author} {\bibinfo {author} {\bibfnamefont {J.~M.}\ \bibnamefont
  {Cornwall}}, \bibinfo {author} {\bibfnamefont {R.}~\bibnamefont {Jackiw}},\
  and\ \bibinfo {author} {\bibfnamefont {E.}~\bibnamefont {Tomboulis}},\
  }\bibfield  {title} {\bibinfo {title} {{Effective Action for Composite
  Operators}},\ }\href {https://doi.org/10.1103/PhysRevD.10.2428} {\bibfield
  {journal} {\bibinfo  {journal} {Phys. Rev. D}\ }\textbf {\bibinfo {volume}
  {10}},\ \bibinfo {pages} {2428} (\bibinfo {year} {1974})}\BibitemShut
  {NoStop}%
\bibitem [{\citenamefont {Berges}(2004)}]{Berges:2004pu}%
  \BibitemOpen
  \bibfield  {author} {\bibinfo {author} {\bibfnamefont {J.}~\bibnamefont
  {Berges}},\ }\bibfield  {title} {\bibinfo {title} {{$N$-particle irreducible
  effective action techniques for gauge theories}},\ }\href
  {https://doi.org/10.1103/PhysRevD.70.105010} {\bibfield  {journal} {\bibinfo
  {journal} {Phys. Rev. D}\ }\textbf {\bibinfo {volume} {70}},\ \bibinfo
  {pages} {105010} (\bibinfo {year} {2004})},\ \Eprint
  {https://arxiv.org/abs/hep-ph/0401172} {arXiv:hep-ph/0401172} \BibitemShut
  {NoStop}%
\bibitem [{\citenamefont {Carrington}(2004)}]{Carrington:2004sn}%
  \BibitemOpen
  \bibfield  {author} {\bibinfo {author} {\bibfnamefont {M.~E.}\ \bibnamefont
  {Carrington}},\ }\bibfield  {title} {\bibinfo {title} {{The 4PI effective
  action for $\phi^4$ theory}},\ }\href
  {https://doi.org/10.1140/epjc/s2004-01849-6} {\bibfield  {journal} {\bibinfo
  {journal} {Eur. Phys. J. C}\ }\textbf {\bibinfo {volume} {35}},\ \bibinfo
  {pages} {383} (\bibinfo {year} {2004})},\ \Eprint
  {https://arxiv.org/abs/hep-ph/0401123} {arXiv:hep-ph/0401123} \BibitemShut
  {NoStop}%
\bibitem [{\citenamefont {Carrington}\ and\ \citenamefont
  {Guo}(2011)}]{Carrington:2010qq}%
  \BibitemOpen
  \bibfield  {author} {\bibinfo {author} {\bibfnamefont {M.~E.}\ \bibnamefont
  {Carrington}}\ and\ \bibinfo {author} {\bibfnamefont {Y.}~\bibnamefont
  {Guo}},\ }\bibfield  {title} {\bibinfo {title} {{Techniques for $n$-Particle
  Irreducible Effective Theories}},\ }\href
  {https://doi.org/10.1103/PhysRevD.83.016006} {\bibfield  {journal} {\bibinfo
  {journal} {Phys. Rev. D}\ }\textbf {\bibinfo {volume} {83}},\ \bibinfo
  {pages} {016006} (\bibinfo {year} {2011})},\ \Eprint
  {https://arxiv.org/abs/1010.2978} {arXiv:1010.2978 [hep-ph]} \BibitemShut
  {NoStop}%
\bibitem [{\citenamefont {Binosi}\ \emph {et~al.}(2016)\citenamefont {Binosi},
  \citenamefont {Chang}, \citenamefont {Papavassiliou}, \citenamefont {Qin},\
  and\ \citenamefont {Roberts}}]{Binosi:2016rxz}%
  \BibitemOpen
  \bibfield  {author} {\bibinfo {author} {\bibfnamefont {D.}~\bibnamefont
  {Binosi}}, \bibinfo {author} {\bibfnamefont {L.}~\bibnamefont {Chang}},
  \bibinfo {author} {\bibfnamefont {J.}~\bibnamefont {Papavassiliou}}, \bibinfo
  {author} {\bibfnamefont {S.-X.}\ \bibnamefont {Qin}},\ and\ \bibinfo {author}
  {\bibfnamefont {C.~D.}\ \bibnamefont {Roberts}},\ }\bibfield  {title}
  {\bibinfo {title} {{Symmetry preserving truncations of the gap and
  Bethe-Salpeter equations}},\ }\href
  {https://doi.org/10.1103/PhysRevD.93.096010} {\bibfield  {journal} {\bibinfo
  {journal} {Phys. Rev. D}\ }\textbf {\bibinfo {volume} {93}},\ \bibinfo
  {pages} {096010} (\bibinfo {year} {2016})},\ \Eprint
  {https://arxiv.org/abs/1601.05441} {arXiv:1601.05441 [nucl-th]} \BibitemShut
  {NoStop}%
\bibitem [{\citenamefont {Miramontes}\ \emph {et~al.}(2025)\citenamefont
  {Miramontes}, \citenamefont {Morgado~Ch{\'a}vez}, \citenamefont
  {Papavassiliou},\ and\ \citenamefont {Pawlowski}}]{Miramontes:2025imd}%
  \BibitemOpen
  \bibfield  {author} {\bibinfo {author} {\bibfnamefont {{\'A}.~S.}\
  \bibnamefont {Miramontes}}, \bibinfo {author} {\bibfnamefont {J.~M.}\
  \bibnamefont {Morgado~Ch{\'a}vez}}, \bibinfo {author} {\bibfnamefont
  {J.}~\bibnamefont {Papavassiliou}},\ and\ \bibinfo {author} {\bibfnamefont
  {J.~M.}\ \bibnamefont {Pawlowski}},\ }\bibfield  {title} {\bibinfo {title}
  {{A comprehensive approach to the physics of mesons}},\ }\href
  {https://doi.org/10.1140/epjc/s10052-025-14774-x} {\bibfield  {journal}
  {\bibinfo  {journal} {Eur. Phys. J. C}\ }\textbf {\bibinfo {volume} {85}},\
  \bibinfo {pages} {1055} (\bibinfo {year} {2025})},\ \Eprint
  {https://arxiv.org/abs/2507.15646} {arXiv:2507.15646 [hep-ph]} \BibitemShut
  {NoStop}%
\bibitem [{\citenamefont {Ferreira}\ \emph
  {et~al.}(2026{\natexlab{a}})\citenamefont {Ferreira}, \citenamefont
  {Miramontes}, \citenamefont {Morgado}, \citenamefont {Papavassiliou},\ and\
  \citenamefont {Pawlowski}}]{Ferreira:2025wpu}%
  \BibitemOpen
  \bibfield  {author} {\bibinfo {author} {\bibfnamefont {M.~N.}\ \bibnamefont
  {Ferreira}}, \bibinfo {author} {\bibfnamefont {{\'A}.~S.}\ \bibnamefont
  {Miramontes}}, \bibinfo {author} {\bibfnamefont {J.~M.}\ \bibnamefont
  {Morgado}}, \bibinfo {author} {\bibfnamefont {J.}~\bibnamefont
  {Papavassiliou}},\ and\ \bibinfo {author} {\bibfnamefont {J.~M.}\
  \bibnamefont {Pawlowski}},\ }\bibfield  {title} {\bibinfo {title} {{Pion
  physics with dressed quark-gluon vertices}},\ }\href
  {https://doi.org/10.1140/epjc/s10052-026-15487-5} {\bibfield  {journal}
  {\bibinfo  {journal} {Eur. Phys. J. C}\ }\textbf {\bibinfo {volume} {86}},\
  \bibinfo {pages} {325} (\bibinfo {year} {2026}{\natexlab{a}})},\ \Eprint
  {https://arxiv.org/abs/2512.04853} {arXiv:2512.04853 [hep-ph]} \BibitemShut
  {NoStop}%
\bibitem [{\citenamefont {Huber}\ \emph {et~al.}(2025)\citenamefont {Huber},
  \citenamefont {Fischer},\ and\ \citenamefont
  {Sanchis-Alepuz}}]{Huber:2025kwy}%
  \BibitemOpen
  \bibfield  {author} {\bibinfo {author} {\bibfnamefont {M.~Q.}\ \bibnamefont
  {Huber}}, \bibinfo {author} {\bibfnamefont {C.~S.}\ \bibnamefont {Fischer}},\
  and\ \bibinfo {author} {\bibfnamefont {H.}~\bibnamefont {Sanchis-Alepuz}},\
  }\bibfield  {title} {\bibinfo {title} {{Apparent convergence in functional
  glueball calculations}},\ }\href
  {https://doi.org/10.1140/epjc/s10052-025-14590-3} {\bibfield  {journal}
  {\bibinfo  {journal} {Eur. Phys. J. C}\ }\textbf {\bibinfo {volume} {85}},\
  \bibinfo {pages} {859} (\bibinfo {year} {2025})},\ \Eprint
  {https://arxiv.org/abs/2503.03821} {arXiv:2503.03821 [hep-ph]} \BibitemShut
  {NoStop}%
\bibitem [{\citenamefont {Huber}(2026)}]{Huber:2025cbd}%
  \BibitemOpen
  \bibfield  {author} {\bibinfo {author} {\bibfnamefont {M.~Q.}\ \bibnamefont
  {Huber}},\ }\bibfield  {title} {\bibinfo {title} {{A beginner's guide to
  functional methods in particle physics}},\ }in\ \href
  {https://doi.org/10.1016/B978-0-443-26598-3.00077-8} {\emph {\bibinfo
  {booktitle} {{Encyclopedia of Particle Physics}}}},\ Vol.~\bibinfo {volume}
  {1},\ \bibinfo {editor} {edited by\ \bibinfo {editor} {\bibfnamefont {C.~S.}\
  \bibnamefont {Fischer}}}\ (\bibinfo  {publisher} {Elsevier},\ \bibinfo {year}
  {2026})\ pp.\ \bibinfo {pages} {201--226},\ \Eprint
  {https://arxiv.org/abs/2510.18960} {arXiv:2510.18960 [hep-ph]} \BibitemShut
  {NoStop}%
\bibitem [{\citenamefont {Wessely}\ and\ \citenamefont
  {Huber}(2026)}]{Wessely:2026cqq}%
  \BibitemOpen
  \bibfield  {author} {\bibinfo {author} {\bibfnamefont {J.}~\bibnamefont
  {Wessely}}\ and\ \bibinfo {author} {\bibfnamefont {M.~Q.}\ \bibnamefont
  {Huber}},\ }\href@noop {} {\bibinfo {title} {{Hadronic resonances from the
  4PI effective action of QCD}}} (\bibinfo {year} {2026}),\ \Eprint
  {https://arxiv.org/abs/2610.40390} {arXiv:2610.40390 [hep-ph]} \BibitemShut
  {NoStop}%
\bibitem [{\citenamefont {Carrington}\ and\ \citenamefont
  {Guo}(2012)}]{Carrington:2011dw}%
  \BibitemOpen
  \bibfield  {author} {\bibinfo {author} {\bibfnamefont {M.~E.}\ \bibnamefont
  {Carrington}}\ and\ \bibinfo {author} {\bibfnamefont {Y.}~\bibnamefont
  {Guo}},\ }\bibfield  {title} {\bibinfo {title} {{A New Method to Calculate
  the n-Particle Irreducible Effective Action}},\ }\href
  {https://doi.org/10.1103/PhysRevD.85.076008} {\bibfield  {journal} {\bibinfo
  {journal} {Phys. Rev. D}\ }\textbf {\bibinfo {volume} {85}},\ \bibinfo
  {pages} {076008} (\bibinfo {year} {2012})},\ \Eprint
  {https://arxiv.org/abs/1109.5169} {arXiv:1109.5169 [hep-ph]} \BibitemShut
  {NoStop}%
\bibitem [{\citenamefont {Heupel}\ and\ \citenamefont {Williams}()}]{PaperIb}%
  \BibitemOpen
  \bibfield  {author} {\bibinfo {author} {\bibfnamefont {W.}~\bibnamefont
  {Heupel}}\ and\ \bibinfo {author} {\bibfnamefont {R.}~\bibnamefont
  {Williams}},\ }\bibfield  {title} {\bibinfo {title} {{Landau-gauge
  Yang--Mills correlation functions from the 3PI effective action at three and
  four loops}},\ }\bibinfo {note} {in preparation}\BibitemShut {NoStop}%
\bibitem [{\citenamefont {Carrington}\ \emph {et~al.}(2013)\citenamefont
  {Carrington}, \citenamefont {Fu}, \citenamefont {Fugleberg}, \citenamefont
  {Pickering},\ and\ \citenamefont {Russell}}]{Carrington:2013koa}%
  \BibitemOpen
  \bibfield  {author} {\bibinfo {author} {\bibfnamefont {M.~E.}\ \bibnamefont
  {Carrington}}, \bibinfo {author} {\bibfnamefont {W.}~\bibnamefont {Fu}},
  \bibinfo {author} {\bibfnamefont {T.}~\bibnamefont {Fugleberg}}, \bibinfo
  {author} {\bibfnamefont {D.}~\bibnamefont {Pickering}},\ and\ \bibinfo
  {author} {\bibfnamefont {I.}~\bibnamefont {Russell}},\ }\bibfield  {title}
  {\bibinfo {title} {{Bethe-Salpeter Equations from the 4PI effective
  action}},\ }\href {https://doi.org/10.1103/PhysRevD.88.085024} {\bibfield
  {journal} {\bibinfo  {journal} {Phys. Rev. D}\ }\textbf {\bibinfo {volume}
  {88}},\ \bibinfo {pages} {085024} (\bibinfo {year} {2013})},\ \Eprint
  {https://arxiv.org/abs/1310.3295} {arXiv:1310.3295 [hep-ph]} \BibitemShut
  {NoStop}%
\bibitem [{\citenamefont {Arrizabalaga}\ and\ \citenamefont
  {Smit}(2002)}]{Arrizabalaga:2002hn}%
  \BibitemOpen
  \bibfield  {author} {\bibinfo {author} {\bibfnamefont {A.}~\bibnamefont
  {Arrizabalaga}}\ and\ \bibinfo {author} {\bibfnamefont {J.}~\bibnamefont
  {Smit}},\ }\bibfield  {title} {\bibinfo {title} {{Gauge-fixing dependence of
  $\Phi$-derivable approximations}},\ }\href
  {https://doi.org/10.1103/PhysRevD.66.065014} {\bibfield  {journal} {\bibinfo
  {journal} {Phys. Rev. D}\ }\textbf {\bibinfo {volume} {66}},\ \bibinfo
  {pages} {065014} (\bibinfo {year} {2002})},\ \Eprint
  {https://arxiv.org/abs/hep-ph/0207044} {arXiv:hep-ph/0207044} \BibitemShut
  {NoStop}%
\bibitem [{\citenamefont {Carrington}\ \emph {et~al.}(2005)\citenamefont
  {Carrington}, \citenamefont {Kunstatter},\ and\ \citenamefont
  {Zaraket}}]{Carrington:2003ut}%
  \BibitemOpen
  \bibfield  {author} {\bibinfo {author} {\bibfnamefont {M.~E.}\ \bibnamefont
  {Carrington}}, \bibinfo {author} {\bibfnamefont {G.}~\bibnamefont
  {Kunstatter}},\ and\ \bibinfo {author} {\bibfnamefont {H.}~\bibnamefont
  {Zaraket}},\ }\bibfield  {title} {\bibinfo {title} {{2PI effective action and
  gauge invariance problems}},\ }\href
  {https://doi.org/10.1140/epjc/s2005-02277-x} {\bibfield  {journal} {\bibinfo
  {journal} {Eur. Phys. J. C}\ }\textbf {\bibinfo {volume} {42}},\ \bibinfo
  {pages} {253} (\bibinfo {year} {2005})},\ \Eprint
  {https://arxiv.org/abs/hep-ph/0309084} {arXiv:hep-ph/0309084} \BibitemShut
  {NoStop}%
\bibitem [{\citenamefont {Reinosa}\ and\ \citenamefont
  {Serreau}(2006)}]{Reinosa:2006cm}%
  \BibitemOpen
  \bibfield  {author} {\bibinfo {author} {\bibfnamefont {U.}~\bibnamefont
  {Reinosa}}\ and\ \bibinfo {author} {\bibfnamefont {J.}~\bibnamefont
  {Serreau}},\ }\bibfield  {title} {\bibinfo {title} {{2PI effective action for
  gauge theories: Renormalization}},\ }\href
  {https://doi.org/10.1088/1126-6708/2006/07/028} {\bibfield  {journal}
  {\bibinfo  {journal} {JHEP}\ }\textbf {\bibinfo {volume} {07}},\ \bibinfo
  {pages} {028}},\ \Eprint {https://arxiv.org/abs/hep-th/0605023}
  {arXiv:hep-th/0605023} \BibitemShut {NoStop}%
\bibitem [{\citenamefont {York}\ \emph {et~al.}(2012)\citenamefont {York},
  \citenamefont {Moore},\ and\ \citenamefont {Tassler}}]{York:2012ib}%
  \BibitemOpen
  \bibfield  {author} {\bibinfo {author} {\bibfnamefont {M.~C.~A.}\
  \bibnamefont {York}}, \bibinfo {author} {\bibfnamefont {G.~D.}\ \bibnamefont
  {Moore}},\ and\ \bibinfo {author} {\bibfnamefont {M.}~\bibnamefont
  {Tassler}},\ }\bibfield  {title} {\bibinfo {title} {{3-loop 3PI effective
  action for 3D SU(3) QCD}},\ }\href {https://doi.org/10.1007/JHEP06(2012)077}
  {\bibfield  {journal} {\bibinfo  {journal} {JHEP}\ }\textbf {\bibinfo
  {volume} {06}},\ \bibinfo {pages} {077}},\ \Eprint
  {https://arxiv.org/abs/1202.4756} {arXiv:1202.4756 [hep-ph]} \BibitemShut
  {NoStop}%
\bibitem [{\citenamefont {Berges}\ \emph {et~al.}(2005)\citenamefont {Berges},
  \citenamefont {Bors{\'a}nyi}, \citenamefont {Reinosa},\ and\ \citenamefont
  {Serreau}}]{Berges:2005hc}%
  \BibitemOpen
  \bibfield  {author} {\bibinfo {author} {\bibfnamefont {J.}~\bibnamefont
  {Berges}}, \bibinfo {author} {\bibfnamefont {S.}~\bibnamefont
  {Bors{\'a}nyi}}, \bibinfo {author} {\bibfnamefont {U.}~\bibnamefont
  {Reinosa}},\ and\ \bibinfo {author} {\bibfnamefont {J.}~\bibnamefont
  {Serreau}},\ }\bibfield  {title} {\bibinfo {title} {{Nonperturbative
  renormalization for 2PI effective action techniques}},\ }\href
  {https://doi.org/10.1016/j.aop.2005.06.001} {\bibfield  {journal} {\bibinfo
  {journal} {Annals Phys.}\ }\textbf {\bibinfo {volume} {320}},\ \bibinfo
  {pages} {344} (\bibinfo {year} {2005})},\ \Eprint
  {https://arxiv.org/abs/hep-ph/0503240} {arXiv:hep-ph/0503240} \BibitemShut
  {NoStop}%
\bibitem [{\citenamefont {Carrington}\ \emph {et~al.}(2019)\citenamefont
  {Carrington}, \citenamefont {Friesen}, \citenamefont {Phillips},\ and\
  \citenamefont {Pickering}}]{Carrington:2019fwp}%
  \BibitemOpen
  \bibfield  {author} {\bibinfo {author} {\bibfnamefont {M.~E.}\ \bibnamefont
  {Carrington}}, \bibinfo {author} {\bibfnamefont {S.~A.}\ \bibnamefont
  {Friesen}}, \bibinfo {author} {\bibfnamefont {C.~D.}\ \bibnamefont
  {Phillips}},\ and\ \bibinfo {author} {\bibfnamefont {D.}~\bibnamefont
  {Pickering}},\ }\bibfield  {title} {\bibinfo {title} {{Renormalization of the
  4PI effective action using the functional renormalization group}},\ }\href
  {https://doi.org/10.1103/PhysRevD.99.074002} {\bibfield  {journal} {\bibinfo
  {journal} {Phys. Rev. D}\ }\textbf {\bibinfo {volume} {99}},\ \bibinfo
  {pages} {074002} (\bibinfo {year} {2019})},\ \Eprint
  {https://arxiv.org/abs/1901.00840} {arXiv:1901.00840 [hep-th]} \BibitemShut
  {NoStop}%
\bibitem [{\citenamefont {Pilaftsis}\ and\ \citenamefont
  {Teresi}(2013)}]{Pilaftsis:2013xna}%
  \BibitemOpen
  \bibfield  {author} {\bibinfo {author} {\bibfnamefont {A.}~\bibnamefont
  {Pilaftsis}}\ and\ \bibinfo {author} {\bibfnamefont {D.}~\bibnamefont
  {Teresi}},\ }\bibfield  {title} {\bibinfo {title} {{Symmetry Improved CJT
  Effective Action}},\ }\href {https://doi.org/10.1016/j.nuclphysb.2013.06.004}
  {\bibfield  {journal} {\bibinfo  {journal} {Nucl. Phys. B}\ }\textbf
  {\bibinfo {volume} {874}},\ \bibinfo {pages} {594} (\bibinfo {year}
  {2013})},\ \Eprint {https://arxiv.org/abs/1305.3221} {arXiv:1305.3221
  [hep-ph]} \BibitemShut {NoStop}%
\bibitem [{\citenamefont {Brown}\ and\ \citenamefont
  {Whittingham}(2015)}]{Brown:2015xma}%
  \BibitemOpen
  \bibfield  {author} {\bibinfo {author} {\bibfnamefont {M.~J.}\ \bibnamefont
  {Brown}}\ and\ \bibinfo {author} {\bibfnamefont {I.~B.}\ \bibnamefont
  {Whittingham}},\ }\bibfield  {title} {\bibinfo {title} {{Symmetry improvement
  of 3PI effective actions for O(N) scalar field theory}},\ }\href
  {https://doi.org/10.1103/PhysRevD.91.085020} {\bibfield  {journal} {\bibinfo
  {journal} {Phys. Rev. D}\ }\textbf {\bibinfo {volume} {91}},\ \bibinfo
  {pages} {085020} (\bibinfo {year} {2015})},\ \Eprint
  {https://arxiv.org/abs/1502.03640} {arXiv:1502.03640 [hep-th]} \BibitemShut
  {NoStop}%
\bibitem [{\citenamefont {Maris}\ \emph {et~al.}(1998)\citenamefont {Maris},
  \citenamefont {Roberts},\ and\ \citenamefont {Tandy}}]{Maris:1997hd}%
  \BibitemOpen
  \bibfield  {author} {\bibinfo {author} {\bibfnamefont {P.}~\bibnamefont
  {Maris}}, \bibinfo {author} {\bibfnamefont {C.~D.}\ \bibnamefont {Roberts}},\
  and\ \bibinfo {author} {\bibfnamefont {P.~C.}\ \bibnamefont {Tandy}},\
  }\bibfield  {title} {\bibinfo {title} {{Pion mass and decay constant}},\
  }\href {https://doi.org/10.1016/S0370-2693(97)01535-9} {\bibfield  {journal}
  {\bibinfo  {journal} {Phys. Lett. B}\ }\textbf {\bibinfo {volume} {420}},\
  \bibinfo {pages} {267} (\bibinfo {year} {1998})},\ \Eprint
  {https://arxiv.org/abs/nucl-th/9707003} {arXiv:nucl-th/9707003} \BibitemShut
  {NoStop}%
\bibitem [{\citenamefont {Hagel}(2023)}]{Hagel:Thesis}%
  \BibitemOpen
  \bibfield  {author} {\bibinfo {author} {\bibfnamefont {S.}~\bibnamefont
  {Hagel}},\ }\emph {\bibinfo {title} {{Properties of light quarks and
  $\pi$-mesons in a moving frame of reference described in Bethe-Salpeter
  formalism}}},\ \href@noop {} {Ph.D. thesis},\ \bibinfo  {school}
  {Justus-Liebig-Universit{\"a}t Gie{\ss}en} (\bibinfo {year}
  {2023})\BibitemShut {NoStop}%
\bibitem [{\citenamefont {Ferreira}\ \emph
  {et~al.}(2026{\natexlab{b}})\citenamefont {Ferreira}, \citenamefont
  {Miramontes}, \citenamefont {Morgado},\ and\ \citenamefont
  {Papavassiliou}}]{Ferreira:2026gbe}%
  \BibitemOpen
  \bibfield  {author} {\bibinfo {author} {\bibfnamefont {M.~N.}\ \bibnamefont
  {Ferreira}}, \bibinfo {author} {\bibfnamefont {A.~S.}\ \bibnamefont
  {Miramontes}}, \bibinfo {author} {\bibfnamefont {J.~M.}\ \bibnamefont
  {Morgado}},\ and\ \bibinfo {author} {\bibfnamefont {J.}~\bibnamefont
  {Papavassiliou}},\ }\bibfield  {title} {\bibinfo {title} {{Light mesons in
  the symmetric-vertex approximation}},\ }\href
  {https://doi.org/10.1140/epjc/s10052-026-15989-2} {\bibfield  {journal}
  {\bibinfo  {journal} {Eur. Phys. J. C}\ }\textbf {\bibinfo {volume} {86}},\
  \bibinfo {pages} {858} (\bibinfo {year} {2026}{\natexlab{b}})},\ \Eprint
  {https://arxiv.org/abs/2604.07221} {arXiv:2604.07221 [hep-ph]} \BibitemShut
  {NoStop}%
\bibitem [{\citenamefont {Duarte}\ \emph {et~al.}(2016)\citenamefont {Duarte},
  \citenamefont {Oliveira},\ and\ \citenamefont {Silva}}]{Duarte:2016iko}%
  \BibitemOpen
  \bibfield  {author} {\bibinfo {author} {\bibfnamefont {A.~G.}\ \bibnamefont
  {Duarte}}, \bibinfo {author} {\bibfnamefont {O.}~\bibnamefont {Oliveira}},\
  and\ \bibinfo {author} {\bibfnamefont {P.~J.}\ \bibnamefont {Silva}},\
  }\bibfield  {title} {\bibinfo {title} {{Lattice Gluon and Ghost Propagators,
  and the Strong Coupling in Pure SU(3) Yang-Mills Theory: Finite Lattice
  Spacing and Volume Effects}},\ }\href
  {https://doi.org/10.1103/PhysRevD.94.014502} {\bibfield  {journal} {\bibinfo
  {journal} {Phys. Rev. D}\ }\textbf {\bibinfo {volume} {94}},\ \bibinfo
  {pages} {014502} (\bibinfo {year} {2016})},\ \Eprint
  {https://arxiv.org/abs/1605.00594} {arXiv:1605.00594 [hep-lat]} \BibitemShut
  {NoStop}%
\bibitem [{\citenamefont {Boucaud}\ \emph {et~al.}(2017)\citenamefont
  {Boucaud}, \citenamefont {De~Soto}, \citenamefont {Rodr{\'\i}guez-Quintero},\
  and\ \citenamefont {Zafeiropoulos}}]{Boucaud:2017obn}%
  \BibitemOpen
  \bibfield  {author} {\bibinfo {author} {\bibfnamefont {P.}~\bibnamefont
  {Boucaud}}, \bibinfo {author} {\bibfnamefont {F.}~\bibnamefont {De~Soto}},
  \bibinfo {author} {\bibfnamefont {J.}~\bibnamefont
  {Rodr{\'\i}guez-Quintero}},\ and\ \bibinfo {author} {\bibfnamefont
  {S.}~\bibnamefont {Zafeiropoulos}},\ }\bibfield  {title} {\bibinfo {title}
  {{Refining the detection of the zero crossing for the three-gluon vertex in
  symmetric and asymmetric momentum subtraction schemes}},\ }\href
  {https://doi.org/10.1103/PhysRevD.95.114503} {\bibfield  {journal} {\bibinfo
  {journal} {Phys. Rev. D}\ }\textbf {\bibinfo {volume} {95}},\ \bibinfo
  {pages} {114503} (\bibinfo {year} {2017})},\ \Eprint
  {https://arxiv.org/abs/1701.07390} {arXiv:1701.07390 [hep-lat]} \BibitemShut
  {NoStop}%
\bibitem [{\citenamefont {Mitter}\ \emph {et~al.}(2015)\citenamefont {Mitter},
  \citenamefont {Pawlowski},\ and\ \citenamefont
  {Strodthoff}}]{Mitter:2014wpa}%
  \BibitemOpen
  \bibfield  {author} {\bibinfo {author} {\bibfnamefont {M.}~\bibnamefont
  {Mitter}}, \bibinfo {author} {\bibfnamefont {J.~M.}\ \bibnamefont
  {Pawlowski}},\ and\ \bibinfo {author} {\bibfnamefont {N.}~\bibnamefont
  {Strodthoff}},\ }\bibfield  {title} {\bibinfo {title} {{Chiral symmetry
  breaking in continuum QCD}},\ }\href
  {https://doi.org/10.1103/PhysRevD.91.054035} {\bibfield  {journal} {\bibinfo
  {journal} {Phys. Rev. D}\ }\textbf {\bibinfo {volume} {91}},\ \bibinfo
  {pages} {054035} (\bibinfo {year} {2015})},\ \Eprint
  {https://arxiv.org/abs/1411.7978} {arXiv:1411.7978 [hep-ph]} \BibitemShut
  {NoStop}%
\bibitem [{\citenamefont {Cyrol}\ \emph {et~al.}(2016)\citenamefont {Cyrol},
  \citenamefont {Fister}, \citenamefont {Mitter}, \citenamefont {Pawlowski},\
  and\ \citenamefont {Strodthoff}}]{Cyrol:2016tym}%
  \BibitemOpen
  \bibfield  {author} {\bibinfo {author} {\bibfnamefont {A.~K.}\ \bibnamefont
  {Cyrol}}, \bibinfo {author} {\bibfnamefont {L.}~\bibnamefont {Fister}},
  \bibinfo {author} {\bibfnamefont {M.}~\bibnamefont {Mitter}}, \bibinfo
  {author} {\bibfnamefont {J.~M.}\ \bibnamefont {Pawlowski}},\ and\ \bibinfo
  {author} {\bibfnamefont {N.}~\bibnamefont {Strodthoff}},\ }\bibfield  {title}
  {\bibinfo {title} {{Landau gauge Yang-Mills correlation functions}},\ }\href
  {https://doi.org/10.1103/PhysRevD.94.054005} {\bibfield  {journal} {\bibinfo
  {journal} {Phys. Rev. D}\ }\textbf {\bibinfo {volume} {94}},\ \bibinfo
  {pages} {054005} (\bibinfo {year} {2016})},\ \Eprint
  {https://arxiv.org/abs/1605.01856} {arXiv:1605.01856 [hep-ph]} \BibitemShut
  {NoStop}%
\bibitem [{\citenamefont {Qin}\ \emph {et~al.}(2011)\citenamefont {Qin},
  \citenamefont {Chang}, \citenamefont {Liu}, \citenamefont {Roberts},\ and\
  \citenamefont {Wilson}}]{Qin:2011dd}%
  \BibitemOpen
  \bibfield  {author} {\bibinfo {author} {\bibfnamefont {S.-x.}\ \bibnamefont
  {Qin}}, \bibinfo {author} {\bibfnamefont {L.}~\bibnamefont {Chang}}, \bibinfo
  {author} {\bibfnamefont {Y.-x.}\ \bibnamefont {Liu}}, \bibinfo {author}
  {\bibfnamefont {C.~D.}\ \bibnamefont {Roberts}},\ and\ \bibinfo {author}
  {\bibfnamefont {D.~J.}\ \bibnamefont {Wilson}},\ }\bibfield  {title}
  {\bibinfo {title} {{Interaction model for the gap equation}},\ }\href
  {https://doi.org/10.1103/PhysRevC.84.042202} {\bibfield  {journal} {\bibinfo
  {journal} {Phys. Rev. C}\ }\textbf {\bibinfo {volume} {84}},\ \bibinfo
  {pages} {042202} (\bibinfo {year} {2011})},\ \Eprint
  {https://arxiv.org/abs/1108.0603} {arXiv:1108.0603 [nucl-th]} \BibitemShut
  {NoStop}%
\bibitem [{\citenamefont {Roberts}\ \emph {et~al.}(2007)\citenamefont
  {Roberts}, \citenamefont {Bhagwat}, \citenamefont {Holl},\ and\ \citenamefont
  {Wright}}]{Roberts:2007jh}%
  \BibitemOpen
  \bibfield  {author} {\bibinfo {author} {\bibfnamefont {C.~D.}\ \bibnamefont
  {Roberts}}, \bibinfo {author} {\bibfnamefont {M.~S.}\ \bibnamefont
  {Bhagwat}}, \bibinfo {author} {\bibfnamefont {A.}~\bibnamefont {Holl}},\ and\
  \bibinfo {author} {\bibfnamefont {S.~V.}\ \bibnamefont {Wright}},\ }\bibfield
   {title} {\bibinfo {title} {{Aspects of hadron physics}},\ }\href
  {https://doi.org/10.1140/epjst/e2007-00003-5} {\bibfield  {journal} {\bibinfo
   {journal} {Eur. Phys. J. ST}\ }\textbf {\bibinfo {volume} {140}},\ \bibinfo
  {pages} {53} (\bibinfo {year} {2007})},\ \Eprint
  {https://arxiv.org/abs/0802.0217} {arXiv:0802.0217 [nucl-th]} \BibitemShut
  {NoStop}%
\bibitem [{\citenamefont {Pagels}\ and\ \citenamefont
  {Stokar}(1979)}]{Pagels:1979hd}%
  \BibitemOpen
  \bibfield  {author} {\bibinfo {author} {\bibfnamefont {H.}~\bibnamefont
  {Pagels}}\ and\ \bibinfo {author} {\bibfnamefont {S.}~\bibnamefont
  {Stokar}},\ }\bibfield  {title} {\bibinfo {title} {{The Pion Decay Constant,
  Electromagnetic Form-Factor and Quark Electromagnetic Self-Energy in QCD}},\
  }\href {https://doi.org/10.1103/PhysRevD.20.2947} {\bibfield  {journal}
  {\bibinfo  {journal} {Phys. Rev. D}\ }\textbf {\bibinfo {volume} {20}},\
  \bibinfo {pages} {2947} (\bibinfo {year} {1979})}\BibitemShut {NoStop}%
\bibitem [{\citenamefont {Huber}(2020{\natexlab{b}})}]{Huber:2020keu}%
  \BibitemOpen
  \bibfield  {author} {\bibinfo {author} {\bibfnamefont {M.~Q.}\ \bibnamefont
  {Huber}},\ }\bibfield  {title} {\bibinfo {title} {{Correlation functions of
  Landau gauge Yang-Mills theory}},\ }\href
  {https://doi.org/10.1103/PhysRevD.101.114009} {\bibfield  {journal} {\bibinfo
   {journal} {Phys. Rev. D}\ }\textbf {\bibinfo {volume} {101}},\ \bibinfo
  {pages} {114009} (\bibinfo {year} {2020}{\natexlab{b}})},\ \Eprint
  {https://arxiv.org/abs/2003.13703} {arXiv:2003.13703 [hep-ph]} \BibitemShut
  {NoStop}%
\bibitem [{\citenamefont {Nakanishi}(1969)}]{Nakanishi:1969ph}%
  \BibitemOpen
  \bibfield  {author} {\bibinfo {author} {\bibfnamefont {N.}~\bibnamefont
  {Nakanishi}},\ }\bibfield  {title} {\bibinfo {title} {{A General survey of
  the theory of the Bethe-Salpeter equation}},\ }\href
  {https://doi.org/10.1143/PTPS.43.1} {\bibfield  {journal} {\bibinfo
  {journal} {Prog. Theor. Phys. Suppl.}\ }\textbf {\bibinfo {volume} {43}},\
  \bibinfo {pages} {1} (\bibinfo {year} {1969})}\BibitemShut {NoStop}%
\bibitem [{\citenamefont {Fischer}\ and\ \citenamefont
  {Williams}(2008)}]{Fischer:2008wy}%
  \BibitemOpen
  \bibfield  {author} {\bibinfo {author} {\bibfnamefont {C.~S.}\ \bibnamefont
  {Fischer}}\ and\ \bibinfo {author} {\bibfnamefont {R.}~\bibnamefont
  {Williams}},\ }\bibfield  {title} {\bibinfo {title} {{Beyond the rainbow:
  Effects from pion back-coupling}},\ }\href
  {https://doi.org/10.1103/PhysRevD.78.074006} {\bibfield  {journal} {\bibinfo
  {journal} {Phys. Rev. D}\ }\textbf {\bibinfo {volume} {78}},\ \bibinfo
  {pages} {074006} (\bibinfo {year} {2008})},\ \Eprint
  {https://arxiv.org/abs/0808.3372} {arXiv:0808.3372 [hep-ph]} \BibitemShut
  {NoStop}%
\bibitem [{\citenamefont {Taylor}(1971)}]{Taylor:1971ff}%
  \BibitemOpen
  \bibfield  {author} {\bibinfo {author} {\bibfnamefont {J.~C.}\ \bibnamefont
  {Taylor}},\ }\bibfield  {title} {\bibinfo {title} {{Ward Identities and
  Charge Renormalization of the Yang-Mills Field}},\ }\href
  {https://doi.org/10.1016/0550-3213(71)90297-5} {\bibfield  {journal}
  {\bibinfo  {journal} {Nucl. Phys. B}\ }\textbf {\bibinfo {volume} {33}},\
  \bibinfo {pages} {436} (\bibinfo {year} {1971})}\BibitemShut {NoStop}%
\bibitem [{\citenamefont {Boucaud}\ \emph {et~al.}(2009)\citenamefont
  {Boucaud}, \citenamefont {De~Soto}, \citenamefont {Leroy}, \citenamefont
  {Le~Yaouanc}, \citenamefont {Micheli}, \citenamefont {P{\`e}ne},\ and\
  \citenamefont {Rodr{\'\i}guez-Quintero}}]{Boucaud:2008gn}%
  \BibitemOpen
  \bibfield  {author} {\bibinfo {author} {\bibfnamefont {P.}~\bibnamefont
  {Boucaud}}, \bibinfo {author} {\bibfnamefont {F.}~\bibnamefont {De~Soto}},
  \bibinfo {author} {\bibfnamefont {J.~P.}\ \bibnamefont {Leroy}}, \bibinfo
  {author} {\bibfnamefont {A.}~\bibnamefont {Le~Yaouanc}}, \bibinfo {author}
  {\bibfnamefont {J.}~\bibnamefont {Micheli}}, \bibinfo {author} {\bibfnamefont
  {O.}~\bibnamefont {P{\`e}ne}},\ and\ \bibinfo {author} {\bibfnamefont
  {J.}~\bibnamefont {Rodr{\'\i}guez-Quintero}},\ }\bibfield  {title} {\bibinfo
  {title} {{Ghost-gluon running coupling, power corrections and the
  determination of $\Lambda_{\overline{\mathrm{MS}}}$}},\ }\href
  {https://doi.org/10.1103/PhysRevD.79.014508} {\bibfield  {journal} {\bibinfo
  {journal} {Phys. Rev. D}\ }\textbf {\bibinfo {volume} {79}},\ \bibinfo
  {pages} {014508} (\bibinfo {year} {2009})},\ \Eprint
  {https://arxiv.org/abs/0811.2059} {arXiv:0811.2059 [hep-ph]} \BibitemShut
  {NoStop}%
\bibitem [{\citenamefont {von Smekal}\ \emph {et~al.}(2009)\citenamefont {von
  Smekal}, \citenamefont {Maltman},\ and\ \citenamefont
  {Sternbeck}}]{vonSmekal:2009ae}%
  \BibitemOpen
  \bibfield  {author} {\bibinfo {author} {\bibfnamefont {L.}~\bibnamefont {von
  Smekal}}, \bibinfo {author} {\bibfnamefont {K.}~\bibnamefont {Maltman}},\
  and\ \bibinfo {author} {\bibfnamefont {A.}~\bibnamefont {Sternbeck}},\
  }\bibfield  {title} {\bibinfo {title} {{The strong coupling and its running
  to four loops in a minimal MOM scheme}},\ }\href
  {https://doi.org/10.1016/j.physletb.2009.10.040} {\bibfield  {journal}
  {\bibinfo  {journal} {Phys. Lett. B}\ }\textbf {\bibinfo {volume} {681}},\
  \bibinfo {pages} {336} (\bibinfo {year} {2009})},\ \Eprint
  {https://arxiv.org/abs/0903.1696} {arXiv:0903.1696 [hep-ph]} \BibitemShut
  {NoStop}%
\bibitem [{\citenamefont {Eichmann}(2026{\natexlab{b}})}]{Eichmann:2026ttr}%
  \BibitemOpen
  \bibfield  {author} {\bibinfo {author} {\bibfnamefont {G.}~\bibnamefont
  {Eichmann}},\ }\bibfield  {title} {\bibinfo {title} {{Getting a Handle on
  Correlation Functions}},\ }\href {https://doi.org/10.3390/particles9020052}
  {\bibfield  {journal} {\bibinfo  {journal} {Particles}\ }\textbf {\bibinfo
  {volume} {9}},\ \bibinfo {pages} {52} (\bibinfo {year}
  {2026}{\natexlab{b}})},\ \Eprint {https://arxiv.org/abs/2603.00804}
  {arXiv:2603.00804 [hep-ph]} \BibitemShut {NoStop}%
\end{thebibliography}%

\end{document}